\documentclass[11pt,a4paper]{article}
\usepackage[margin=20mm,top=20mm,bottom=20mm,headheight=15pt]{geometry}
\usepackage{fontspec}
\usepackage{amsmath,amssymb,mathtools}
\usepackage{unicode-math}
\usepackage{graphicx,xcolor}
\definecolor{Ink}{HTML}{20282D}
\definecolor{Muted}{HTML}{626B70}
\usepackage{longtable,booktabs,array,calc}
\usepackage{caption,float,placeins}

\usepackage{enumitem,fancyhdr,titlesec}
\usepackage{needspace}
\usepackage{microtype}
\usepackage{xurl}
\usepackage[unicode,hidelinks,breaklinks]{hyperref}
\hypersetup{pdftitle={Identifying direction and temporal weighting in
predictive cognitive maps},pdfauthor={Yongzhang
Ji},pdfsubject={SR mechanism identification, experimental design and joint measurement uncertainty},pdfkeywords={successor representation, cognitive maps, identifiability, qualitative properties, temporal direction}}
\allowdisplaybreaks[1]
\titleformat{\section}{\sffamily\bfseries\Large\color{Ink}}{}{0em}{}
\titleformat{\subsection}{\sffamily\bfseries\normalsize\color{Ink}}{}{0em}{}
\titleformat{\subsubsection}{\sffamily\bfseries\normalsize}{}{0em}{}
\titlespacing*{\section}{0pt}{17pt plus 3pt}{7pt}
\titlespacing*{\subsection}{0pt}{12pt plus 2pt}{5pt}
\titlespacing*{\subsubsection}{0pt}{10pt plus 2pt}{4pt}
\setlist{nosep,leftmargin=1.5em}
\setlist[enumerate]{itemsep=3pt}

\makeatletter
\def\maxwidth{\ifdim\Gin@nat@width>\linewidth\linewidth\else\Gin@nat@width\fi}
\def\maxheight{\ifdim\Gin@nat@height>0.56\textheight0.56\textheight\else\Gin@nat@height\fi}
\makeatother
\setkeys{Gin}{width=\maxwidth,height=\maxheight,keepaspectratio}
\begin{document}
\thispagestyle{plain}
{\raggedright\hyphenpenalty=10000\sffamily\bfseries\color{Ink}\fontsize{20}{25}\selectfont Identifying
direction and temporal weighting in predictive cognitive maps\par}
\vspace{8pt}
{\sffamily\fontsize{12}{15}\selectfont Yongzhang Ji\par}
\vspace{4pt}
{\sffamily\small Faculty of Psychology, Southwest University, Chongqing,
China\par}
\vspace{3pt}
{\sffamily\footnotesize\color{Muted} ORCID: \href{https://orcid.org/0009-0006-4111-2000}{0009-0006-4111-2000}\par}
{\sffamily\footnotesize\color{Muted} Correspondence: \href{mailto:royceji0605@email.swu.edu.cn}{\nolinkurl{royceji0605@email.swu.edu.cn}}\par}
\vspace{7pt}
{\sffamily\footnotesize\color{Muted} Preprint\quad |\quad 2026-11-26\par}
\vspace{8pt}
\section{Abstract}\label{abstract}

The successor representation (SR) describes a current state through
discounted occupancy of future states. Interpreting neural data in these
terms requires identifying both temporal direction and temporal
weighting. We examine which properties are identifiable across
continuous SR families. Opposite maps can have identical canonical
Euclidean geometry, and a learned reference can make the complete
state-contrast action between two forward representations equal a
backward SR. Continuous-family analysis unifies these equivalences
through the set of compatible explanations and reveals different
information requirements for direction and parameters. On a directly
referenced rotation plane, direction can be identified while any
discount is compensated by current and predictive weights. Reciprocal
tasks create direction-exclusive regions for complete SR and specified
extensions; task-compatible readout preserves these relations;
joint-error inversion supports finite-sample property declarations.
Relative angles already give sharp discount ranges; additional
independent propagation shapes identify unique parameter values or
finite temporal kernels. A finite-memory design also supports tests of
multiscale mixtures and recovery of a target kernel's relative shape
despite a learned reference. Calibration with public repeated neural
measurements shows predictive gains for task-relevant references and
more decidable known-transformation conditions with appropriate error
spaces and readouts. Actual acquisition units determine how these
decisions transfer. Together, the results provide a route from
observational compatibility to mechanistic properties and quantitative
constraints.

\textbf{Keywords:} successor representation; cognitive maps;
identifiability; predictive direction; temporal weighting; continuous
model families

\section{Introduction}\label{introduction}

At a familiar junction, the scene in front of us is only part of what we
know. We know where we have just come from and what we might encounter
along each route ahead. A cognitive map brings these relations into
present behaviour: remembering the past helps identify a context, and
anticipating the future helps plan an action. The two computations may
use the same places or events. Their difference lies in how those states
are organized around the present.

The successor representation provides a concrete model of the
prospective relation {[}1{]}. It represents a current state as a
weighted sum of the states that may be occupied after departing from it.
Predictive-map theory connects this idea to hippocampal population
activity and relates state transitions to representational similarity
{[}2{]}. The programme has extended to abstract relations, predictive
horizons across brain regions, sequence anticipation and changes in
representation after learning {[}5–8,19{]}. These findings make a
mechanistic question important: when neural activity contains
future-related structure, what can we infer about how the system
organizes time?

The question has two related parts. The first concerns direction: does
the present representation contain states about to be encountered,
states encountered recently, or a mixture? The second concerns
weighting: how do different temporal distances contribute, and do they
follow one geometric discount? Existing work offers several ways to
distinguish these possibilities. The relation between temporal-context
models and SR reveals equivalence under particular learning conditions
{[}3{]}. Revaluation experiments use restrictions on newly available
information to distinguish planning processes {[}4{]}. Base rates, graph
structure and query demands can make forward and backward prediction
produce different behavioural choices {[}9{]}. Multiscale
representations and symmetric learning rules further expand the
mechanisms available for investigation {[}10,11{]}.

Neural measurement adds another relation to this problem. We usually
record patterns that mix several sources, then compare distances between
patterns or use reference measurements to read out their content. Work
on representational models shows how feature bases, priors and
measurement choices jointly specify empirical predictions {[}12–14{]}.
Whether a mechanism can be identified therefore depends both on how it
generates an internal representation and on which differences survive
into the observation used by the researcher. For SR, the transition
structure, temporal weights and learning history of the reference all
contribute to that relation.

We follow this chain from model to observation. Two exact examples first
show how opposite directions can coincide in distance geometry or in the
relative action measured against a learned reference. We then examine
the continuous predictions generated by all allowed parameters and ask
whether every explanation compatible with an observation shares a
property. This separates directional inference from parameter recovery:
parameters may vary along a continuous curve while direction is already
determined. Reciprocal tasks, task-compatible readout and joint
uncertainty turn the principle into an operational inference. Further
independent propagation information supports quantitative recovery of
discounts and temporal kernels. Repeated neural measurements finally
examine the reference, readout and acquisition requirements along this
route.

\section{Results}\label{results}

\Needspace{7\baselineskip}
\subsection{1. Two mechanistic questions about predictive
maps}\label{two-mechanistic-questions-about-predictive-maps}

\Needspace{6\baselineskip}
\subsubsection{1.1 From state transitions to future
occupancy}\label{from-state-transitions-to-future-occupancy}

On a familiar journey from home to the office, we pass a junction and a
station, perhaps stopping at a shop. At the junction, we know where we
are. We also know which places are likely to occur next in our
experience. The successor representation (SR) incorporates this second
kind of knowledge into the representation of the current state. It asks:
“Starting from here, what might I encounter in the future?”

Dayan introduced the SR in reinforcement learning in 1993, using
relationships between successor states to organize representations for
long-term reward prediction {[}1{]}. The model can be understood by
beginning with one transition. Let \(P_{ij}\) be the probability of
reaching state \(j\) on the next step when the current state is \(i\).
Each row of the transition matrix \(P\) describes the possible
destinations from one state. Suppose that, from the junction, the
probability of going next to the station is \(0.75\) and that of going
to the shop is \(0.25\). From the station and the shop, the
probabilities of reaching the office on the following step are \(0.8\)
and \(0.4\), respectively. The probability of reaching the office from
the junction in two steps is the sum over these two routes:
\(0.75\times0.8+0.25\times0.4=0.70\).

\par
\noindent\begin{minipage}{\linewidth}

Matrix multiplication performs this calculation for all pairs of states:

\[
(P^2)_{ik}=\sum_jP_{ij}P_{jk}.
\]

\end{minipage}\par

Thus, \(P\) gives the distribution one step ahead, \(P^2\) the
distribution two steps ahead, and \(P^3\) the distribution three steps
ahead. A matrix power represents successive transitions: each
multiplication sums over all possible intermediate states. For a stable
task or behavioural policy, one-step transitions can therefore be
unfolded into predictions of the future.

\par
\noindent\begin{minipage}{\linewidth}

To combine these predictions into a representation of the present, the
SR assigns weight \(\gamma^t\) to step \(t\). We consider continuing
tasks with finitely many states and take \(0\leq\gamma<1\), giving

\[
M_\gamma(P)=I+\gamma P+\gamma^2P^2+\gamma^3P^3+\cdots.
\]

\end{minipage}\par

Here, \(I\) represents the current state, \(\gamma P\) the weighted
distribution one step ahead, and \(\gamma^2P^2\) the weighted
distribution two steps ahead. A larger \(\gamma\) gives more weight to
distant events. Each row of the matrix describes discounted occupancy of
all states, starting from one current state. A state can be visited
again at several future steps, so the row sums occupancy across time and
its total can exceed one.

\par
\noindent\begin{minipage}{\linewidth}

The series also has a compact expression. Multiplying it by \(\gamma P\)
produces the same sequence of terms beginning with \(\gamma P\).
Subtracting this expression from the original series cancels every later
term, leaving \(I\). Hence,

\[
(I-\gamma P)M_\gamma=I,
\qquad
M_\gamma(P)=(I-\gamma P)^{-1}.
\]

\end{minipage}\par

The inverse matrix is therefore a concise way of writing the
accumulation of occupancy across steps. It describes a relationship
among representations that a learning system can approach through
successive updates. If immediate rewards at the states form a vector
\(r\), then \(V=M_\gamma r\) converts predicted occupancy into long-term
value. Predictions of states and the rewards assigned to those states
can thereby be organized separately.

Stachenfeld, Botvinick and Gershman developed this structure into the
predictive-map account of the hippocampus {[}2{]}. On this account,
population activity at the current state contains information about
states that may be visited. Two locations can consequently have similar
population representations when they predict similar futures, even if
the locations are physically far apart. The SR thus provides a concrete
hypothesis linking learning, cognitive maps and neural representation.

\Needspace{6\baselineskip}
\subsubsection{1.2 The direction and weighting of a cognitive
map}\label{the-direction-and-weighting-of-a-cognitive-map}

Once a representation contains information beyond the current state, its
temporal direction becomes a separate question. At the junction,
information about home can arise from the route just travelled, whereas
information about the station can concern the route ahead. A mechanism
can integrate forwards, integrate backwards, or combine both. Research
on temporal context, predictive hierarchies and multistep anticipation
gives each possibility a substantive cognitive interpretation
{[}3,6,8,9,11{]}.

\par
\noindent\begin{minipage}{\linewidth}

To define direction, a forward model uses transitions \(P\) from the
present to the future. A backward model uses the distribution of
preceding states conditional on the present. If the task has stationary
state distribution \(\pi\), its backward transition matrix is

\[
P^*=D_\pi^{-1}P^\top D_\pi,
\]

\end{minipage}\par

where the diagonal entries of \(D_\pi\) are the stationary state
probabilities. The weighting reflects a simple fact: states that occur
more often can also be more frequent sources of a given present state.
When stationary occupancy is uniform, the expression reduces to
\(P^*=P^\top\). We first use such tasks to develop the intuition; the
observation coordinates and metrics for nonuniform occupancy are given
in Methods and the Supplementary Information.

Temporal weighting presents a second question. Even when observations
support information about the future, they may leave open how that
information is combined. The SR uses the geometric sequence
\(1,\gamma,\gamma^2,\ldots\), linking the current response, one-step
prediction and more distant prediction. This is a substantive model
constraint. The sensory response to the current state can vary
independently, the overall gain of predictive information can change,
and a population can combine several predictive horizons.

\par
\noindent\begin{minipage}{\linewidth}

A slightly larger family makes this distinction explicit. Define

\[
N_\gamma(P)=P+\gamma P^2+\gamma^2P^3+\cdots
=P(I-\gamma P)^{-1},
\]

\end{minipage}\par

and consider \(G(P)=cI+\alpha N_\gamma(P)\). The coefficient \(c\)
controls the current component, \(\alpha\) the overall strength of
future propagation, and \(\gamma\) the relative weighting of successive
future steps. A scaled complete SR, \(aM_\gamma(P)\), satisfies \(c=a\)
and \(\alpha=a\gamma\). Here \(N_0(P)=P\) still contains one-step
prediction, whereas the complete SR at zero discount, \(M_0(P)=I\),
contains only the current component. The complete SR therefore occupies
a constrained part of this larger family. We will see that releasing
this coupling changes what the observations can determine.

We focus on these two commitments of a predictive representation: the
temporal direction of its information and the weighting of different
temporal distances. They admit answers at different levels of precision.
Data may determine direction while remaining compatible with several
horizons, or may constrain direction together with a range of parameter
values. We begin with these separately testable questions and build
towards more specific mechanistic interpretations.

\Needspace{6\baselineskip}
\subsubsection{1.3 How neural measurements carry these
relationships}\label{how-neural-measurements-carry-these-relationships}

\par
\noindent\begin{minipage}{\linewidth}

The mathematical model uses states as coordinates, whereas experiments
usually record neurons, voxels or electrodes. An electrode does not
arrive labelled as a measurement of the station, the office, or a
combination of several sources. To connect the two descriptions, write
the state-averaged patterns as

\[
Y=G(P)B+E.
\]

\end{minipage}\par

Rows of \(Y\) correspond to states and columns to recording channels.
The matrix \(B\) maps state components into those channels, and \(E\)
represents measurement error. The mechanism \(G(P)\) specifies how
information about the present, past and future propagates among states.
Across experimental conditions, a common \(B\) means that the same
underlying neural mapping is maintained. Positive overall gains,
state-independent offsets and nonuniform state weights are treated
together in Methods (Supplementary Result T01).

The empirical question is now more specific. Two mechanisms can differ
in their internal operation; do they also leave different relationships
after measurement? We begin with a commonly used summary of
representation. Even before measurement error is introduced, a
mechanistic difference can disappear at this step.

\Needspace{7\baselineskip}
\subsection{2. Two exact ways in which different mechanisms produce the
same
observation}\label{two-exact-ways-in-which-different-mechanisms-produce-the-same-observation}

\Needspace{6\baselineskip}
\subsubsection{2.1 From activity patterns to representational
distances}\label{from-activity-patterns-to-representational-distances}

\par
\noindent\begin{minipage}{\linewidth}

Suppose that the activity patterns recorded at locations A and B are

\[
x_A=(1,0.7,0.4),\qquad x_B=(1,0.6,0.5).
\]

\end{minipage}\par

\par
\noindent\begin{minipage}{\linewidth}

The patterns are similar. At a third location, C, the pattern is

\[
x_C=(0.1,0.2,1.5),
\]

\end{minipage}\par

which differs more markedly from A. We can then ask whether A and B are
similar because they predict similar futures, whereas C predicts a
different future.

\par
\noindent\begin{minipage}{\linewidth}

Representational similarity analysis makes such questions quantitatively
accessible {[}12{]}. For example, the squared Euclidean distance between
two patterns is

\[
d(A,B)^2=\sum_j(x_{Aj}-x_{Bj})^2.
\]

\end{minipage}\par

In this illustrative example, \(d(A,B)^2=0.02\) and \(d(A,C)^2=2.27\).
Computing distances between every pair of states gives a
representational dissimilarity matrix (RDM). A model predicts which
states should be close and which should be separated, and these
predictions can be compared with the distance structure of neural
activity.

This operation compresses complete activity vectors into distances
between states. Rotating all the vectors together, or reflecting them,
preserves every pairwise distance. The same RDM can therefore arise from
different coordinate relationships. Whether the direction of a
predictive map falls within this invariance requires its own analysis.

\par
\noindent\begin{minipage}{\linewidth}

We obtain an exact answer in canonical coordinates whose features
correspond to task states. Let \(P\) be doubly stochastic, so that every
row and every column sums to one, and let the forward and backward SRs
use the same nonzero discount \(0<\gamma<1\). Their complete Euclidean
row distances satisfy

\[
\operatorname{RDM}\{M_\gamma(P)\}
=\operatorname{RDM}\{M_\gamma(P^\top)\}
\quad\Longleftrightarrow\quad
PP^\top=P^\top P.
\]

\end{minipage}\par

The condition on the right is called normality. It permits strongly
directed transitions. Moving repeatedly around a directed cycle and
moving around it in reverse are different trajectories, yet these
transitions can satisfy the condition. Their forward and backward
predictive maps then have identical distances between states (Fig. 1;
Supplementary Result T02).

Loss of direction in geometry therefore does not require a nearly
directionless behavioural process. On a directed cycle, the probability
of taking a reverse edge can approach zero, making the process
increasingly irreversible while preserving forward–backward geometric
equivalence at every admissible discount. Several independent rotation
blocks also allow multiple labelled tasks with different directions and
identical geometry (Supplementary Result T03). The full proof gives
upper and lower bounds on geometric differences in terms of
\(PP^\top-P^\top P\).

This result characterizes the identification boundary of canonical
Euclidean observations. Other feature metrics, neural mappings and
partial observations can be analysed through their corresponding
observation maps. The starting point is that a task with a clear
direction need not preserve that direction in its pairwise distances.
When similarity agrees with a predictive map, the relevant competitors
include every mechanism that predicts the same similarity.

\Needspace{6\baselineskip}
\subsubsection{2.2 Why a reference matters when complete patterns are
retained}\label{why-a-reference-matters-when-complete-patterns-are-retained}

A natural next step is to retain complete patterns and examine
relationships that distances discard. Complete patterns, however, still
pass through an unknown neural mapping. In \(Y=MB\), a single
observation contains both \(M\) and \(B\); a change in mechanism can be
accompanied by a change in the mapping paired with it. A reference
measurement provides a common basis for this decomposition.

The most direct case is a reference pattern \(B\) and a target pattern
\(MB\). They pass through the same recording channels, allowing us to
ask how state information has propagated from the reference to the
target. When the reference contains the information needed to recover
the relevant action, we can obtain a relative operator. An operator is
the rule that transforms one pattern into another. It retains how
coordinates combine and is consequently richer than pairwise distances.

The scientific meaning of the reference is therefore central. A direct
reference can anchor the underlying state patterns. A reference that has
already learned the relevant transitions carries its own predictive
structure into the comparison. Both can yield clear and reproducible
recordings, but they define different inferential objects.

\par
\noindent\begin{minipage}{\linewidth}

To express this distinction, we first remove the mean component shared
by all states. The remaining coordinates describe differences between
states and are called state contrasts. Let \(A\) denote the task action
in these coordinates, with forward SRs \(M_\gamma(A)\) and \(M_\eta(A)\)
in the target and reference conditions. If the conditions share a neural
mapping and the relative action is observable, then

\[
T=aM_\gamma(A)M_\eta(A)^{-1},\qquad a>0,
\]

\end{minipage}\par

where \(a\) is the ratio of overall gains. The recovered object
describes the relationship between two learned representations.

\Needspace{6\baselineskip}
\subsubsection{2.3 A learned reference can create a complete directional
alias}\label{a-learned-reference-can-create-a-complete-directional-alias}

\par
\noindent\begin{minipage}{\linewidth}

Two forward SRs on the same task can have different predictive horizons.
Rearranging their relative operator gives

\[
T=a\{I+(\gamma-\eta)A(I-\gamma A)^{-1}\}.
\]

\end{minipage}\par

Directionality is thereby linked to the relationship between the two
horizons. A directional marker formed from the directed part of the task
is positive for a forward SR measured against a direct reference.
Against a forward reference learned on the same task, its sign becomes
the sign of \(\gamma-\eta\) (Supplementary Result T04). A target that
predicts a shorter distance into the future can therefore produce a
backward relative marker when compared with a reference that predicts
farther ahead. Both underlying conditions are forward; the comparison
expresses their difference.

\par
\noindent\begin{minipage}{\linewidth}

The effect can extend beyond a sign reversal. We construct a seven-state
task in which each state transitions with equal probability to states 1,
2 or 4 steps ahead in its cyclic numbering. Its entire six-dimensional
state-contrast space admits the exact relation

\[
M_{0.3}(A)M_{0.8}(A)^{-1}
=aM_\beta(A^\top),
\]

\end{minipage}\par

with \(a=634/519\) and \(\beta=75/173\), both valid positive gain and
discount parameters. The left side arises from two forward learning
conditions with different horizons; the right side is a backward SR.
Equality holds throughout the six-dimensional contrast operator, so
every state-contrast prediction determined by that operator is the same
(Fig. 1; Supplementary Result T04).

We call exact equality between different mechanisms in a specified
observation an alias. The two examples reach it by different routes.
Geometric aliasing arises when activity patterns are compressed into
distances. Learned-reference aliasing persists after a relative operator
has been retained, because the reference itself forms part of the
mechanism being compared. The first directs attention to what the
summary preserves; the second to what the baseline defines.

Exact aliasing also distinguishes two experimental difficulties.
Uncertainty caused by noise can shrink as effective repeated measurement
increases. Explanations that are identical at the observed level
converge on the same result as precision improves. New mechanistic
information then requires additional constraints among tasks, references
or readouts. The question develops from how accurately a quantity can be
estimated to which properties it already determines and how further
properties can be made identifiable.

\begin{figure}[!htbp]
\centering
\includegraphics[width=\linewidth,height=0.64\textheight,keepaspectratio]{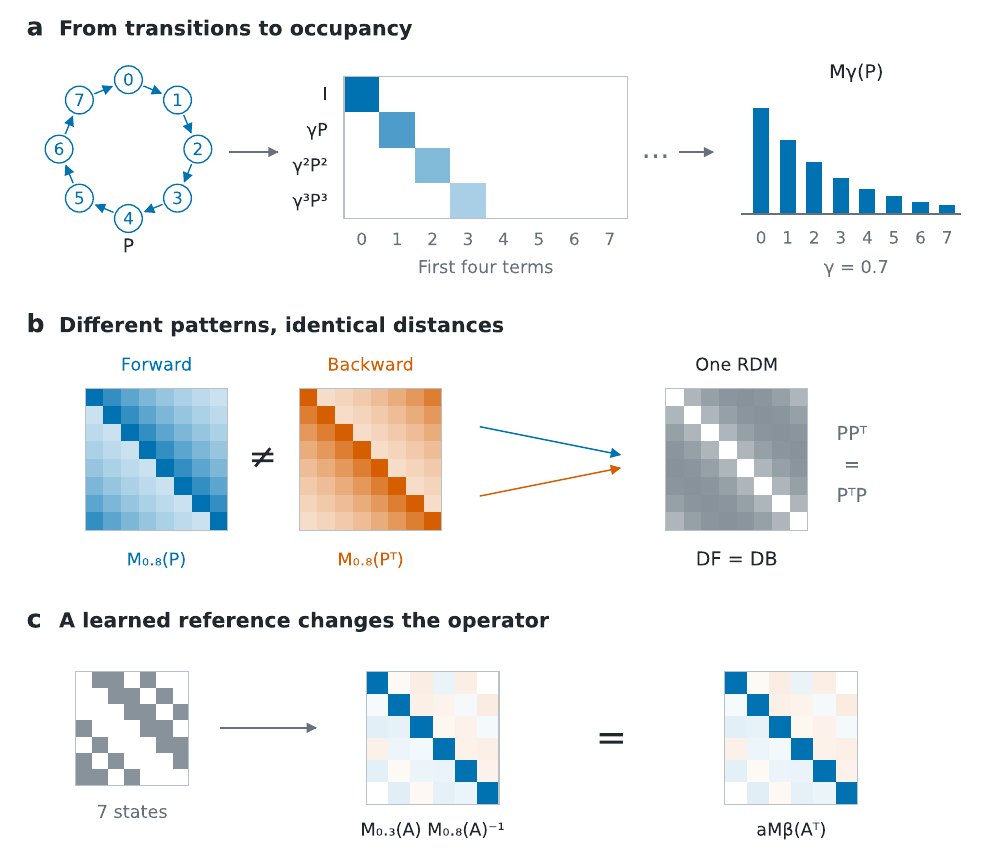}
\vspace{3pt}
\begin{minipage}{\linewidth}
\fontsize{9.2}{11.7}\selectfont
\setlength{\parskip}{3pt}

\textbf{Figure 1. Predictive occupancy and two exact observational
equivalences.} \textbf{a,} A directed eight-state cycle illustrates how
successive transition probabilities contribute to a predictive map. The
middle matrix shows the state-0 rows of \(I,\gamma P,\gamma^2P^2\) and
\(\gamma^3P^3\) for \(\gamma=0.7\); bar heights are proportional to the
complete state-0 row of \((I-\gamma P)^{-1}\), including later returns
around the cycle. \textbf{b,} At \(\gamma=0.8\), forward and backward
SRs have different entries but identical pairwise Euclidean row
distances. Their common distance matrix is shown on the right. For
doubly stochastic \(P\), canonical state features, the same nonzero
discount and all state pairs, this equality holds if and only if
\(PP^\top=P^\top P\). The directed cycle is normal even though its
transitions have an arrow. \textbf{c,} A seven-state task moves from
state \(i\) to \(i+1,i+2\) or \(i+4\) modulo seven with equal
probability. On all six orthonormal state contrasts, its task matrix
\(A\) satisfies \(M_{0.3}(A)M_{0.8}(A)^{-1}=aM_\beta(A^\top)\), where
\(a=634/519\) and \(\beta=75/173\). Thus two learned forward
representations produce exactly the same relative contrast operator as a
scaled backward SR. The constant-state direction is removed in defining
these contrasts. Heatmaps display deterministic matrix calculations; in
signed heatmaps blue and orange denote positive and negative
coefficients. Supplementary Theorems T02–T04 give the general results.

\end{minipage}
\end{figure}

\Needspace{7\baselineskip}
\subsection{3. Identifying properties shared by all compatible
explanations}\label{identifying-properties-shared-by-all-compatible-explanations}

\Needspace{6\baselineskip}
\subsubsection{3.1 Continuous prediction families turn counterexamples
into an identification
problem}\label{continuous-prediction-families-turn-counterexamples-into-an-identification-problem}

A pair of exact counterexamples shows that two explanations can be
confused. We also want to know how much of the prediction space is
ambiguous and whether there are regions in which a conclusion is
possible. We therefore let discounts, gains and permitted reference
parameters vary over their entire admissible ranges and consider every
observation they can generate. A mechanistic label then corresponds to a
continuous prediction set, extending beyond the point obtained from a
particular fit.

\par
\noindent\begin{minipage}{\linewidth}

Write a complete explanation as \(\theta\), including its direction,
numerical parameters and permitted measurement factors. For a given
experiment and readout, \(\Phi(\theta)\) is the observation that
explanation produces. Given an observed value \(y\), define

\[
\mathcal C(y)=\{\theta:\Phi(\theta)=y\}.
\]

\end{minipage}\par

This compatible set retains every candidate capable of explaining the
same observation. If the property of interest is \(q(\theta)\), such as
forward versus backward direction, net direction or membership in a
parameter range, the question becomes whether the explanations in
\(\mathcal C(y)\) agree about that property.

\par
\noindent\begin{minipage}{\linewidth}

This yields a general identification principle: a property is determined
by observation exactly when explanations producing the same observation
share that property. Its global form is

\[
\Phi(\theta_1)=\Phi(\theta_2)
\Longrightarrow
q(\theta_1)=q(\theta_2).
\]

\end{minipage}\par

The reason is direct. If the same observation remains compatible with
opposing properties, a rule that reads only that observation receives
the same input under the two true mechanisms and cannot be guaranteed to
classify both correctly. If every compatible explanation shares the
property, reading it from any one explanation gives the same answer;
that answer is determined by the observation. This is the standard
principle of identifiability. Here we use it to derive the overlap and
distinguishable regions of specific continuous SR families
(Supplementary Result T05).

The geometric and reference aliases now have a common interpretation:
the observation retains candidates with different directions.
Conversely, a parameter may remain nonunique because the compatible set
contains a curve along which its value changes, even though every
explanation on that curve shares the same direction. We next show this
situation explicitly. It gives qualitative properties a distinct status
that can be established mathematically.

\Needspace{6\baselineskip}
\subsubsection{3.2 Direction can be determined while discount varies
continuously}\label{direction-can-be-determined-while-discount-varies-continuously}

\par
\noindent\begin{minipage}{\linewidth}

Consider a task action that is easy to draw. Summarize the state
patterns of a cyclic task along two predetermined contrast axes, such
that one transition acts on the axes as a counterclockwise rotation
through \(90^\circ\). Write

\[
J=\begin{pmatrix}0&-1\\1&0\end{pmatrix},\qquad J^2=-I.
\]

\end{minipage}\par

The axes describe differences between states. They can be measured
jointly through many neural channels; they do not require two neurons
dedicated to rotation. We give a concrete eight-state realization below.

\par
\noindent\begin{minipage}{\linewidth}

With a suitable direct reference, consider the family in which current
and predictive contributions vary independently. The current coefficient
in state-contrast coordinates is \(c\in\mathbb R\), the predictive gain
is \(\alpha\geq0\), and the discount is \(0\leq\gamma<1\). Forward
action is

\[
G_+=cI+\alpha J(I-\gamma J)^{-1}=uI+vJ,
\]

\end{minipage}\par

\par
\noindent\begin{minipage}{\linewidth}

where

\[
u=c-\frac{\alpha\gamma}{1+\gamma^2},\qquad
v=\frac{\alpha}{1+\gamma^2}.
\]

\end{minipage}\par

The coefficient \(u\) gives the contribution along the original
direction, and \(v\) the contribution along the known task rotation. As
all admissible parameters vary, the forward family covers exactly the
half-plane \(v\geq0\). The backward model for the same task uses the
time-reversed action \(-J\), covering exactly \(v\leq0\) (Fig. 2;
Supplementary Result T06). A nonzero observable \(v\) therefore
determines direction within this expanded family. The line \(v=0\) is
the current-only boundary shared by both families.

\par
\noindent\begin{minipage}{\linewidth}

Discount has a different status. For every \(0\leq\gamma<1\), choosing

\[
c=1+\gamma,\qquad \alpha=1+\gamma^2
\]

\end{minipage}\par

\par
\noindent\begin{minipage}{\linewidth}

produces

\[
G_+=I+J.
\]

\end{minipage}\par

For example, \(\gamma=0\) gives \(c=1\) and \(\alpha=1\), whereas
\(\gamma=0.5\) gives \(c=1.5\) and \(\alpha=1.25\). The models differ in
their current contribution and future decay but produce exactly the same
action. Varying discount continuously traces an entire curve of such
equivalents.

The same observation can therefore establish a forward property while
leaving discount undetermined along this curve. The distinction remains
even when observation is exact. For observations within the admissible
prediction set of the complete SR, coupling current and future weights
can reduce the compatible set, sometimes to a unique parameter value.
That precision depends jointly on the observations and the coupling
rule.

This example makes the relationship between general and special models
concrete. A numerical parameter can appear well determined within one
model and lose uniqueness when other admissible weights are released. A
property such as direction can nevertheless remain unchanged throughout
the expanded set. Property identification thus supplies a scientific
statement that can survive parameter variation.

\Needspace{6\baselineskip}
\subsubsection{3.3 A multiscale representation can have the appearance
of a single
discount}\label{a-multiscale-representation-can-have-the-appearance-of-a-single-discount}

\par
\noindent\begin{minipage}{\linewidth}

The same plane yields another result. Suppose a common neural mapping
carries several forward SRs with nonnegative weights, together with an
optional nonnegative current component. Their combined action is

\[
H(J)=r_0I+\int M_\gamma(J)\,\mu(d\gamma),
\qquad r_0\geq0,\quad\mu\geq0.
\]

\end{minipage}\par

\par
\noindent\begin{minipage}{\linewidth}

Every component can be expressed as \(uI+vJ\) on this plane. Adding them
still leaves only these two coefficients. Whenever the total action is
nonzero, it can therefore be written exactly as

\[
H(J)=a_{\mathrm{eff}}M_{\gamma_{\mathrm{eff}}}(J),
\qquad \gamma_{\mathrm{eff}}=v/u.
\]

\end{minipage}\par

A representation with several genuine horizons can thus appear on this
observation plane as a complete SR with one effective discount (Fig. 2;
Supplementary Result T16). The equality concerns the entire action, so
greater precision on the same plane continues to recover the same
effective model.

The effective discount has a clear descriptive role: it summarizes the
relative rotational component on this plane. For mechanistic
interpretation, the compatible set retains different compositions of
horizons. All can be forward while differing about how many scales exist
and how large they are. Continuous-family analysis therefore provides a
useful approach to multiscale SRs: establish the properties preserved
across possible compositions, then seek additional observations that
reveal differences between them.

\begin{figure}[!htbp]
\centering
\includegraphics[width=\linewidth,height=0.64\textheight,keepaspectratio]{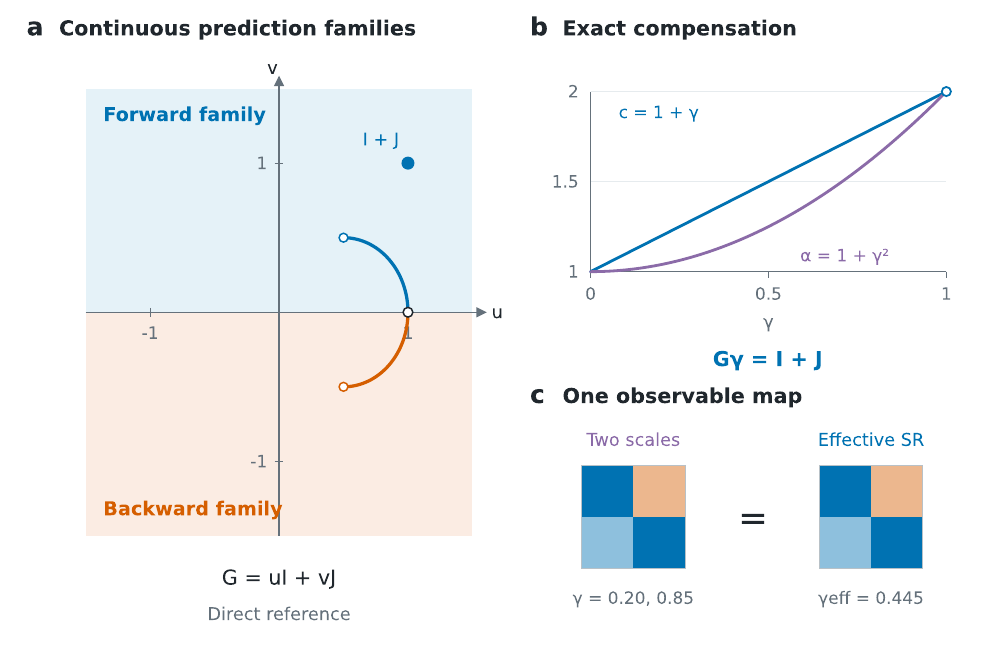}
\vspace{3pt}
\begin{minipage}{\linewidth}
\fontsize{9.2}{11.7}\selectfont
\setlength{\parskip}{3pt}

\textbf{Figure 2. Continuous prediction families separate a shared
property from a unique parameter value.} \textbf{a,} On a quarter-turn
task plane,
\(J=\left(\begin{smallmatrix}0&-1\\1&0\end{smallmatrix}\right)\) and a
known direct reference expose the action \(G=uI+vJ\). For
\(G_+=cI+\alpha J(I-\gamma J)^{-1}\) with \(c\in\mathbb R\),
\(\alpha\geq0\) and \(0\leq\gamma<1\), the forward family with a free
current-state coefficient fills \(v\geq0\); the backward family fills
\(v\leq0\). The shaded rectangle is a finite window onto these unbounded
half-planes. The curved lines show the more restricted unit-gain
complete SRs \(M_\gamma(\pm J)\); open ends mark the limit
\(\gamma\to1\). \textbf{b,} Within this family with a free current-state
coefficient, every allowed discount can be paired with \(c=1+\gamma\)
and \(\alpha=1+\gamma^2\) to give the same operator \(I+J\), marked in
a. All these explanations are forward, while their discounts differ
continuously. The marked operator is outside the positive-gain
complete-SR family for \(\gamma<1\), whose ratio obeys \(v/u=\gamma<1\).
\textbf{c,} Equal-weight complete SRs with discounts \(0.20\) and
\(0.85\), sharing the same feature map, give exactly the same
two-dimensional operator as one positively scaled complete SR. Its
effective discount is approximately \(0.445\); the effective gain is
given in the source data. The matrices display the same coefficients,
with blue positive and orange negative. These deterministic identities
connect property identification, parameter compensation and multiscale
equivalence. Supplementary Theorems T06 and T16 provide the complete
family statements.

\end{minipage}
\end{figure}

\Needspace{6\baselineskip}
\subsubsection{3.4 Reciprocal tasks add directional constraints between
learned
conditions}\label{reciprocal-tasks-add-directional-constraints-between-learned-conditions}

A direct reference supported the preceding half-plane result. We now
return to a reference that has itself been learned. We keep the
underlying neural mapping common across two conditions, change their
transition structures, and ask what information this experimental
constraint adds. We first consider complete SRs, then extend the
analysis to nonnegative mixtures and specified additional current
components.

\par
\noindent\begin{minipage}{\linewidth}

Again use a quarter-turn plane. Because \(J^2=-I\), a complete SR is

\[
M_\gamma(J)=\frac{I+\gamma J}{1+\gamma^2}.
\]

\end{minipage}\par

This is a positive scaling combined with a rotation through
\(\arctan\gamma\). Two forward SRs on the same task have relative angle
\(\arctan\gamma-\arctan\eta\), whose sign depends on their horizons.

\par
\noindent\begin{minipage}{\linewidth}

Now let the target task act as \(J\) on the common plane and the
reference task as \(-J\). Both conditions still predict forwards
relative to their own tasks, with target discount \(\gamma\) and
reference discount \(\eta\). The action from reference to target is

\[
T=aM_\gamma(J)M_\eta(-J)^{-1}.
\]

\end{minipage}\par

\par
\noindent\begin{minipage}{\linewidth}

The target has a positive angle and the reference a negative angle.
Taking their relative relationship therefore adds the angles:

\[
\phi=\arctan\gamma+\arctan\eta.
\]

\end{minipage}\par

As long as at least one discount is nonzero, the angle is positive. Two
backward mechanisms give the opposite sign. The order of target and
reference is fixed when interpreting the sign; reversing the comparison
reverses the relative angle.

The directional guarantee also extends to general real contraction
blocks of task contrasts. Denote the block by \(A\), and let the two
conditions implement \(A\) and \(A^\top\) in common coordinates while
maintaining positive gains and a shared neural mapping. The
antisymmetric part \(K=(A-A^\top)/2\) captures the directed action of
the task. When \(K\neq0\) and at least one discount is nonzero, two
complete forward SRs satisfy \(\langle T,K\rangle_F>0\), whereas two
backward SRs give a negative value. This result permits nonnormal tasks
and different horizons in the two conditions (Supplementary Result T08).
The scope of extensions with nonnegative additional current components
is described in Results 4.

\par
\noindent\begin{minipage}{\linewidth}

Implementation can be simplified further. Two complete transition graphs
need not reverse everywhere; the state relationships used for analysis
need to carry the reciprocal action. Consider eight states arranged in a
cycle. The first task advances one state at a time, and the second
advances three states. Their complete transition matrices are \(P\) and
\(P^3\). Along a predetermined pair of contrasts, the phases of the
eight states repeat four directions. A one-state advance then rotates
the plane through \(90^\circ\), whereas a three-state advance rotates it
through \(270^\circ\), or \(90^\circ\) in reverse. If \(C\) extracts
those two contrasts, then

\[
CP=JC,\qquad CP^3=-JC.
\]

\end{minipage}\par

Both tasks preserve this analysis space, allowing its action to be
described separately. This is a common reducing subspace (Fig. 3;
Supplementary Result T11). It provides a way to obtain reciprocal
information using the same stimuli organized into different sequences.
Multisequence tasks already offer an experimental setting for studying
context-dependent representations of the past and future {[}8{]}.
Common-subspace analysis identifies explicit task relationships capable
of supporting the present identification guarantee.

\Needspace{6\baselineskip}
\subsubsection{3.5 Which observations remain exclusive when mechanisms
can switch
direction?}\label{which-observations-remain-exclusive-when-mechanisms-can-switch-direction}

Changing the task can also change the mechanism participants use. We
therefore expand the candidates to four combinations: both target and
reference are forward (FF), both are backward (BB), the target is
forward and the reference backward (FB), or the target is backward and
the reference forward (BF). Forward and backward are defined relative to
each condition's own task.

In the \(J,-J\) tasks, let each condition use a complete SR, allow its
discount to range over \([0,g]\) with \(g<1\), and let positive overall
gains vary freely. Set \(h=\arctan g\). Calculating the relative angles
generated by all parameters gives the exact ranges

\begin{longtable}[]{@{}ll@{}}
\toprule\noalign{}
Mechanisms in the two conditions & Complete relative-angle range \\
\midrule\noalign{}
\endhead
\bottomrule\noalign{}
\endlastfoot
FF & \([0,2h]\) \\
BB & \([-2h,0]\) \\
FB or BF & \([-h,h]\) \\
\end{longtable}

The table translates each mechanistic label into its complete empirical
predictions (Fig. 3; Supplementary Result T13). Over the full domain of
discounts below one, \(30^\circ\) can be produced by two forward angles,
\(15^\circ+15^\circ\), or by a directional switch,
\(40^\circ-10^\circ\). With admissible positive gains, the explanations
can produce the same relative operator. A comparison restricted to FF
and BB would omit the second compatible mechanism.

The expanded families also leave clear exclusive regions. Each complete
SR rotates by less than \(45^\circ\), so a combination of one forward
and one backward mechanism has relative angle within
\((-45^\circ,45^\circ)\). A positive angle strictly greater than
\(45^\circ\) excludes both switching explanations and BB; the negative
outer region supports a common backward direction. With a shared upper
bound \(g<1\), the boundaries contract to \(\pm h\). Requiring a strict
crossing of the boundary also defines a clear geometric target for
inference with finite error.

The role of continuous families is particularly visible here. Mechanisms
need not be separated everywhere: the location of the current
observation determines the available conclusion. Overlap retains several
explanations, whereas an outer region supports a shared property.
Deriving this distinction over complete parameter ranges makes it
directly useful for experimental design and uncertainty analysis.

The result extends to a condition containing several forward and
backward complete SRs, provided their weights and any additional current
contribution are nonnegative and all components share the neural
mapping. For a nonzero total action, the result remains \(uI+vJ\), with
\(u>0\) and \(|v|\leq gu\). The same angle ranges can therefore be
organized by each condition's net direction. The positive outer region
requires both conditions to be net forward; the negative outer region
requires both to be net backward (Supplementary Result T14). This
identifiable property permits components pointing in the opposite
direction. It concerns their combined action. Multiscale composition
remains in the compatible set, while the common directional constraint
has become stronger.

\begin{figure}[!htbp]
\centering
\includegraphics[width=\linewidth,height=0.64\textheight,keepaspectratio]{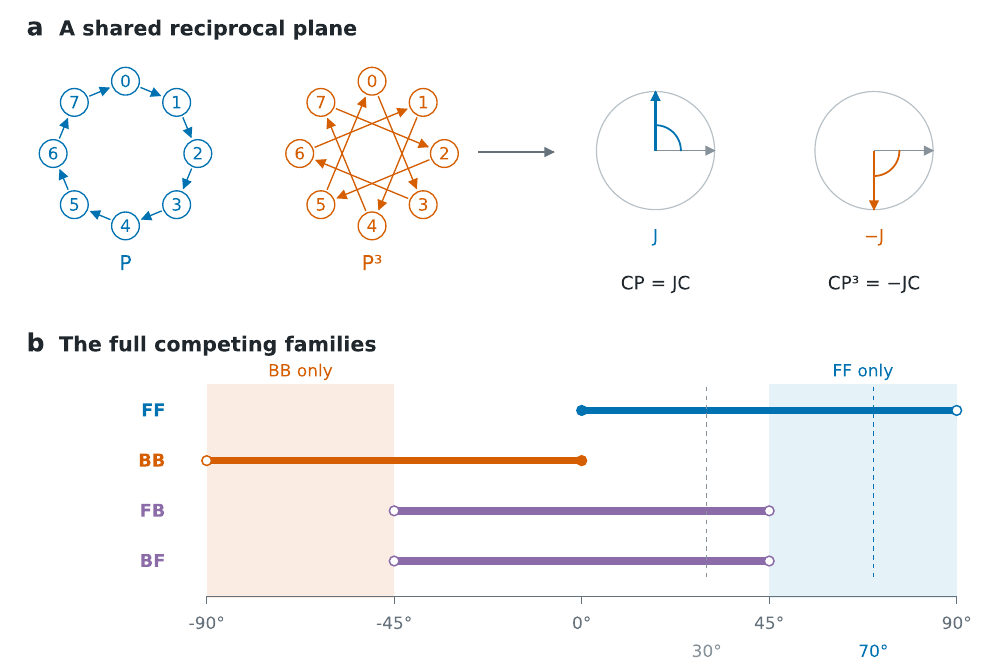}
\vspace{3pt}
\begin{minipage}{\linewidth}
\fontsize{9.2}{11.7}\selectfont
\setlength{\parskip}{3pt}

\textbf{Figure 3. Reciprocal task structure creates regions that exclude
a change of direction between conditions.} \textbf{a,} One-step and
three-step transitions on the same labelled eight-state cycle are \(P\)
and \(P^3\). A predetermined orthonormal contrast map \(C\) obeys
\(CP=JC\) and \(CP^3=-JC\). The two full transition matrices therefore
supply opposite quarter-turn actions on a common reducing plane. This
plane is defined by the task, and the two full matrices need not be
transposes. \textbf{b,} Fix the target task as \(J\) and the reference
task as \(-J\), with common feature mapping, positive overall gains and
pure complete SRs with discounts in \([0,1)\). The relative angle ranges
are \([0,90^\circ)\) for FF, \((-90^\circ,0]\) for BB, and
\((-45^\circ,45^\circ)\) for FB and BF; letters specify forward or
backward coding in the target and reference conditions. Open circles
mark unattained endpoints. The grey line at \(30^\circ\) intersects both
FF and switching families. The blue line at \(70^\circ\) intersects only
FF. Shading marks the strict outer regions used for robust exclusion of
switching. With a prespecified upper discount bound \(g<1\), replace
\(45^\circ\) by \(\arctan g\) and \(90^\circ\) by \(2\arctan g\), and
include the appropriate closed endpoints. Nonnegative complete-SR
mixtures sharing the same feature map retain corresponding net-direction
conclusions. Supplementary Theorems T08–T09 and T11–T14 state the
general conditions.

\end{minipage}
\end{figure}

\Needspace{6\baselineskip}
\subsubsection{3.6 A task-compatible readout preserves the information
needed for
direction}\label{a-task-compatible-readout-preserves-the-information-needed-for-direction}

These results identify useful relationships between actions. Measurement
must next preserve them across many neural channels. Recovering an
arbitrary complete operator requires the reference to span every state
direction to be recovered. When the question concerns only a sign or
angle, less information may suffice (Supplementary Result T10).

We first extract the common plane from the task structure, then select a
template using training data and freeze it before formal comparison. The
readout turns patterns on that plane into two numbers. Its defining
requirement is compatibility with the task: applying a task action and
then reading it out gives the same relationship as reading out first and
then applying the corresponding two-dimensional action.

\par
\noindent\begin{minipage}{\linewidth}

Writing the linear readout as \(z\), compatibility is

\[
z\{(uI+vJ)X\}=(uI+vJ)z(X).
\]

\end{minipage}\par

One construction takes inner products of a pattern with a training
template and with its \(J\)-rotated version. The templates supply two
comparison axes separated by \(90^\circ\), preserving the scaling and
rotation present in the candidate action. The full construction and its
commutation identity are given in Methods and Supplementary Result T12.

\par
\noindent\begin{minipage}{\linewidth}

Let the readout of the population reference mean be \(b\) and that of
the target be \(y\). If the original patterns share the relation
\(T=uI+vJ\), then the readouts still satisfy

\[
y=(uI+vJ)b.
\]

\end{minipage}\par

\par
\noindent\begin{minipage}{\linewidth}

Their signed area is

\[
\det[b,y]=v\|b\|^2.
\]

\end{minipage}\par

Whenever the true reference projection \(b\) is nonzero, the area
preserves the sign of \(v\). Together with the dot product
\(b^\top y=u\|b\|^2\), it also yields the relative angle. A pair of
task-compatible coordinates can therefore preserve direction, while full
reference rank belongs to the stronger goal of recovering an arbitrary
operator (Fig. 4).

The readout selects information around the scientific question. The
training template need not equal the true reference, but the population
reference must have a nonzero projection onto the chosen comparison
axes. Additional templates can improve visibility or test a shared
action, with all templates retained within the same repeated unit.
Mechanisms that are already equal throughout the task plane remain equal
under additional readouts of that plane; separating them requires
another propagation relationship.

Candidate comparison can also be restricted to the common prediction
space actually used by the candidates. Directions unrelated to their
differences need not consume the same error budget. A common task plane
specifies the experimental action, a compatible readout preserves that
action, and a common prediction space focuses comparisons on the
relevant components. Each aligns the information requirement with the
question being asked.

\Needspace{6\baselineskip}
\subsubsection{3.7 Joint uncertainty brings compatible sets to finite
measurements}\label{joint-uncertainty-brings-compatible-sets-to-finite-measurements}

So far, the relationships have been exact. With finite measurements,
reference and target patterns both vary around their population means,
and errors within the same repeated unit can be correlated. Directional
inference needs to carry these variations into a common compatible set.

\par
\noindent\begin{minipage}{\linewidth}

Let the formal observations be repeated pairs \((b_i,y_i)\). A candidate
action \(T_\theta\) predicts that the target mean equals the transformed
reference mean. We can therefore examine the residual

\[
r_i(\theta)=y_i-T_\theta b_i.
\]

\end{minipage}\par

Under the candidate relationship, its population mean is zero. Residual
covariance includes target error, reference error and their within-pair
association. If the reference varies substantially, the candidate action
multiplying it also changes the resulting uncertainty. Joint treatment
retains this dependence.

Given independently trained and frozen tasks, templates and candidate
spaces, we invert a Hotelling mean test to retain every compatible
continuous candidate. The stated sampling conditions are independent and
identically distributed Gaussian pairs, a positive-definite residual
covariance, and a sample size exceeding residual dimension. Write the
retained set as \(\widehat{\mathcal C}_\alpha\). When the true mechanism
belongs to the prespecified candidate space, its probability of
retention is \(1-\alpha\) (Methods; Supplementary Result T26).

\par
\noindent\begin{minipage}{\linewidth}

A property is declared using the same principle as before: the retained
set must be nonempty, and all its explanations must agree about the
property. If the true candidate is retained, their shared property
necessarily agrees with it. Consequently,

\[
\Pr\{\text{a property is declared and is wrong}\}\leq\alpha.
\]

\end{minipage}\par

The guarantee connects continuous model families directly to a
scientific conclusion. It controls the probability that the procedure
makes an erroneous declaration; error conditional on having made a
declaration is a separate statistical target. Different directional
labels are retained even when they generate the same operator, so an
exact alias naturally prevents a unique directional declaration.

The analysis admits several informative outcomes. If every compatible
candidate is forward, a forward property can be declared. If opposing
directions remain, directional ambiguity is retained. If no candidate is
compatible, the specified mechanism and observation relationship require
examination. If the reference has no visible projection or the
repetition structure is insufficient, the corresponding information gap
is reported. Distinguishing these outcomes allows even an inconclusive
experiment to identify what information is needed next.

Error control also does not require complete separation between the
families everywhere. Their global minimum distance may be zero because
some boundaries intersect, while the current observation remains far
from every opposing property. Our separation results express such local
judgments through error neighbourhoods and candidate distances
(Supplementary Result T25). In application, windows, templates and task
choices are fixed using independent training, and repeated units are
defined by acquisition. Results 6 connects these requirements to actual
measurements.

Continuous families thus specify the explanations to retain; experiments
supply constraints across conditions; task-compatible readouts preserve
the relevant action; and joint uncertainty determines which candidates
finite data can exclude. Direction and horizon composition already have
different identification status. We next examine how the guarantees
change with model and measurement assumptions, before seeking
information that can recover the temporal weights themselves.

\begin{figure}[!htbp]
\centering
\includegraphics[width=\linewidth,height=0.64\textheight,keepaspectratio]{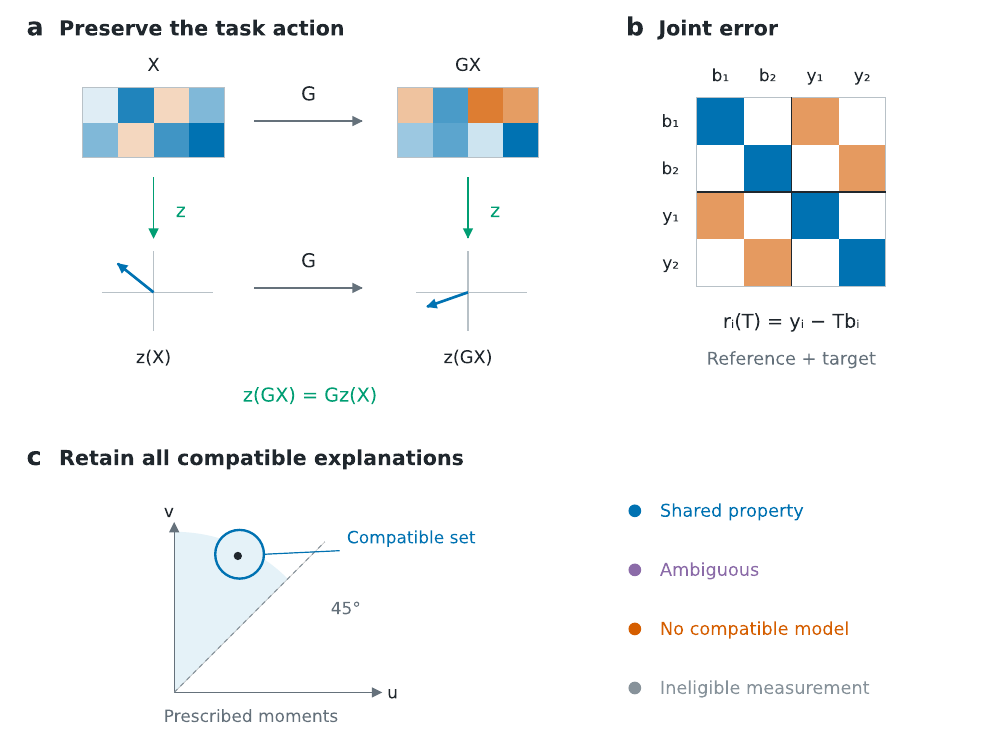}
\vspace{3pt}
\begin{minipage}{\linewidth}
\fontsize{9.2}{11.7}\selectfont
\setlength{\parskip}{3pt}

\textbf{Figure 4. Task-compatible readout carries a mechanism relation
into a low-dimensional statistical problem.} \textbf{a,} A frozen
template \(R\) defines
\(z(X)=(\langle R,X\rangle_F,\langle JR,X\rangle_F)^\top/\|R\|_F\). For
\(G=uI+vJ\), the readout commutes with the task action: \(z(GX)=Gz(X)\).
The displayed matrices and coordinate vectors use prescribed numerical
inputs and \(G=0.5I+0.8J\). With a nonzero true reference projection
\(b\), the oriented area obeys \(\det(b,Gb)=v\|b\|^2\). \textbf{b,}
Reference and target variation enter together through
\(r_i(T)=y_i-Tb_i\). The displayed joint covariance has diagonal blocks
\(0.04I_2\) and cross-blocks \(-0.025I_2\); blue and orange indicate
positive and negative entries. \textbf{c,} An analytic example uses
\(\bar b=(1,0)^\top\), \(\bar y=1.2(\cos65^\circ,\sin65^\circ)^\top\),
\(n=24\) and \(\alpha=0.05\). Inverting the candidate-specific
two-dimensional residual test over \(T=uI+vJ\) gives the displayed
compatible set, wholly above \(v=u\). In the four-family experiment of
Fig. 3, this set lies in the FF region. The construction uses prescribed
sufficient statistics. A scientific outcome depends on the entire
retained set: a common property, unresolved alternatives, or failure of
an adequately constrained model family to fit. Measurement eligibility
is assessed from reference visibility and sampling design. The nominal
error guarantee assumes independent training and genuinely iid Gaussian
paired test units. Supplementary Theorems T10, T12 and T25–T28
distinguish residual inversion, joint mean coverage and measurement
qualification.

\end{minipage}
\end{figure}

\Needspace{7\baselineskip}
\subsection{4. What determines the scope of a mechanistic
guarantee?}\label{what-determines-the-scope-of-a-mechanistic-guarantee}

Direction now has a precise inferential meaning: within a specified
task, reference relation and candidate family, do the explanations that
remain all have a forward or backward property? This question can be
answered because the experimental relation and the model constraints
jointly rule out some possibilities. Understanding how those constraints
work also explains the scope of the guarantee. We next change the task,
the weights and the recording process in turn, and examine how the
conclusion changes with them.

\Needspace{6\baselineskip}
\subsubsection{4.1 Direction needs a shared task coordinate
system}\label{direction-needs-a-shared-task-coordinate-system}

“Forward” is always relative to a particular relation between states.
If the participant's internal transition structure is entirely free, a
forward mechanism using one transition can make the same predictions as
a backward mechanism using its time reversal. Formally, if the allowed
internal transitions are closed under time reversal, the forward and
backward families have identical observation sets (Supplementary
Proposition T05). What is missing in this case is an anchor for
direction, beyond a precise estimate of the neural patterns.

Experimental transition manipulations, sequence-memory tests and
behavioural choices can provide independent evidence for that anchor.
They constrain which state relations the participant uses.
Cross-condition comparisons also require a shared neural mapping: the
same state components must enter the recordings through a common set of
underlying relations. Fixed electrodes and stimulus sets contribute
experimental control; the common mapping is supported by these controls
together with reference measurements. Both the task and the mapping
therefore have explicit empirical roles in the model.

\Needspace{6\baselineskip}
\subsubsection{4.2 Freedom in the current response changes the
reciprocal
guarantee}\label{freedom-in-the-current-response-changes-the-reciprocal-guarantee}

\par
\noindent\begin{minipage}{\linewidth}

Complete SR binds the current and predictive terms by one rule. The
reciprocal guarantee in the previous section, and several extensions
with an additional nonnegative current component, use that structure.
Allowing the current weight and predictive gain to vary independently
expands the candidates to

\[
G_\sigma=cI+\alpha N_\gamma(\sigma J),
\qquad N_\gamma(A)=A(I-\gamma A)^{-1}.
\]

\end{minipage}\par

Here, \(\sigma=+1\) and \(-1\) denote forward and backward action
relative to the task.

With two learned conditions, this expansion can restore an exact
direction-reversal alias. Take \(\gamma=1/2\) and \(\alpha=5\). A
forward explanation with current weight \(c=1\) produces \(-I+4J\) and
\(-I-4J\) in the two reciprocal conditions. A backward explanation with
\(c=3\) produces \(I-4J\) and \(I+4J\). If the second explanation uses
the negative of the first explanation's common mapping, all plane
patterns in both conditions remain unchanged (Supplementary
Counterexample T07). Each explanation has an internally shared mapping,
although the explanations assign opposite mechanism directions.

This result has a straightforward relation to the directly referenced
half-planes. A direct reference anchors the underlying mapping.
Comparing two learned conditions still allows different explanations to
use different common mappings. The available information has changed.
Complete SR with a nonnegative additional current term retains stronger
constraints; its reciprocal sign guarantee extends to two-dimensional
blocks, normal blocks of any dimension and square-zero blocks
(Supplementary Proposition T09). How the current component enters a
model should therefore be specified alongside its discount domain.

\Needspace{6\baselineskip}
\subsubsection{4.3 Information about the past can originate in the
recording
process}\label{information-about-the-past-can-originate-in-the-recording-process}

\par
\noindent\begin{minipage}{\linewidth}

A backward pattern has another possible source. Suppose the neural
system encodes only the current state at each moment, but the recorded
response retains activity from previous stimuli. One response has not
disappeared when the next stimulus arrives. Conditional on the current
state, previous states are distributed according to the time reversal
\(P^*\). The mean recorded pattern can consequently take the form

\[
\mathbb E[Y_t\mid S_t]
=\sum_{\ell\geq0}h_\ell(P^*)^\ell B,
\]

\end{minipage}\par

where \(h_\ell\) weights the response from \(\ell\) steps ago.
Geometrically decaying weights produce a backward-SR form (Supplementary
Theorem T23). The same matrix expression now describes the recording's
history rather than an internal computation about the past.

This result separates two notions of time: propagation through a task is
indexed by state transitions, whereas measurement persistence depends on
elapsed physical time. Varying presentation intervals, estimating an
independent response kernel and arranging independent probe trials can
provide information that distinguishes them. For a stable, absolutely
summable linear history kernel, independent and identically distributed
probes make the average contribution of past states independent of
current identity. Removing the common state component then removes this
source of directional structure. This requires actual independence
between past and current identities; a randomly ordered sequence does
not establish it by itself. Reciprocal tasks also reverse the
conditional relations in measurement history, so history control and
reciprocal manipulation serve distinct purposes.

\Needspace{6\baselineskip}
\subsubsection{4.4 A property may be identified while other model claims
remain
testable}\label{a-property-may-be-identified-while-other-model-claims-remain-testable}

On a single plane, every target vector \(y\) can be written uniquely as
\(y=(uI+vJ)b\) for any nonzero reference \(b\). When the current term
and predictive gain are free, the union of the forward and backward
families can describe every such pair of means. The sign of \(v\)
retains its directional meaning within that family, but the pair of
means leaves no residual constraint on the fit of the expanded model as
a whole (Supplementary Theorem T06).

Two scientific questions therefore need to be distinguished: identifying
a property within a model family, and testing whether that family
accounts for the data. Additional independent templates can test whether
the same action holds across readouts. Task blocks with different
propagation properties can test whether one parameter set explains
several relations simultaneously. The latter also offer a route out of
the single-scale/multiscale alias: operators that are exactly equal on
one plane will remain equal as repeated measurement of that plane
becomes more precise.

Structural identification also makes demands on precision. A weak
reference, a predictive component close to zero or nearly dependent
propagation shapes can place competitors close together. More effective
independent repetitions can reduce uncertainty, but a decision still
depends on the distance from the present observation to the competing
family. Intersection elsewhere in two families does not prevent this
observation from lying in an identifiable region. Conversely, distinct
ideal directions need not be separated well enough in every recording.
Continuous families and joint uncertainty make these two questions
explicit (Supplementary Propositions T25–T28).

\Needspace{7\baselineskip}
\subsection{5. From directional properties to discounts and temporal
weights}\label{from-directional-properties-to-discounts-and-temporal-weights}

The preceding results leave a constructive question. If an observation
supports a direction, what more is needed to determine how far it
predicts, or how it combines different future distances? The answer
depends on the resolution of the desired explanation. Some observations
first constrain a parameter range. Other tasks make different discounts
produce independent shapes. A finite-memory design makes individual lags
visible. We consider these possibilities in turn.

\Needspace{6\baselineskip}
\subsubsection{5.1 Directional regions already contain partial
quantitative
information}\label{directional-regions-already-contain-partial-quantitative-information}

\par
\noindent\begin{minipage}{\linewidth}

For two pure complete forward SRs on a reciprocal quarter-turn plane,

\[
\phi=\arctan\gamma+\arctan\eta.
\]

\end{minipage}\par

\par
\noindent\begin{minipage}{\linewidth}

Suppose the relative angle is exactly \(70^\circ\). Because both
discounts are less than one, each contribution is less than
\(45^\circ\). To sum to \(70^\circ\), each must also exceed
\(25^\circ\). Hence

\[
\gamma>\tan25^\circ\simeq0.4663,
\qquad \eta>\tan25^\circ\simeq0.4663.
\]

\end{minipage}\par

This reasoning requires no choice of a best-fitting point. The
compatible discounts still form a continuous curve, but every point on
it excludes short horizons (Figure 5a). The bounds are sharp: as one
discount approaches one, the other can approach its lower bound.
Supplementary Theorem T15 gives the full parameter set for a general
angle and a common discount ceiling.

For measured data, the joint compatibility set can be projected onto
each discount axis to report the values that remain possible. If the
candidates are multiscale mixtures, the same angular constraints concern
effective phase ratios. Constraining each constituent horizon requires
observations that distinguish kernel shape. Partial identification
therefore states both what is known and where further information is
needed.

\Needspace{6\baselineskip}
\subsubsection{5.2 Three propagation shapes determine when parameters
are
unique}\label{three-propagation-shapes-determine-when-parameters-are-unique}

\par
\noindent\begin{minipage}{\linewidth}

On a single plane, changing the discount can be compensated by the
current weight and predictive gain. To prevent that compensation, a task
must make different propagation steps leave independent shapes in the
recordings. For a specified direction branch, a known task \(P\) and a
population direct reference \(B\), consider

\[
Y=cB+\alpha P(I-\gamma P)^{-1}B,
\qquad c\in\mathbb R,\quad\alpha>0,\quad0\leq\gamma<1.
\]

\end{minipage}\par

\(B\) is the direct shape, \(PB\) is its one-step propagation and
\(P^2B\) is its two-step propagation. We prove that \(c,\alpha,\gamma\)
are globally structurally identifiable if and only if these three
matrices are linearly independent (Supplementary Theorem T17).
Independence is assessed by vectorizing each matrix and comparing the
resulting three shapes.

Why three? Comparing the observations from two parameter sets and
clearing the two inverse matrices gives a linear combination of \(B\),
\(PB\) and \(P^2B\). If these shapes are independent, each coefficient
must vanish separately, which forces the parameters to agree. If the
shapes are dependent, propagation occupies too small a space, and
changes in the current term and predictive gain can absorb a change in
discount. The complete proof establishes both the necessary and the
sufficient direction.

This condition gives experimental design a concrete target. Additional
channels may expose more propagation shapes, but channel count is not
the condition itself. A reference with few channels that preserves
independent propagation shapes can carry more parameter information than
a high-dimensional reference whose shapes repeat. Parameter recovery
depends on those shapes and their stability.

\Needspace{6\baselineskip}
\subsubsection{5.3 Two different planes provide a shared
constraint}\label{two-different-planes-provide-a-shared-constraint}

Two task planes with different rotation properties give an explicit
realization. On the quarter-turn plane, many parameter sets can produce
\(I+J\). Requiring the same parameters to explain a second plane, with a
different rotation angle, adds a new demand: the original compensation
must now preserve the second observation as well.

\par
\noindent\begin{minipage}{\linewidth}

Let the two task blocks be \(A_j=a_jI+\beta_jJ\), with
\(a_j^2+\beta_j^2=1\), \(\beta_j>0\) and \(a_1\neq a_2\). When
\(c,\alpha,\gamma\) are shared, their rotational coefficients are

\[
v_j=\frac{\alpha\beta_j}{1-2a_j\gamma+\gamma^2}.
\]

\end{minipage}\par

The ratio of \(v_1/\beta_1\) to \(v_2/\beta_2\) removes the common
predictive gain. The remaining ratio uniquely determines the discount in
its allowed domain. We then recover \(\alpha\) and obtain \(c\) from the
non-rotational component of each plane (Supplementary Theorem T18;
Figure 5b). The \(90^\circ\) and \(45^\circ\) Fourier planes of an
eight-state cycle realize this structure.

The second plane supplies another opportunity: the current weight
calculated independently from the two blocks must agree. This is an
additional prediction that can fail. More information therefore sharpens
parameter estimation and places the model under further test. Shared
parameters are central to this design. If each plane can select all its
own parameters, the cross-plane constraint disappears.

\begin{figure}[!htbp]
\centering
\includegraphics[width=\linewidth,height=0.64\textheight,keepaspectratio]{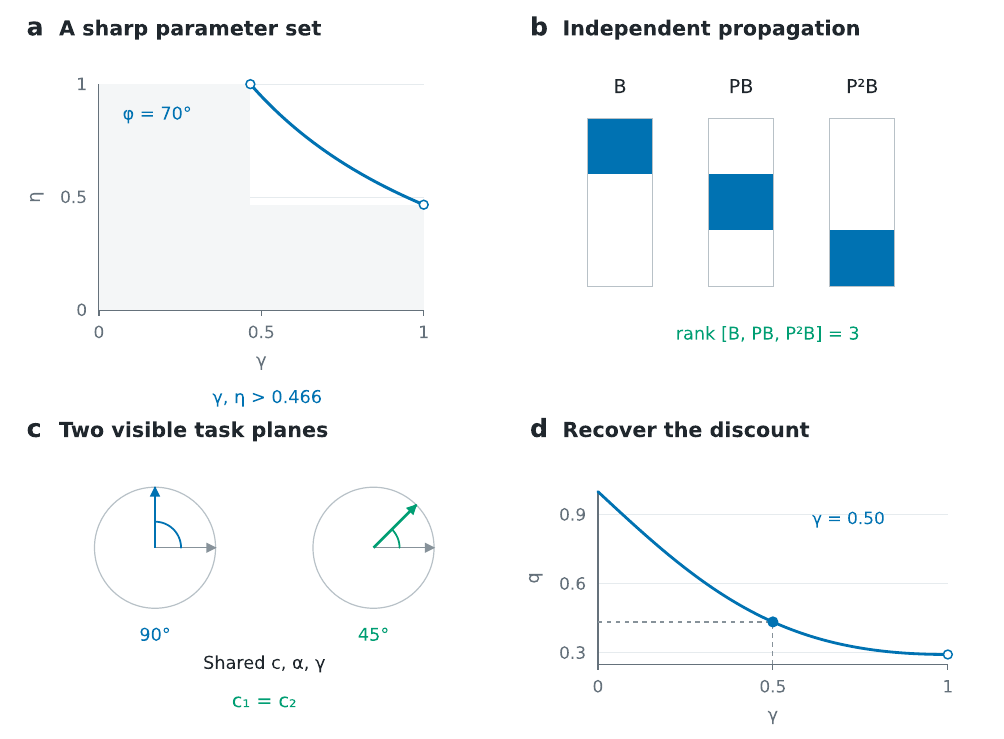}
\vspace{3pt}
\begin{minipage}{\linewidth}
\fontsize{9.2}{11.7}\selectfont
\setlength{\parskip}{3pt}

\textbf{Figure 5. Additional propagation information refines a direction
claim into parameter constraints.} \textbf{a,} For two pure forward
complete SRs in the reciprocal quarter-turn experiment, an exact
relative angle of \(70^\circ\) gives
\(\arctan\gamma+\arctan\eta=70^\circ\). The curve is the complete
compatible parameter set for \(0\leq\gamma,\eta<1\). Both discounts
exceed the sharp lower infimum \(\tan25^\circ\approx0.4663\); open
endpoints denote limits. Grey areas are excluded by these marginal
bounds. \textbf{b,} For a specified direction branch with known task
\(P\) and direct reference \(B\), the model
\(Y=cB+\alpha P(I-\gamma P)^{-1}B\), \(c\in\mathbb R\), \(\alpha>0\),
\(0\leq\gamma<1\), has unique parameters exactly when the three
vectorized matrices \(B,PB,P^2B\) are linearly independent. The reduced
example \(B=e_1\), \(PB=e_2\), \(P^2B=e_3\) can be embedded in the
finite-memory task of Fig. 6; it uses one known reference column.
\textbf{c,} The same eight-state cycle supplies observable \(90^\circ\)
and \(45^\circ\) rotation blocks. Shared \(c,\alpha,\gamma\) must
account for both. After parameter recovery, the two estimates of \(c\)
must coincide, leaving a further model check. \textbf{d,} Their
normalized rotation ratio is \(q=1-\sqrt2\gamma/(1+\gamma^2)\), which is
strictly decreasing on the allowed interval. The point marks
\(\gamma=0.5\) and \(q=0.4343146\). With \(t=(1-q)/\sqrt2\), the inverse
is \(\gamma=2t/(1+\sqrt{1-4t^2})\). These are structural results for
observable coefficients; finite-data precision depends on reference and
coefficient uncertainty. Supplementary Theorems T15 and T17–T18 provide
the proofs.

\end{minipage}
\end{figure}

\Needspace{6\baselineskip}
\subsubsection{5.4 A finite-memory task separates future
lags}\label{a-finite-memory-task-separates-future-lags}

If the question concerns the shape of the temporal weights themselves,
we can arrange a task that separates the lags directly. Let each state
be a four-bit word, such as \(0101\). At each step, remove the first bit
and append a random bit, producing either \(1010\) or \(1011\) with
equal probability. After four steps, every original bit has been
replaced.

The sixteen words form a binary de Bruijn transition graph {[}27{]}.
Take four prespecified contrasts, each comparing states in which one bit
is zero with states in which it is one. The task acts on these contrasts
as a lower-shift matrix \(N\), with \(N_{i+1,i}=1\) and all other
entries zero. It satisfies \(N^4=0\): after four steps, the initial
information has disappeared from this contrast space, while the
stochastic task continues to evolve (Figure 6a; Supplementary
Proposition T19).

\par
\noindent\begin{minipage}{\linewidth}

We call the sequence of weights across prediction steps a temporal
kernel. On a cycle, a later lag can return to the same propagation shape
after another circuit, so coefficients in a finite basis may combine
contributions from the more distant tail. The finite-memory block
separates this relation explicitly: after its memory length, the initial
information disappears from the selected contrasts. Any temporal kernel
on the observable block becomes

\[
f(N)=w_0I+w_1N+w_2N^2+w_3N^3.
\]

\end{minipage}\par

Current, one-step, two-step and three-step contributions now occupy
different matrix positions. One temporal weight can no longer be changed
and concealed solely by adjusting another while preserving the entire
observable action. A qualified direct reference and visibility of the
corresponding operator directions allow these coefficients to be read
separately.

\Needspace{6\baselineskip}
\subsubsection{5.5 Temporal kernels directly test single-scale and
multiscale
relations}\label{temporal-kernels-directly-test-single-scale-and-multiscale-relations}

\par
\noindent\begin{minipage}{\linewidth}

A single complete SR applies one geometric rule across lags. Its first
three positive-lag weights must satisfy

\[
w_2^2=w_1w_3.
\]

\end{minipage}\par

\par
\noindent\begin{minipage}{\linewidth}

This equality removes overall scale and leaves the current term aside.
For same-direction nonnegative mixtures whose scales share one neural
mapping, \(w_h=\int\gamma^h\mu(d\gamma)\) instead gives

\[
w_2^2\leq w_1w_3.
\]

\end{minipage}\par

\par
\noindent\begin{minipage}{\linewidth}

When \(w_1>0\), the difference has a direct interpretation:

\[
\frac{w_1w_3-w_2^2}{w_1^2}
=\operatorname{Var}_{\nu}(\gamma),
\qquad\nu(d\gamma)=\frac{\gamma\mu(d\gamma)}{w_1}.
\]

\end{minipage}\par

It is the variance of discounts reweighted by their contribution at
positive lags. Greater dispersion of the contributing predictive
horizons increases this quantity (Figure 6c; Supplementary Theorem T20).
Relative to the effective discount available on one rotation plane, the
finite-memory block provides a direct test of temporal-weight shape.

The task's memory length determines the observable range. A four-bit
task exposes three positive lags; a longer binary-memory task extends
that range. A zero-discount component contributes no positive-lag weight
and remains invisible to these quantities. Inferences about the infinite
tail require additional kernel structure or more observable lags.

\Needspace{6\baselineskip}
\subsubsection{5.6 A learned reference can still permit recovery of the
target
kernel}\label{a-learned-reference-can-still-permit-recovery-of-the-target-kernel}

The preceding kernel readout used a direct reference. We now return to
the difficulty in Section 2: can the target weights be recovered when
the reference has itself been learned? In the finite-memory design, the
triangular structure of a reverse reference provides a route.

\par
\noindent\begin{minipage}{\linewidth}

Let the target be \(f(N)\) and the unknown learned reference be
\(q(N^\top)\), with current coefficient \(q_0\neq0\). Their relative
action is

\[
T=af(N)q(N^\top)^{-1}.
\]

\end{minipage}\par

\par
\noindent\begin{minipage}{\linewidth}

Because \(N^\top\) shifts upwards, it annihilates the first basis
vector. The reference inverse therefore only rescales this vector by
\(1/q_0\). The first column of the relative operator satisfies

\[
T_{h+1,1}=\frac{af_h}{q_0}.
\]

\end{minipage}\par

The reference changes overall scale but preserves the target's relative
lag weights in this column. Whenever these entries are observable, the
relative shape of the target's finite kernel can be recovered; a
directional sign interpretation uses \(a/q_0>0\). For two pure complete
SRs, additional matrix relations separately determine the target and
reference discounts (Figure 6d; Supplementary Theorem T21).

A learned reference thus has two consequences. In some tasks, it makes
opposite mechanisms produce the same relative action. In others, known
structure allows target and reference to leave separately readable
traces. The decisive issue is which relations the observation preserves.

\begin{figure}[!htbp]
\centering
\includegraphics[width=\linewidth,height=0.64\textheight,keepaspectratio]{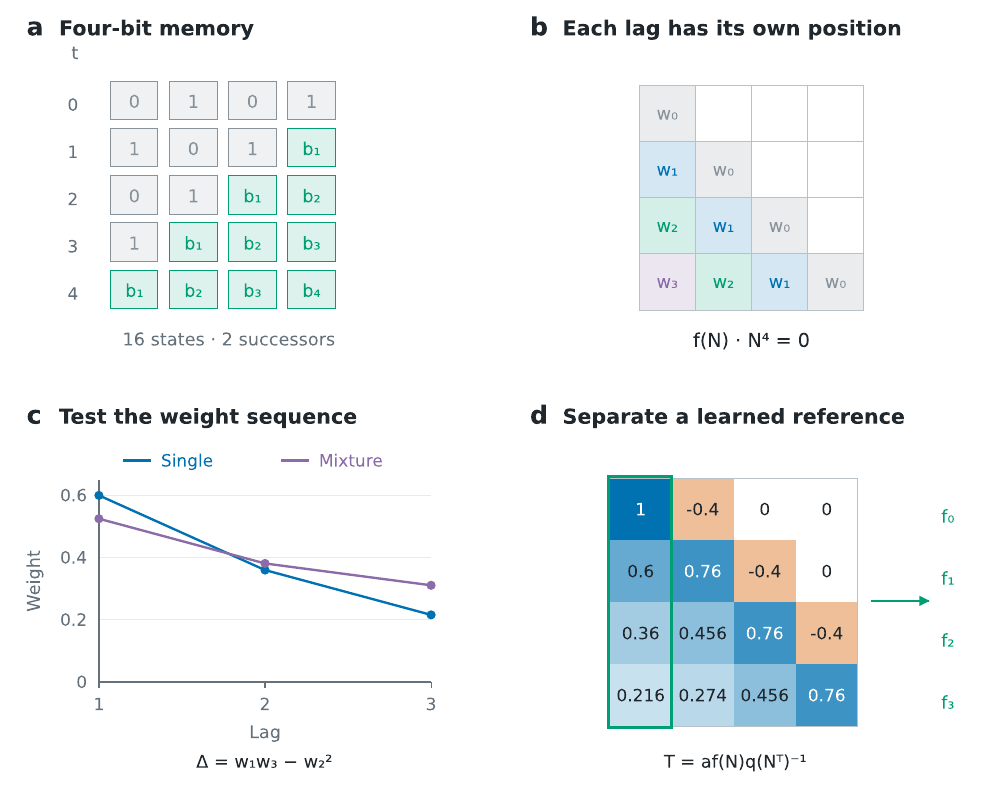}
\vspace{3pt}
\begin{minipage}{\linewidth}
\fontsize{9.2}{11.7}\selectfont
\setlength{\parskip}{3pt}

\textbf{Figure 6. A finite-memory task makes the temporal kernel
visible.} \textbf{a,} Each state is a four-bit word. Every step discards
the leading bit and appends an independent fair bit \(b_t\). All sixteen
words form a doubly stochastic de Bruijn task with two outgoing
transitions per state. The illustrated path shows how the initial four
bits are replaced. \textbf{b,} Predetermined bit contrasts give the
lower-shift block \(N_{i+1,i}=1\), with \(N^4=0\). Hence any kernel
restricts to \(f(N)=w_0I+w_1N+w_2N^2+w_3N^3\), and different positive
lags occupy different subdiagonals. The full stochastic process
continues after the initial contrast information has vanished.
\textbf{c,} A single complete SR with \(\gamma=0.6\) has weights
\((0.6,0.36,0.216)\) and \(\Delta=w_1w_3-w_2^2=0\). A shared-map
nonnegative mixture with equal weights at \(\gamma=0.2\) and \(0.85\)
gives \((0.525,0.38125,0.3110625)\) and \(\Delta=0.01795625\). In
general \(\Delta\geq0\), and \(\Delta/w_1^2\) is the positive-lag
reweighted discount variance when \(w_1>0\). The finite visible weights
leave zero-discount mass and later lags unresolved. \textbf{d,} With a
learned reverse-reference kernel, \(T=af(N)q(N^\top)^{-1}\) has first
column \(T_{h+1,1}=af_h/q_0\) for \(q_0\neq0\). The highlighted column
therefore retains the target kernel up to scale. The example uses target
discount \(0.6\), reverse-reference discount \(0.4\) and gain one;
displayed entries are rounded, while the first column is
\((1,0.6,0.36,0.216)^\top\). In the pure SR subfamily,
\(\gamma=T_{21}/T_{11}\) and \(\eta=-T_{12}/T_{11}\) recover both
discounts. Direction interpretation requires \(a/q_0>0\) and visibility
of the relevant operator entries. All panels are deterministic
constructions. Supplementary Theorems T19–T21 give the general results.

\end{minipage}
\end{figure}

\Needspace{6\baselineskip}
\subsubsection{5.7 Zero net direction still leaves mechanistic questions
to
answer}\label{zero-net-direction-still-leaves-mechanistic-questions-to-answer}

A zero directional statistic also invites finer questions. One mechanism
forms forward and backward maps at the same discount and then mixes them
equally. Another first symmetrizes the transition relation and forms an
SR from that transition at a positive discount. The relation between
symmetric learning and symmetrized transitions has been examined in
earlier modelling work {[}10{]}. Both constructions have zero net
direction, but they perform different computations.

On a fourth-order finite-memory block, their diagonal predictions
differ. Mixing the two maps leaves a uniform main diagonal. Propagating
through a symmetrized transition includes return paths and creates a
different diagonal structure. A common current term and a positive
overall gain preserve this distinction (Supplementary Proposition T22).
A directional statistic without a positive or negative answer therefore
need not exhaust the mechanistic information available in richer
observations.

These examples give a route to increasing explanatory resolution: report
the properties shared by compatible explanations, determine the
parameter ranges that remain, and use independent propagation
information to recover point parameters or finite temporal kernels. This
is a progression of scientific questions. Statistically, properties and
parameter ranges can be derived together from one joint compatibility
set. When the scientific target requires the complete operator, a
full-rank reference and valid perturbation bounds provide a
corresponding recovery route (Methods; Supplementary Theorem T24).

\Needspace{7\baselineskip}
\subsection{6. Which mechanistic information survives in real
measurements?}\label{which-mechanistic-information-survives-in-real-measurements}

The preceding results specify conditions for obtaining mechanistic
information. Neural recordings bring a further task: implementing these
conditions in measurements that are noisy and can change over time. We
used publicly available repeated measurements to ask whether a reference
predicts later responses, which components of error affect candidate
comparisons, and whether a frozen readout preserves direction under a
known transformation. Known transformations provide answers that can be
checked; real recordings retain state structure, measurement variability
and changes between recordings. Together, these calibrations ask how
finely a particular measurement can resolve a mechanism.

\Needspace{6\baselineskip}
\subsubsection{6.1 Task-related references predict later neural
measurements}\label{task-related-references-predict-later-neural-measurements}

We first asked whether a reference contains information that persists
into another measurement. We analysed the visual-position EEG localizer
of Turner and colleagues {[}18{]}, using two recordings from one
participant, each containing two physical acquisition blocks. Earlier
events within each block estimated the reference, and later events
evaluated it. Estimator selection used only the earlier data. The task
plane was specified by the first sine and cosine contrasts across the 40
positions.

In this plane, reference estimates reduced prediction loss relative to
the zero pattern by 14.72\% in the early window and 26.87\% in the late
window. All four physical blocks improved in the late window, and two
improved in the early window (Fig. 7). Zero predicts no differences
between states after their shared activity has been removed. Improvement
over this baseline therefore indicates that the reference retains state
information useful for predicting later measurements.

The gain concerns the plane specified by the scientific question. In the
late window, average prediction loss over the full matrix remained above
its full-matrix zero baseline, while the useful task plane was already
predictable. Reference quality should therefore be evaluated relative to
the property of interest: recovering every state direction and retaining
a particular mechanistic relation impose different measurement
requirements. The reported loss is against a later observed response, so
both reference change and evaluation noise contribute to it. A
supplementary fMRI analysis found a further 19.60\% improvement over
zero in one participant's V1 reference from the Ekman dataset; the
remaining contexts produced smaller gains or selected zero estimates
(Supplementary Sections E3 and E7).

\Needspace{6\baselineskip}
\subsubsection{6.2 Comparing error where candidate mechanisms can
differ}\label{comparing-error-where-candidate-mechanisms-can-differ}

Not every component of error in a neural pattern changes the comparison
between models. If all candidate predictions lie in a common space, the
component of the target outside that space adds the same squared error
to every candidate. Removing that component preserves all differences
between candidate squared errors and the resulting nearest-family
decision. If every candidate also refits its current coefficient freely
over the real numbers, the shared direction parallel to the current
reference can be removed as well.

We quantified this distinction using repeated MEG measurements from Kern
and colleagues and EEG measurements from Turner and colleagues
{[}18,25{]}. One participant from each source, two windows, three
predefined state spaces, four reused splits and 18 known directional
transformations per split yielded 864 directional computational
conditions. The imposed operator specifies the correct prediction,
allowing its distance from incorrect candidates to be compared with the
observed repeat error. Passing means that this error is smaller than the
separation margin required to guarantee the nearest-family decision. No
condition met the nearest-family separation bound when error was
measured over the entire observation. Restricting error to the common
prediction space yielded six qualifying conditions for both binary and
multiclass decisions. Removing the refitted current component increased
these counts to 80 and 77, respectively (Fig. 7; Supplementary Section
E9).

For all 77 multiclass conditions, the nearest-family rule matched to the
sufficient condition uniquely recovered the imposed visible direction.
On these same conditions, the earlier rule with parameters frozen after
training retained the correct direction in 39 cases, collapsed to a
current-only response in 37, and selected a symmetric explanation in
one. This comparison connects separation geometry to the decision
procedure that uses it. A nearest-family rule that refits the target can
directly use the distance from the true prediction to the incorrect
families; a frozen predictor must also account for transfer error in the
correct family's fitted parameters.

This calibration uses a known transformation and observed repeat
differences to evaluate deterministic sufficient conditions. It
identifies which discriminating information can be retained and which
error budgets are unnecessarily conservative. Statistical statements
about an unknown natural mechanism additionally require error ranges
established from independent repeated measurements.

\Needspace{6\baselineskip}
\subsubsection{6.3 Task and readout design increase discriminability in
measured
noise}\label{task-and-readout-design-increase-discriminability-in-measured-noise}

We next used paired-residual inversion with error in both reference and
target. In Turner recording 2, combining the kth occurrence of each
position yielded 38 complete state maps. Four maps were reserved for
training; the remaining 34 alternated between reference and target-base
measurements, producing 17 pairs. Training fixed the state order, sensor
transformation, template and task-compatible readout.

Applying a known SR operator to another complete base measurement
allowed us to check whether this readout retained its direction. Three
nonredundant backward conditions crossed the directional exclusion
boundary at nominal \(\alpha=.05/54\): \(\gamma=.95\) in the native
position cycle, and \(\gamma=.8\) and \(.95\) in the training-derived
task. The denominator 54 comprises 27 measurement or task contexts and
two template versions. The two designed-task conditions used an updated
template shape, showing that task arrangement and readout choice can
increase the range of decidable conditions. Readouts differing only by a
common positive scale yield the same decision and were counted once.

All three results use the same early window from one participant and the
same 17 pairs of regrouped maps. The transformation acts on the entire
measurement, including signal and noise; the participant experienced the
original localizer task. This calibration compares a known operator with
repeated base responses, using a candidate and reference setting
distinct from the four-family comparison of two learned reciprocal
conditions. Probability coverage for the residual test requires
genuinely independent and identically distributed Gaussian pairs and an
appropriate common-reference relationship. Here the maps were assembled
from events, so the nominal threshold describes the result conditional
on those requirements. Analysis development and event dependence are
documented in Supplementary Sections E4–E5.

\begin{figure}[!htbp]
\centering
\includegraphics[width=\linewidth,height=0.64\textheight,keepaspectratio]{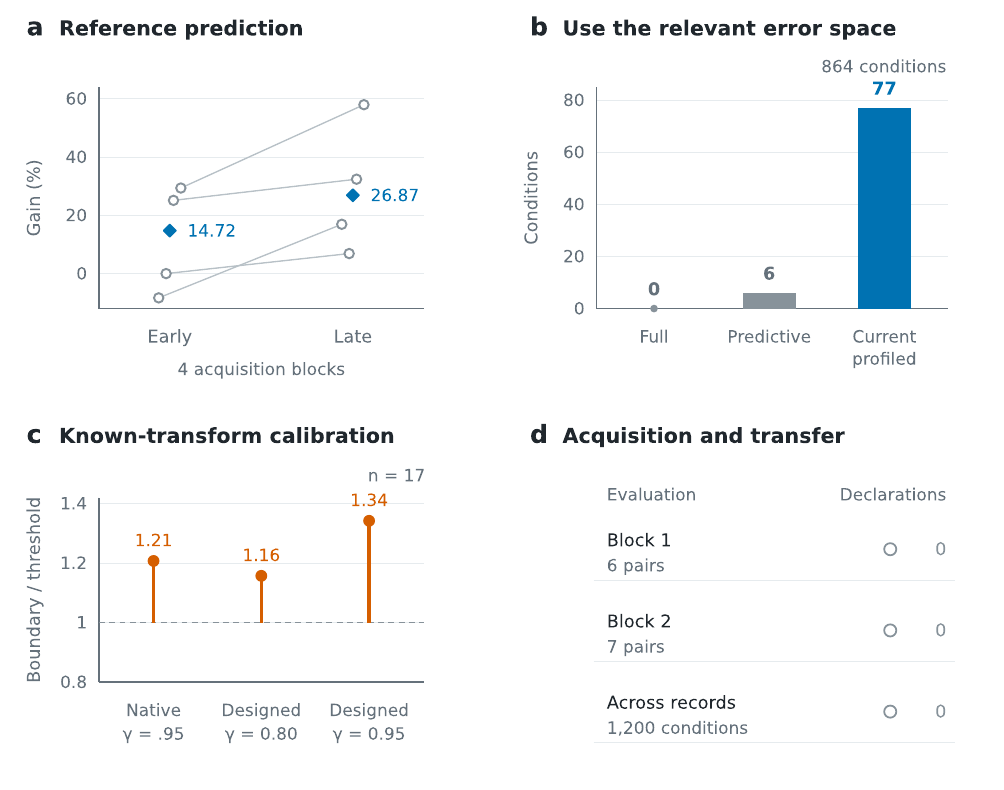}
\vspace{3pt}
\begin{minipage}{\linewidth}
\fontsize{9.2}{11.7}\selectfont
\setlength{\parskip}{3pt}

\textbf{Figure 7. Repeated neural measurements support reference
prediction and conditional mechanism calibration.} \textbf{a,} In one
Turner EEG participant, earlier measurements predict later responses on
the prespecified first spatial task plane. Open circles show four actual
acquisition blocks from two records, linked across early (100–150 ms)
and late (200–250 ms) windows. Diamonds show gain relative to a
zero-pattern predictor, computed as one minus the ratio of mean
prediction losses across blocks: 14.72\% early and 26.87\% late. These
summaries are ratios of mean losses, whereas each open circle is a
block-level percentage. \textbf{b,} An earlier known-transform
calibration combines 864 fold-level direction conditions from one Kern
and one Turner participant. The multiclass deterministic sufficient
condition is met in 0 conditions when error is budgeted in the full
observation space, 6 in the common predictive space and 77 after
profiling the current component within that space. Counts use the actual
post hoc residual around the known transformed reference. The matched
nearest-family rule uniquely recovers the visible true direction in all
77 cases. \textbf{c,} Three nonredundant backward-SR calibrations in one
Turner record and early window have boundary-to-critical ratios above
one. The native-task \(\gamma=.95\) case and designed-task
\(\gamma=.80,.95\) cases use the same 17 regrouped pairs. Known
operators transform real base responses, including their noise. The
nominal level is \(.05/54\) for 27 task/measurement settings and two
template versions; its iid Gaussian paired-unit assumption is an
explicit sampling requirement. \textbf{d,} For the designed backward
\(\gamma=.95\) condition, separate actual-block analyses retain 6 and 7
pairs and make zero declarations. Frozen cross-record evaluation makes
zero declarations across 630 Kern and 570 Turner computational
conditions. These acquisition checks locate the additional independent
repetition and reference stability required for a natural-mechanism
experiment. Panel b certifies a deterministic inequality using known
true errors; panels c–d use the stated statistical calibration. The
empirical supplement gives the full units, preprocessing, selection
history and tables.

\end{minipage}
\end{figure}

\Needspace{6\baselineskip}
\subsubsection{6.4 Acquisition structure determines which decisions
transfer}\label{acquisition-structure-determines-which-decisions-transfer}

Regrouping complete state maps and acquiring independent repetitions are
different operations. For the designed-task condition with imposed
backward \(\gamma=.95\), reconstructing repeats separately within the
two physical blocks left six and seven pairs. Neither block crossed the
same corrected threshold. Sample size, means and covariance all changed
in this analysis, which identifies the decidable range at that
acquisition level.

We then froze the source recording's state plane, whitening, template
and readout and applied them to another recording. No direction was
declared in 630 Kern conditions or 570 Turner conditions. Reference
change between recordings and repeated-measurement error therefore
emerge as quantities that a new acquisition must control together.

These measurements turn the theoretical requirements into practical
steps. Task-related references can offer predictive gains; compatible
readouts and appropriate error spaces can retain discriminating
differences; probability statements additionally require the statistical
units to match the acquisition. The broader data analyses examine
references, propagation shapes, measurement history and analysis
constraints, with methods, results and provenance in Supplementary
Sections E9–E11. New experiments can build on these steps by acquiring
independent complete state repetitions and implementing reciprocal or
finite-memory tasks, bringing measurement capability and mechanistic
questions into the same design.

\FloatBarrier

\section{Discussion}\label{discussion}

The resolution of a mechanistic explanation depends on which differences
remain among explanations compatible with the observation. Predictive
maps allow this question to be developed step by step. Distance geometry
can preserve relations between states while losing temporal direction.
Reference calibration can reveal a relative action while leaving
different mechanistic sources compatible with it. Properties of a
continuous family can be determined while the discount still varies.
Experiments and readouts serve to preserve differences relevant to the
scientific question. A second propagation plane, a finite-memory block
and qualified repeated measurements respectively provide further
constraints on parameters, temporal kernels and finite-sample
declarations.

These concrete results also place a more general question before us:
what entitles us to move from one successful fit to a claim about
general laws of the mind? Figure 8 connects general models, special
instances, experimental observations and property tests, and organizes
the discussion that follows.

\begin{figure}[!htbp]
\centering
\includegraphics[width=\linewidth,height=0.64\textheight,keepaspectratio]{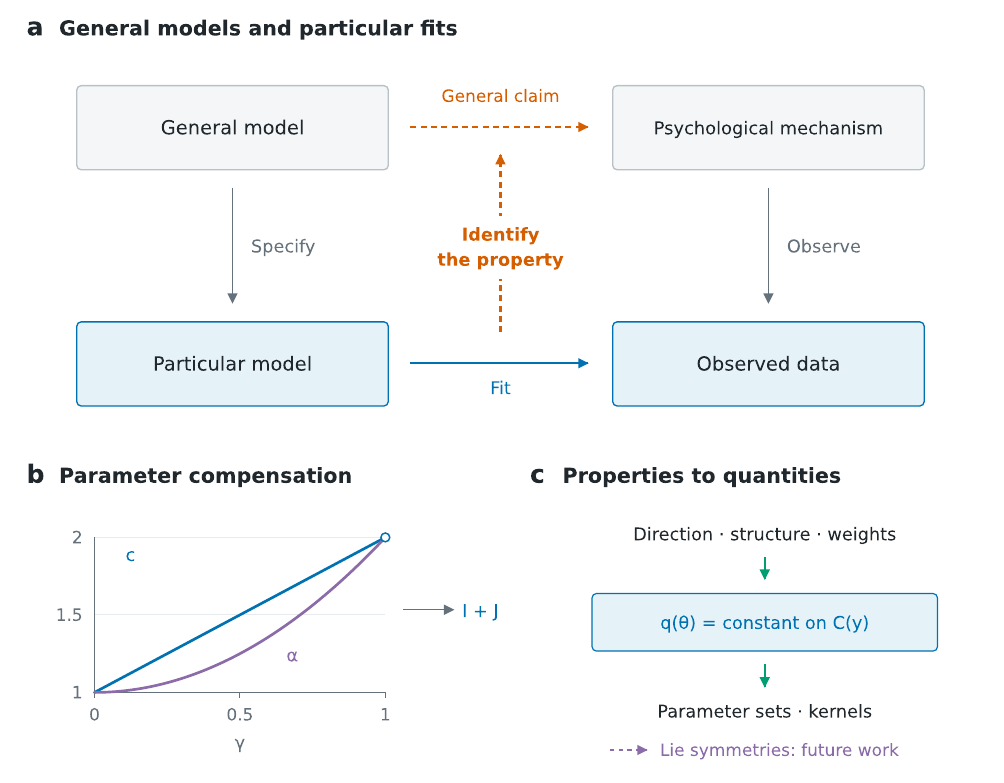}
\vspace{3pt}
\begin{minipage}{\linewidth}
\fontsize{9.2}{11.7}\selectfont
\setlength{\parskip}{3pt}

\textbf{Figure 8. General models, particular fits and a programme of
property identification.} \textbf{a,} The author's two-level argument
distinguishes a general model and a psychological mechanism from the
fitted model instance and the observations obtained in a particular
experiment. Downward arrows represent specification of parameters and
observation conditions, and measurement of the mechanism. The lower
horizontal relation is the agreement tested by fitting; the upper
relation is the general mechanistic claim one would like to make. The
upward link marks the identification of the property that connects these
levels. \textbf{b,} In the direct-reference quarter-turn family with a
free current-state coefficient, \(G_+=cI+\alpha J(I-\gamma J)^{-1}=I+J\)
throughout \(0\leq\gamma<1\) when \(c=1+\gamma\) and
\(\alpha=1+\gamma^2\). A continuously changing parameter can therefore
preserve the same observation, while the direction property remains
shared. The open endpoint marks the excluded limit \(\gamma=1\).
\textbf{c,} Direction, propagation structure and temporal weighting can
each be treated as properties. A property is identified within the
stated model class when it is constant across all compatible
explanations \(\mathcal C(y)\). Additional independent experimental
constraints can refine the compatible set into parameter ranges or
finite-kernel estimates. The dashed Lie-symmetry branch denotes a future
programme for constraining model classes from specified symmetries. The
diagram retains the author's general-model/particular-model distinction;
the analytic compensation example is established by the SR results,
while the broader programme is developed in the Discussion.

\end{minipage}
\end{figure}

\Needspace{7\baselineskip}
\subsection{General models, special models and psychological
mechanisms}\label{general-models-special-models-and-psychological-mechanisms}

We often fit computational models to data generated by psychological
mechanisms. When a computational model fits well, we say that the
psychological mechanism follows the computational model.

This practice is extremely dangerous. From the outside, these are two
boxes that can behave alike in a finite set of tests. Does that show
that the two black boxes follow the same computation? Even if we set
aside the coincidences of a finite test set—a limitation that should
not even be set aside so lightly—we are placed in an inherently
privileged position: the two models literally behave identically, yet we
still lack sufficient mathematical, logical and philosophical tools to
be certain that their mechanisms are the same. Of course, if two systems
produce identical responses, that result is not merely accidental; it
should give us some guarantees, but I have not yet investigated what
those guarantees are. So what, exactly, justifies that damned phrase,
“fitting is not explanation”? What overclaim does the actual practice
expose? Let us list a few counts against “fitting equals
explanation.”\footnote{The relation between fit and theoretical support
  has been examined systematically {[}20{]}; parameter recovery, model
  recovery and qualitative behavioural checks are also established
  modelling practices {[}17{]}. The question here further concerns which
  observable properties constrain the scope of a mechanistic
  explanation.}

\textbf{Taking the special to represent the general.} Psychology does
not have many reusable parameters. Even variables that are relatively
well defined and do not depend on a particular experimental setting,
such as psychological speed, are rarely reused. There are two forms of
this failure to reuse: one obvious, the other more concealed. The
obvious form is simply to fit, in a new model, the variable that is said
to be psychological speed, disregarding previous research and borrowing
only a variable's name. The other is more concealed: I do use
psychological speed as a parameter, but it is combined with another free
(to-be-fitted) parameter, and that new free parameter largely serves
only this particular setting. What was supposed to be a strict
requirement that “the parameter must not change” becomes an operation
in which one parameter is fixed and another is allowed to compensate
(Chen et al., 2024).\footnote{This example comes from Youguo Chen and
  colleagues' studies of the visual Kappa effect {[}21,22{]}. The 2024
  study fixed the classical model's \(v_0=0.25^\circ/\mathrm{s}\) and
  the low-speed model's \(v_0=0.09^\circ/\mathrm{s}\) and
  \(t_0=1\,\mathrm{s}\) while estimating other parameters. This practice
  raises the distinction between fixing a number and fixing its
  observable role; the exact compensation in the present paper is
  supplied by the SR identity (Figures 2 and 8b). The study's
  production-noise parameter \(w_p\) affects standard deviation and must
  be distinguished from a mean gain.} Without reusable parameters, the
model is given a very high degree of freedom. It can freely adjust
parameters to accommodate the data, and may even degenerate severely
(Figure 8b).

Precisely because psychology has too few reusable parameters, its
understanding of successful model fitting is also deeply inaccurate. If
a Markov model is fitted to a psychological mechanism, people tend
towards a simpler claim: “This psychological mechanism follows a Markov
process.” Some may try to be more careful: “A Markov process can
describe this psychological process.” Yet these are both seriously
inaccurate. A phenomenon fitted through precise parameter values is
promoted into an explanation of the entire process that no longer
depends on those parameters.\footnote{The issue is the expansion from
  agreement at particular parameters, tasks and readouts to an
  explanation of a whole process or a unique mechanism. Descriptive
  agreement with a dataset under stated conditions is itself a clear and
  meaningful conclusion. The upward arrow in Figure 8a marks an
  extension of scope that requires further evidence.} Look at the
dimensional-reduction diagram above (Figure 8a): experimenters usually
do what is below, while hoping to express what is above—or being
understood to express it.

What, then? If the special cannot represent the general, how can
psychology discover general laws of the mind? None of what I have said
means that psychology has no value. If you have understood it that way,
you have made the very same mistake as the scientists above. LOL.

There is a way: \textbf{if we are doing qualitative work, let us do it
openly and unapologetically.} What is a general model? It need not be
that original, enormous computational equation. The computational model
with countless unknowns is, of course, one approach. But parameters
often have not been given rigorously restricted domains. One point I
want to make is this: within what parameter domain can a model retain
its distinctiveness from other models, without degenerating? A better
approach is to break it into smaller subproperties, find sufficient,
necessary and necessary-and-sufficient conditions for those properties
mathematically, and test the data and make assertions about them.

Of course, qualitative investigation of data need not stay qualitative.
It can leave ample room for quantitative work. First, if we assert that
data universally possess several properties, we can hope to determine a
finite set of models by methods such as using Lie-group symmetry in
reverse. Moreover, if a particular model is specified, robust
qualitative assertions may even determine a parameter domain within
which fitting can proceed (Figure 8c).

\Needspace{7\baselineskip}
\subsection{Organizing models and experiments around testable
properties}\label{organizing-models-and-experiments-around-testable-properties}

This programme has a direct implementation in SR. The researcher first
specifies a property, then retains the allowed directions, horizons,
current components and reference conditions. Many explanations may
produce the same observation, yet they need not disagree about every
property. A directly referenced plane preserves direction. The outer
angular regions of reciprocal tasks exclude switching between
conditions. A finite-memory block separates temporal weights that a
single effective discount can conceal. Each step states which constraint
was added and which conclusion it supports.

This also provides a criterion for comparing model extensions. After
adding free parameters, the important question is whether a previously
identified property remains constant across compatible explanations. If
it does, the property survives over a broader family. If it does not,
the new freedom identifies the constraint on which the original
conclusion depended. Experiments can then target the missing
observation. The single-plane scale-mixture alias motivates independent
propagation shapes; the learned-reference alias motivates reciprocal
relations and triangular kernel structure. Model expansion can thereby
guide the next experiment directly.

Moving from qualitative properties towards quantities expresses a
relation between the information required for different explanations. In
statistical implementation, direction, parameter ranges and kernel shape
can be reported together from one joint compatibility set. Behavioural
manipulations can also constrain a neural analysis independently,
including the participant's learned graph, query direction and available
transition information {[}4,9{]}. Combining these constraints in an
observation model allows a mechanistic property to be tested through
several forms of evidence.

\Needspace{7\baselineskip}
\subsection{Limitations and future
directions}\label{limitations-and-future-directions}

This paper has only made clear a framework for qualitative model
research. The construction of sufficient, necessary and
necessary-and-sufficient conditions still needs discussion: confidence
intervals, noise handling, universal and singular assertions, and so on.
None of these is a simple problem with an unambiguous general guide. Nor
has this paper explained how joint experiments—different experiments
used to establish the same property—should be handled in assessing the
gain in evidence for a general property. Nor has it established a route
to fitting a widely reusable parameter.

The analytic results provide SR instances of these questions. Applying
them to a new task requires specifying the participant's internal
transitions, shared mapping, allowed mixtures and observable lags.
Mechanisms with equal means or operators may still differ at other
measurement levels. Once a final representation is identified, its
learning rule requires corresponding evidence about temporal development
and intervention {[}3,7,10{]}. The candidate family and observation
level should therefore be specified together with the scientific
question.

Parameter reuse also needs clearer empirical criteria. Retaining the
same psychological meaning and units across tasks is a beginning.
Independent calibration should additionally leave testable predictions
for the new task and specify which effects can be changed by the
remaining freedoms. The compensation curve supplies an exact example of
this issue, while the two-plane consistency constraint shows how
parameter sharing can create a new test. Joint models across tasks can
distinguish these possibilities systematically.

Lie-group symmetry offers another direction for theoretical development.
Observation-preserving transformations can be used to analyse
non-identifiability {[}23{]}, and inverse group classification can study
differential-equation classes from specified symmetries {[}24{]}.
Applying these tools to psychological models first requires a model
form, order, regularity, observation mapping and equivalence relation
among candidates. Symmetry generally constrains a model class; obtaining
a finite candidate set additionally requires structural conditions and
experimental constraints. This is a further step from shared properties
towards more specific mechanisms.

Calibration with real measurements makes the next acquisition
requirements concrete. Repeated EEG and MEG permit reference prediction,
candidate separation and readout transfer to be examined under actual
recording variability. The present three nominal directional conditions
reuse one set of regrouped recordings, while physical-block and
cross-recording analyses did not support corresponding declarations.
Prospectively implemented reciprocal or finite-memory experiments can
build independent complete-state repetitions into acquisition,
separately control the physical response kernel and use behaviour to
anchor the internal task. Properties, parameters and cross-experiment
stability can then be tested progressively within one programme of
research.

\FloatBarrier

\Needspace{8\baselineskip}

\section{Methods}\label{methods}

\Needspace{7\baselineskip}
\subsection{Tasks, time reversal and the common observation
model}\label{tasks-time-reversal-and-the-common-observation-model}

A task is defined by a finite row-stochastic matrix \(P\) and fixed
state labels, with \(P_{ij}\) the one-step probability of moving from
\(i\) to \(j\). Let \(\pi\) be a strictly positive stationary
distribution satisfying \(\pi^\top P=\pi^\top\), and set
\(D=\operatorname{diag}(\pi)\). Backward conditional probabilities are
\(P^*=D^{-1}P^\top D\). Complete SR and its pure-future part are
\(M_\gamma(P)=(I-\gamma P)^{-1}\) and
\(N_\gamma(P)=P(I-\gamma P)^{-1}\), with \(0\leq\gamma<1\). They satisfy
\(M_\gamma=I+\gamma N_\gamma\); at zero discount, complete SR equals
\(I\) and the pure-future part equals \(P\).

\par
\noindent\begin{minipage}{\linewidth}

Population patterns in condition \(c\) are
\(Y_c=g_cf_c(P)B+\mathbf1b_c^\top\). Here \(B\) is a shared linear
mapping, \(g_c>0\) is overall gain and \(b_c\) is a state-independent
offset. Set \(\widetilde P=D^{1/2}PD^{-1/2}\) and let \(U\) have
orthonormal columns spanning the orthogonal complement of \(\sqrt\pi\).
Define

\[
A=U^\top\widetilde P U,\qquad
X_c=U^\top D^{1/2}Y_c,\qquad
R=U^\top D^{1/2}B.
\]

\end{minipage}\par

Then \(X_c=g_cf_c(A)R\), with the state-independent component removed.
The real matrix \(A\) is a contraction, and time reversal is represented
by \(A^\top\) in these coordinates. Common-mapping and visibility
results are defined at this level (Supplementary Proposition T01).
Experimental and behavioural constraints can specify the allowed
internal transitions, which are then retained jointly with the neural
constraints.

\Needspace{7\baselineskip}
\subsection{Observation levels, candidate families and target
properties}\label{observation-levels-candidate-families-and-target-properties}

The parameter space contains mechanism directions, discounts, overall
gains, current and predictive weights, and the references and internal
transitions allowed by each analysis. Different direction labels form a
labelled disjoint union: two labels remain distinct explanations even
when they yield the same operator. For a specified task and observation,
\(\Phi(\theta)\) is the candidate prediction and
\(\mathcal C(y)=\{\theta:\Phi(\theta)=y\}\) is the exact compatibility
set. Target properties include pure direction combinations, net
direction of mixtures, discount ranges and kernel relations. Global
property identification requires \(\Phi(\theta_1)=\Phi(\theta_2)\) to
imply agreement of the property (Supplementary Proposition T05).

Geometric results use squared Euclidean row distances for every state
pair in canonical state features. The same-discount comparison for
doubly stochastic tasks is treated in T02. Its nonuniform extension
compares row distances of \(M_\gamma(P)D^{-1/2}\) and
\(M_\gamma(P^*)D^{-1/2}\), specifying the feature metric \(D^{-1}\).
General neural observations \(f(P)B\) retain their actual mapping.
Direct references, learned same-task references and learned reciprocal
references use their corresponding observation relations.

The directly referenced generalized direction family has
\(c\in\mathbb R\), \(\alpha\geq0\) and \(0\leq\gamma<1\);
point-parameter identification uses \(\alpha>0\). Reciprocal four-family
angular results use pure complete SR, positive overall gain and
\(0\leq\gamma,\eta\leq g<1\). The full discount domain is obtained as
\(g\uparrow1\). Nonnegative mixture extensions require a common feature
mapping across scales and a nonnegative additional current term.
Directional properties and component purity are specified separately.

\Needspace{7\baselineskip}
\subsection{Deterministic task constructions and figure
calculations}\label{deterministic-task-constructions-and-figure-calculations}

In the seven-state Paley task, each state moves with probability \(1/3\)
to relative indices \(1,2,4\). After removing the constant direction,
rational arithmetic verifies that forward target discount \(3/10\) and
reference discount \(4/5\) produce a relative operator equal to complete
backward SR with discount \(75/173\) and gain \(634/519\). The identity
holds on the complete six-dimensional state-contrast space (T04).

\par
\noindent\begin{minipage}{\linewidth}

The eight-state cycle has \(P_{ij}=1\) when \(j=i+1\pmod8\). The
prespecified plane

\[
C_{1j}=\tfrac12\cos(\pi j/2),\qquad
C_{2j}=-\tfrac12\sin(\pi j/2)
\]

\end{minipage}\par

satisfies \(CC^\top=I\), \(CP=JC\) and \(CP^3=-JC\), where
\(J=\begin{psmallmatrix}0&-1\\1&0\end{psmallmatrix}\). The two-plane
example uses the \(90^\circ\) and \(45^\circ\) Fourier blocks of the
same cycle, with shared current weight, predictive gain and discount.
These planes are specified by the task structure.

The finite-memory task contains all binary words of length \(k\). It
moves from \(x_1\cdots x_k\) to \(x_2\cdots x_kb\), with \(b\in\{0,1\}\)
equally likely. Contrasts \(C_{j,x}=2^{-k/2}(1-2x_j)\) realize the
lower-shift block \(N\), with \(CP=NC\), \(CP^\top=N^\top C\) and
\(N^k=0\). Main-text examples use \(k=4\). Paths, sectors, compensation
curves, kernel matrices and confidence geometry in the figures follow
analytic relations and deterministic calculations; the parameters and
source data accompany each figure.

\Needspace{7\baselineskip}
\subsection{Task-compatible readout and functional
visibility}\label{task-compatible-readout-and-functional-visibility}

\par
\noindent\begin{minipage}{\linewidth}

For a channel-pattern matrix \(X\) on the two-dimensional task block,
let \(R_0\) be a template determined from independent training data.
Define

\[
z_{R_0}(X)=
\begin{pmatrix}
\langle R_0,X\rangle_F\\
\langle JR_0,X\rangle_F
\end{pmatrix}.
\]

\end{minipage}\par

It satisfies \(z_{R_0}(JX)=Jz_{R_0}(X)\). Common positive normalization
and a frozen right-side channel transformation preserve the relation. If
\(X_1=(uI+vJ)X_0\), the readouts obey the same relation and
\(\det[z(X_0),z(X_1)]=v\|z(X_0)\|^2\). Directional information requires
a nonzero population reference projection; a nonzero training template
alone does not specify population visibility (T12).

More generally, for \(Y=TX_0\), set \(\Pi=X_0X_0^+\). With unrestricted
\(T\), the functional \(\langle T,W\rangle_F\) is observable if and only
if \(W=W\Pi\) (T10). A full operator requires a full-row-rank reference;
a particular directional or kernel quantity requires visibility of the
relevant action. Multiple templates are organized within the same actual
repeated unit, preserving their cross-covariances.

\Needspace{7\baselineskip}
\subsection{Recovery of parameters and finite temporal
kernels}\label{recovery-of-parameters-and-finite-temporal-kernels}

\par
\noindent\begin{minipage}{\linewidth}

The three-propagation-shape condition follows by comparing two
generalized SR observations, clearing the inverse matrices and examining
the resulting linear combination of \(B,PB,P^2B\). For the two rotation
blocks, let \(q=(v_1/\beta_1)/(v_2/\beta_2)\) and

\[
t=\frac{q-1}{2(qa_1-a_2)},\qquad
\gamma=\frac{2t}{1+\sqrt{1-4t^2}}.
\]

\end{minipage}\par

Within the domain of T18, this gives the unique discount. Each block
then recovers the common \(\alpha,c\). Cross-block consistency is
retained as a model check. Parameter ranges under noise are obtained by
projecting the compatibility set.

\par
\noindent\begin{minipage}{\linewidth}

The directly referenced finite-kernel relation is
\(T=a\sum_{h=0}^{k-1}w_hN^h+cI\). Define

\[
\psi_h=\frac{1}{k-h}\sum_{i=1}^{k-h}
\bigl(T_{i+h,i}-T_{i,i+h}\bigr),\qquad 1\leq h<k.
\]

\end{minipage}\par

A forward kernel gives \(\psi_h=aw_h\) and a backward kernel gives
\(-aw_h\). Single-geometric ratios and mixture variance use these
quantities with their common scale removed. For a learned reverse
reference, recovery uses the first-column relation of T21. For pure
complete SRs with \(k\geq2\), \(a=T_{11}\), \(\gamma=T_{21}/T_{11}\) and
\(\eta=-T_{12}/T_{11}\). The two reference settings have different
recovery formulas; remaining matrix relations test the specified kernel
model.

\Needspace{7\baselineskip}
\subsection{Joint uncertainty and continuous-candidate
inversion}\label{joint-uncertainty-and-continuous-candidate-inversion}

\par
\noindent\begin{minipage}{\linewidth}

Conditional on independent training data, state labels, task blocks,
regions of interest, windows, channel processing, templates and the full
candidate family are fixed. Formal repeated units are
\(Z_i=(B_i^\top,Y_i^\top)^\top\). Candidate \(T_\theta\) defines a
\(q\)-dimensional residual \(E_i(\theta)=Y_i-T_\theta B_i\). Assume
independent and identically distributed Gaussian pairs, a true candidate
satisfying the population mean relation, positive-definite residual
covariance and \(n>q\). Following Hotelling's multivariate mean test
{[}26{]}, use unbiased sample covariance \(S_{E,\theta}\) to calculate

\[
R(\theta)=\bar E_\theta^\top S_{E,\theta}^{-1}\bar E_\theta,
\qquad
K_q(\alpha)=\frac{q(n-1)}{n(n-q)}F_{q,n-q}(1-\alpha).
\]

\end{minipage}\par

The retained set is
\(\widehat\Theta_\alpha=\{\theta:R(\theta)\leq K_q(\alpha)\}\). Under
these conditions, the true candidate is retained with probability
\(1-\alpha\). A property is declared when the set is nonempty and all
candidates agree; the probability of making an incorrect declaration is
at most \(\alpha\) (T26). The guarantee follows from retention of the
true candidate and applies to continuous inversion. Selection of
windows, templates and tasks is handled through frozen training or the
corresponding multiplicity control.

\par
\noindent\begin{minipage}{\linewidth}

For a single template, write reference–target sample covariance blocks
as \(S_B,S_Y,S_{BY},S_{YB}\). The residual covariance is

\[
V_T=S_Y+TS_BT^\top-TS_{BY}-S_{YB}T^\top.
\]

\end{minipage}\par

Cross terms retain within-pair dependence. A two-dimensional residual
uses \(K_2\); a four-dimensional joint-mean region uses \(K_4\) and
\(n>4\). Computing a two-dimensional candidate residual through
four-dimensional auxiliary geometry additionally requires
positive-definite \(S_Z\), generally with \(n>4\); the residual test
itself needs only \(n>2\) and positive-definite residual covariance.
Additional population-mean properties use an actual joint-coverage
region (T27). Cross-covariance bias in directional area and worst-case
margins for externally bounded reference drift are given in T28.

\Needspace{7\baselineskip}
\subsection{Full operators and deterministic error
budgets}\label{full-operators-and-deterministic-error-budgets}

\par
\noindent\begin{minipage}{\linewidth}

For complete-operator recovery, set
\(\widehat T=\widehat Y\widehat B^+\). If the population relation is
\(Y=TB\), \(\widehat B\) has full row rank,
\(\|\widehat B-B\|_F\leq e_B\), \(\|\widehat Y-Y\|_F\leq e_Y\) and
\(\sigma_{\min}(\widehat B)>e_B\), then

\[
\|\widehat T-T\|_F\leq
\frac{e_Y+\|\widehat T\|_2e_B}
{\sigma_{\min}(\widehat B)-e_B}.
\]

\end{minipage}\par

Errors for linear functionals follow by their norms (T24). For a
nearest-family decision, distance \(d\) from the true prediction to the
incorrect family and actual observation error \(e\) give the sufficient
condition \(d>2\|e\|\). If the correct class instead uses a frozen
training prediction with transfer error \(h\) relative to the truth, the
condition becomes \(d>2\|e\|+h\) (T25). Each calibration matches its
error space, decision rule and reference relation.

\Needspace{7\baselineskip}
\subsection{Neural data and analysis
units}\label{neural-data-and-analysis-units}

Empirical analyses used de-identified repeated measurements from public
datasets. The circular-position EEG dataset of Turner and colleagues
{[}18{]} supplied two localizer recordings from one participant. Each
contains 40 positions, 1,980 eligible events and two physical
acquisition blocks separated by a break. Analyses used 17 posterior
channels, windows of 100–150 ms and 200–250 ms after stimulus onset,
and a \(-200\)–0-ms baseline. Participant identity and extraction
windows follow the corresponding archived metadata; computational inputs
are event-level derived patterns. The Kern MEG data {[}25{]} comprise
two localizer recordings from DSMR101, using public archive version 1,
DOI 10.5281/zenodo.8001755. Two participants and two regions, V1 and
hippocampus, from the Ekman data {[}7{]} provide supplementary reference
estimation. Subsets, physical units, processing histories and data
fields are detailed in Supplementary Sections E2 and E10.

Results are reported at the level of physical blocks, regrouped state
maps or computational conditions as appropriate. Windows, task planes,
parameter transformations and cross-validation splits from one
participant share data and retain that hierarchy. Original-study
participant counts are recorded separately from the subsets analysed
here.

\Needspace{7\baselineskip}
\subsection{Reference estimation and prediction of later
measurements}\label{reference-estimation-and-prediction-of-later-measurements}

Within each physical Turner block, the midpoint of event-onset times
separates earlier controls from later evaluation events. Events within
0.5 s on either side are excluded. Each state contributes five to 22
controls, and all eligible controls enter estimation. Candidate
estimators are the direct mean, zero pattern, scalar shrinkage,
truncated SVD and paired Fourier smoothing. Internal validation holds
out one event per state and selects parameters by full-matrix mean
squared error. Scalar shrinkage uses \(0,.1,\ldots,1\); Fourier
candidates retain one, two, four, eight or 19 harmonic pairs, or the
full centred state space. Later events evaluate the selected estimator
without entering that selection.

The first circular plane is fixed as
\(C_{1j}=\sqrt{2/40}\cos(2\pi j/40)\) and
\(C_{2j}=\sqrt{2/40}\sin(2\pi j/40)\). For reference estimate
\(\widehat B\) and later state means \(X\), loss is
\(L_C=\|C(\widehat B-X)\|_F^2/(2\times17)\); zero-pattern loss is
\(\|CX\|_F^2/(2\times17)\). Main-text gain is
\(1-\overline L_C(\widehat B,X)/\overline L_C(0,X)\): losses are
averaged across the four blocks before taking their ratio.
Block-specific gains are also reported. Under the required zero-mean
relationship between evaluation noise and training estimates,
differences in expected prediction loss equal differences in squared
error relative to the latent reference. Realised losses include
measurement variation and change between segments.

\Needspace{7\baselineskip}
\subsection{Common prediction spaces and continuous-family
separation}\label{common-prediction-spaces-and-continuous-family-separation}

The Kern/Turner separation analysis uses one participant from each
source, two windows, three predefined state spaces and four reused
splits. Full, single-plane and two-plane spaces have dimensions 11, two
and four for Kern, and 39, two and four for Turner. Each split receives
18 directional transformations: two directions, discounts \(.2,.5,.8\),
and predictive-residual strengths \(.1,.3,1\). One additional
current-only condition gives 912 fold-level conditions, of which 864 are
directional. Splits and transformations describe the computational
design.

Let \(R,V\) be training reference and training target-base patterns, and
\(S,Z\) their test counterparts. The known \(T_0\) acts on complete
measurements to give training and test targets \(T_0V,T_0Z\). Candidates
have the form \(cI+\alpha A_j(I-\gamma A_j)^{-1}\), with
\(c\in\mathbb R\), \(\alpha\geq0\) and \(0\leq\gamma\leq.95\).
Directional, specified symmetric and current families are classified by
their visible predictions. Training references determine whitening,
which is then applied to the corresponding patterns.

The calibration centre is \(\mu_S=T_0S\), and its actual deviation is
\(E=T_0(Z-S)\). Candidate predictions lie in
\(U_S=\operatorname{span}\{\operatorname{vec}(A^kS)\}_{k=0}^{q-1}\),
with orthogonal projector \(\Pi_{U_S}\). The projection preserves
candidate squared-error differences and the nearest-family decision
because the orthogonal error component is common to every score. When
each current coefficient is freely refitted over \(\mathbb R\) on the
target, \(Q_S\) additionally removes the direction parallel to
\(\operatorname{vec}(S)\). Given a lower bound \(\underline d\) on
distance from the true prediction to the complete incorrect continuous
families, we count conditions satisfying \(\underline d>2\|E\|_F\),
\(\underline d>2\|\Pi_{U_S}E\|_F\), and
\(\underline d>2\|Q_S\Pi_{U_S}E\|_F\). Continuous-parameter analytic
bounds are evaluated numerically to obtain the separation bound. The
implemented nearest-family decision uses the grid \(0,.01,\ldots,.95\),
which contains every imposed discount, while fitting \(c,\alpha\) at
each grid value. The two calculations have distinct roles: the
continuous incorrect families bound separation, and the grid implements
the decision.

Frozen-training and target-refitted rules use the same observation-class
convention: predictive gain at or below \(10^{-12}\), or a shape
equivalent to the current component, is classified as current-only.
Deterministic conditions use known transformations and observed repeat
differences. A sufficient condition for the frozen predictor
additionally includes transfer error between the correct family's
training fit and the calibration centre. Algorithms, numerical precision
and paired condition records appear in Supplementary Section E9.

\Needspace{7\baselineskip}
\subsection{Task-compatible readouts and paired-residual
inversion}\label{task-compatible-readouts-and-paired-residual-inversion}

The kth occurrence of every position in Turner recording 2 forms a
complete state map, yielding 38 matrices of size \(40\times17\). Four
maps are reserved for training; the remaining 34 alternate between
reference and target-base measurements to form 17 pairs. Training fixes
sensor whitening, reference estimation, state order and readout. Native
ordering uses the first positional plane. A training-derived ordering
uses two-dimensional reference components, deterministic sign choices
and linear assignment to place states so that the quarter-cycle plane
captures training contrasts.

\par
\noindent\begin{minipage}{\linewidth}

For a plane pattern \(Z\) and frozen template \(R\), the implemented
readout is

\[
\mathcal L_R(Z)=\|R\|_F^{-2}(\langle R,Z\rangle_F,\langle JR,Z\rangle_F)^\top
\]

\end{minipage}\par

This is a common positive rescaling of Supplementary Theorem T12. It
commutes with the task action and is applied identically to reference
and target. Known operators transform the complete target-base
measurement, including its signal and error.

Sample means and covariances of \(r_i(T)=y_i-Tb_i\) enter Hotelling
inversion. For two residual dimensions, 17 pairs and nominal
\(\alpha=.05/54\), the critical value is 1.4473362689518685. The
denominator 54 represents 27 measurement/task contexts and two template
versions. Directional boundaries are solved by continuous optimisation.
Coverage is conditional on frozen training, an appropriate shared
reference, inclusion of the true candidate, independent and identically
distributed Gaussian pairs, and nondegenerate residual covariance. Event
grouping, shared preprocessing and analysis development are documented
in Supplementary Sections E4–E5.

\Needspace{7\baselineskip}
\subsection{Physical blocks, transfer and
reproducibility}\label{physical-blocks-transfer-and-reproducibility}

Complete repeats were also formed separately within each physical block
for the designed-task condition with imposed backward \(\gamma=.95\),
yielding six and seven pairs. Cross-record analysis fixes the source
state projection, whitening, template and readout and matches target
sample budgets. All 1,200 computational conditions are retained by
source, transformation and setting.

The source package contains figure-level CSVs, extracts of real derived
measurements, frozen readout parameters, condition-level separation
tables and provenance hashes. Portable scripts reproduce reference
estimation and readout reconstruction; separation-bound counts and
observation classes can be independently aggregated from the condition
tables. Earlier complete archives retain preprocessing entry points and
the broader data analyses. Stable sources and the correspondence between
results and files appear in Supplementary Sections E8–E11.

\section{Data, code and research
declarations}\label{data-code-and-research-declarations}

\textbf{Data availability.} Figure source data, condition-level results, data-source manifests and instructions for obtaining the original public datasets are available through the versioned reproducibility materials (v1.0.0; DOI: \href{https://doi.org/10.5281/zenodo.24553153}{10.5281/zenodo.24553153}). The Supplementary Information lists the original datasets, versions and access links. Raw recordings are not redistributed. The optional derived EEG input for measured-array reproduction is omitted from the public release because its redistribution permission has not been confirmed; the repository data guide records the expected hash and instructions for obtaining a permitted copy.

\textbf{Code availability.} Mathematical and numerical verification code, analysis scripts, and reproducibility instructions are provided in the \href{https://github.com/baobao0605/sr-mechanistic-identifiability/releases/tag/v1.0.0}{GitHub v1.0.0 release} and \href{https://doi.org/10.5281/zenodo.24553153}{Zenodo version archive}. The public runner checks core mathematics and archived condition and figure tables; measured-array refits require the separate permitted input, and historical raw-data processing requires the original datasets. The release contains the manuscript snapshot preceding these submission-metadata updates.

\textbf{Author information and correspondence.} Yongzhang Ji, Faculty of Psychology, Southwest University, Chongqing, China. ORCID: \href{https://orcid.org/0009-0006-4111-2000}{0009-0006-4111-2000}. Correspondence: \href{mailto:royceji0605@email.swu.edu.cn}{\nolinkurl{royceji0605@email.swu.edu.cn}}.

\textbf{Author contributions.} Yongzhang Ji participated throughout the research, formulated and developed the research questions and methodological programme, directed the theoretical and empirical investigations, evaluated the findings, and made scientific and editorial decisions. The author is responsible for the work and its interpretation.

\textbf{Funding.} This research received no funding.

\textbf{Competing interests.} The author declares no competing interests.

\textbf{Ethics statement.} The study used public or previously supplied de-identified data and recruited no new participants. Ethics approval and informed-consent information for the original acquisitions are reported in the source publications.

\textbf{AI assistance.} ChatGPT was used throughout the project as a research and writing tool. Its assistance included literature discovery and synthesis, development of candidate hypotheses and experimental designs, mathematical derivation and checking, code generation and debugging, numerical and empirical analyses, manuscript drafting and editing, translation, and vector-figure preparation. The author participated in the research process, shaped the scientific questions, interpreted the findings and made scientific and editorial decisions. AI is not an author; responsibility for the manuscript rests with the human author. Sources, model assumptions and reproducibility materials support independent verification.

\textbf{Preprint archive.} The English preprint and standalone Supplementary Information are available on Zenodo at \href{https://doi.org/10.5281/zenodo.24700273}{10.5281/zenodo.24700273}.

\FloatBarrier

\Needspace{8\baselineskip}

\section{References}\label{references}

\fontsize{9}{11}\selectfont
\setlength{\parskip}{2pt}
\setlist[enumerate]{itemsep=2pt}

\begin{enumerate}
\def\labelenumi{\arabic{enumi}.}
\item
  Dayan, P. Improving Generalization for Temporal Difference Learning:
  The Successor Representation. \emph{Neural Computation} \textbf{5},
  613–624 (1993). \url{https://doi.org/10.1162/neco.1993.5.4.613}
\item
  Stachenfeld, K. L., Botvinick, M. M. \& Gershman, S. J. The
  hippocampus as a predictive map. \emph{Nature Neuroscience}
  \textbf{20}, 1643–1653 (2017). Corrected version; correction:
  10.1038/s41593-018-0133-1. \url{https://doi.org/10.1038/nn.4650}
\item
  Gershman, S. J., Moore, C. D., Todd, M. T., Norman, K. A. \&
  Sederberg, P. B. The Successor Representation and Temporal Context.
  \emph{Neural Computation} \textbf{24}, 1553–1568 (2012).
  \url{https://doi.org/10.1162/NECO_a_00282}
\item
  Momennejad, I., Russek, E. M., Cheong, J. H., Botvinick, M. M., Daw,
  N. D. \& Gershman, S. J. The successor representation in human
  reinforcement learning. \emph{Nature Human Behaviour} \textbf{1},
  680–692 (2017). \url{https://doi.org/10.1038/s41562-017-0180-8}
\item
  Garvert, M. M., Dolan, R. J. \& Behrens, T. E. J. A map of abstract
  relational knowledge in the human hippocampal–entorhinal cortex.
  \emph{eLife} \textbf{6}, e17086 (2017).
  \url{https://doi.org/10.7554/eLife.17086}
\item
  Brunec, I. K. \& Momennejad, I. Predictive representations in
  hippocampal and prefrontal hierarchies. \emph{Journal of Neuroscience}
  \textbf{42}, 299–312 (2022).
  \url{https://doi.org/10.1523/JNEUROSCI.1327-21.2021}
\item
  Ekman, M., Kusch, S. \& de Lange, F. P. Successor-like representation
  guides the prediction of future events in human visual cortex and
  hippocampus. \emph{eLife} \textbf{12}, e78904 (2023).
  \url{https://doi.org/10.7554/eLife.78904}
\item
  Tarder-Stoll, H., Baldassano, C. \& Aly, M. The brain hierarchically
  represents the past and future during multistep anticipation.
  \emph{Nature Communications} \textbf{15}, 9094 (2024).
  \url{https://doi.org/10.1038/s41467-024-53293-3}
\item
  Sharp, P. B. \& Eldar, E. Humans adaptively deploy forward and
  backward prediction. \emph{Nature Human Behaviour} \textbf{8},
  1726–1737 (2024). Publisher correction: 10.1038/s41562-024-01978-6.
  \url{https://doi.org/10.1038/s41562-024-01930-8}
\item
  Keck, J., Barry, C., Doeller, C. F. \& Jost, J. Impact of symmetry in
  local learning rules on predictive neural representations and
  generalization in spatial navigation. \emph{PLOS Computational
  Biology} \textbf{21}, e1013056 (2025).
  \url{https://doi.org/10.1371/journal.pcbi.1013056}
\item
  Momennejad, I. \& Howard, M. W. Predicting the Future with Multi-scale
  Successor Representations. \emph{bioRxiv} (2018). Preprint, version 1.
  \url{https://doi.org/10.1101/449470}
\item
  Diedrichsen, J. \& Kriegeskorte, N. Representational models: A common
  framework for understanding encoding, pattern-component, and
  representational-similarity analysis. \emph{PLOS Computational
  Biology} \textbf{13}, e1005508 (2017).
  \url{https://doi.org/10.1371/journal.pcbi.1005508}
\item
  Gardner, J. L. \& Liu, T. Inverted Encoding Models Reconstruct an
  Arbitrary Model Response, Not the Stimulus. \emph{eNeuro} \textbf{6},
  ENEURO.0363-18.2019 (2019).
  \url{https://doi.org/10.1523/ENEURO.0363-18.2019}
\item
  Sprague, T. C., Boynton, G. M. \& Serences, J. T. The Importance of
  Considering Model Choices When Interpreting Results in Computational
  Neuroimaging. \emph{eNeuro} \textbf{6}, ENEURO.0196-19.2019 (2019).
  \url{https://doi.org/10.1523/ENEURO.0196-19.2019}
\item
  Kriegeskorte, N., Simmons, W. K., Bellgowan, P. S. F. \& Baker, C. I.
  Circular analysis in systems neuroscience—the dangers of double
  dipping. \emph{Nature Neuroscience} \textbf{12}, 535–540 (2009).
  \url{https://doi.org/10.1038/nn.2303}
\item
  Cai, M. B., Schuck, N. W., Pillow, J. W. \& Niv, Y. Representational
  structure or task structure? Bias in neural representational
  similarity analysis and a Bayesian method for reducing bias.
  \emph{PLOS Computational Biology} \textbf{15}, e1006299 (2019).
  \url{https://doi.org/10.1371/journal.pcbi.1006299}
\item
  Wilson, R. C. \& Collins, A. G. E. Ten simple rules for the
  computational modeling of behavioral data. \emph{eLife} \textbf{8},
  e49547 (2019). \url{https://doi.org/10.7554/eLife.49547}
\item
  Turner, W., Sexton, C., Johnson, P. A., Wilson, E. M. \& Hogendoorn,
  H. Predictable motion is progressively extrapolated across temporally
  distinct processing stages in the human visual cortex. \emph{PLOS
  Biology} \textbf{23}, e3003189 (2025).
  \url{https://doi.org/10.1371/journal.pbio.3003189}
\item
  He, X., Büchel, P. K., Faghel-Soubeyrand, S., Klingspohr, J., Kehl, M.
  S. \& Staresina, B. P. Sleep strengthens successor representations of
  learned sequences in humans. \emph{PLOS Biology} \textbf{24}, e3003740
  (2026). \url{https://doi.org/10.1371/journal.pbio.3003740}
\item
  Roberts, S. \& Pashler, H. How persuasive is a good fit? A comment on
  theory testing. \emph{Psychological Review} \textbf{107}, 358–367
  (2000). \url{https://doi.org/10.1037/0033-295X.107.2.358}
\item
  Chen, Y., Peng, C. \& Avitt, A. A unifying Bayesian framework
  accounting for spatiotemporal interferences with a deceleration
  tendency. \emph{Vision Research} \textbf{187}, 66–74 (2021).
  \url{https://doi.org/10.1016/j.visres.2021.06.005}
\item
  Chen, Y., Yu, J., Hou, C. \& Peng, C. Direct evidence for logarithmic
  magnitude representation in the central nervous system.
  \emph{Neuroscience} \textbf{561}, 127–138 (2024).
  \url{https://doi.org/10.1016/j.neuroscience.2024.10.025}
\item
  Merkt, B., Timmer, J. \& Kaschek, D. Higher-order Lie symmetries in
  identifiability and predictability analysis of dynamic models.
  \emph{Physical Review E} \textbf{92}, 012920 (2015).
  \url{https://doi.org/10.1103/PhysRevE.92.012920}
\item
  Popovych, R. O. \& Bihlo, A. Symmetry preserving parameterization
  schemes. \emph{Journal of Mathematical Physics} \textbf{53}, 073102
  (2012). \url{https://doi.org/10.1063/1.4734344}
\item
  Kern, S., Nagel, J., Gerchen, M. F., Gürsoy, Ç., Meyer-Lindenberg, A.,
  Kirsch, P., Dolan, R. J., Gais, S. \& Feld, G. B. Reactivation
  strength during cued recall is modulated by graph distance within
  cognitive maps. \emph{eLife} \textbf{12}, RP93357 (2024).
  \url{https://doi.org/10.7554/eLife.93357}
\item
  Hotelling, H. The generalization of Student's ratio. \emph{Annals of
  Mathematical Statistics} \textbf{2}, 360–378 (1931).
  \url{https://doi.org/10.1214/aoms/1177732979}
\item
  de Bruijn, N. G. A combinatorial problem. \emph{Proceedings of the
  Section of Sciences of the Koninklijke Nederlandse Akademie van
  Wetenschappen te Amsterdam} \textbf{49}, 758–764 (1946).
  \url{https://research.tue.nl/en/publications/a-combinatorial-problem/}
\end{enumerate}
\end{document}


\thispagestyle{plain}
{\raggedright\hyphenpenalty=10000\sffamily\bfseries\color{Ink}\fontsize{20}{25}\selectfont Supplementary
Information: Identifying direction and temporal weighting in predictive
cognitive maps\par}
\vspace{8pt}
{\sffamily\fontsize{12}{15}\selectfont Yongzhang Ji\par}
\vspace{4pt}
{\sffamily\small Faculty of Psychology, Southwest University, Chongqing,
China\par}
\vspace{3pt}
{\sffamily\footnotesize\color{Muted} ORCID: \href{https://orcid.org/0009-0006-4111-2000}{0009-0006-4111-2000}\par}
{\sffamily\footnotesize\color{Muted} Correspondence: \href{mailto:royceji0605@email.swu.edu.cn}{\nolinkurl{royceji0605@email.swu.edu.cn}}\par}
\vspace{7pt}
{\sffamily\footnotesize\color{Muted} Supplementary Information\quad |\quad 2026-11-26\par}
\vspace{8pt}
This file provides the general proofs supporting the main text, complete
methods and results for real repeated measurements and
known-transformation calibration, and related-work context. Results
T01–T28 are cross-referenced in the article; empirical sections E1–E11
collect all analysis branches and their sources. Editable vector
figures, source data and reproduction code accompany the paper.

\noindent Reproducibility materials, version 1.0.0: \href{https://github.com/baobao0605/sr-mechanistic-identifiability/releases/tag/v1.0.0}{GitHub} \enspace\textperiodcentered\enspace Zenodo DOI: \href{https://doi.org/10.5281/zenodo.24553153}{10.5281/zenodo.24553153}.

\begingroup
\fontsize{8.8}{10.3}\selectfont
\linespread{1.0}\selectfont
\setlength{\parskip}{0pt}
\tableofcontents
\endgroup

\clearpage

\section{A. Theory and statistical
proofs}\label{a.-theory-and-statistical-proofs}

This supplement proceeds from the observation model to
non-identifiability, experimental remedies, observable readouts and
uncertainty. Every directional claim is relative to prespecified state
labels and a prespecified transition direction. Results T01–T28 have
the same identifiers in the manuscript, theorem registry and Chinese
supplement. We distinguish recovery of an unrestricted operator,
identification of a property shared by a restricted compatible family,
and estimation of parameters within that family. These objectives
require different information.

\Needspace{7\baselineskip}
\subsection{A1. Models, state contrasts and observation
levels}\label{a1.-models-state-contrasts-and-observation-levels}

\Needspace{6\baselineskip}
\subsubsection{A1.1 Notation}\label{a1.1-notation}

\par
\noindent\begin{minipage}{\linewidth}

Let \(P\in\mathbb R^{n\times n}\) be row stochastic, with \(P_{ij}\) the
probability of transitioning from state \(i\) to state \(j\). Assume a
strictly positive stationary distribution, written as a column vector
\(\pi\), with \(\pi^\top P=\pi^\top\) and \(\mathbf1^\top\pi=1\). Write
\(D=\operatorname{diag}(\pi)\). Stationary time reversal is

\[
P^*=D^{-1}P^\top D.
\]

\end{minipage}\par

This follows from \(\Pr(S_{t-1}=j\mid S_t=i)=\pi_jP_{ji}/\pi_i\).
Transposition alone represents time reversal only when the stationary
distribution is uniform. Aperiodicity is unnecessary.

\par
\noindent\begin{minipage}{\linewidth}

The complete successor representation, including the current state, and
its future-only counterpart are

\[
M_\gamma(P)=(I-\gamma P)^{-1}
=\sum_{h\ge0}\gamma^hP^h,\qquad
N_\gamma(P)=P(I-\gamma P)^{-1},\qquad0\le\gamma<1.
\]

\end{minipage}\par

They satisfy \(M_\gamma=I+\gamma N_\gamma\). Thus \(M_0=I\) contains no
directional information, whereas \(N_0=P\) generally contains one-step
directional information. We retain this distinction throughout.

\par
\noindent\begin{minipage}{\linewidth}

Let \(\widetilde P=D^{1/2}PD^{-1/2}\) and \(r=\sqrt\pi\), and choose
\(U\in\mathbb R^{n\times(n-1)}\) with orthonormal columns and
\(U^\top r=0\). Define

\[
A=U^\top\widetilde P U=S+K,\qquad
S=(A+A^\top)/2,\qquad K=(A-A^\top)/2.
\]

\end{minipage}\par

\(S\) is the symmetric component and \(K\) the antisymmetric component
relative to task direction. Write \(F_\gamma(A)=(I-\gamma A)^{-1}\),
\(\operatorname{skew}T=(T-T^\top)/2\) and
\(\langle V,W\rangle_F=\operatorname{tr}(V^\top W)\). For
two-dimensional rotation blocks we consistently use

\[
J=\begin{pmatrix}0&-1\\1&0\end{pmatrix},
\qquad J^2=-I,\qquad J^\top=-J.
\]

\Needspace{6\baselineskip}
\subsubsection{Proposition T01: stationary contrasts and a common
observation
relation}\label{proposition-t01-stationary-contrasts-and-a-common-observation-relation}

\par
\noindent\begin{minipage}{\linewidth}

We have \(\|\widetilde P\|_2\le1\), \(\|A\|_2\le1\) and
\(-I\preceq S\preceq I\). Suppose the population state patterns in
condition \(c\) satisfy

\[
Y_c=g_cM_c(P)B+\mathbf1b_c^\top,\qquad g_c>0,
\]

\end{minipage}\par

\par
\noindent\begin{minipage}{\linewidth}

where \(B\) is an arbitrary linear feature mapping shared across
conditions and \(b_c\) is a state-independent offset. Their
stationary-weighted contrasts satisfy

\[
X_c=U^\top D^{1/2}Y_c=g_cM_c(A)R,
\qquad R=U^\top D^{1/2}B.
\]

\end{minipage}\par

\par
\noindent\begin{minipage}{\linewidth}

\textbf{Proof.} Jensen's inequality gives

\[
\sum_i\pi_i\Big(\sum_jP_{ij}x_j\Big)^2
\le\sum_{ij}\pi_iP_{ij}x_j^2
=\sum_j\pi_jx_j^2.
\]

\end{minipage}\par

Hence \(\widetilde P\) is a Euclidean contraction. Moreover,
\(\widetilde P r=r\) and \(\widetilde P^\top r=r\), so \(r^\perp\) is a
common reducing subspace. The restricted operator is \(A\), and its
reversal is \(A^\top\). Restricting a rational function to this subspace
is equivalent to applying the function after restriction. The offset
vanishes because \(U^\top D^{1/2}\mathbf1=0\). The spectral bounds on
\(S\) follow from \(\|A\|_2\le1\). \(\square\)

\textbf{Scope.} Fixed recording channels or successful decoding do not
by themselves establish a biologically common mapping \(B\). If
arbitrary \(B_c\) are allowed, any invertible candidate \(M_c\) can
explain the data by choosing
\(B_c=g_c^{-1}M_c^{-1}(Y_c-\mathbf1b_c^\top)\). Nonlinear class
probabilities do not automatically satisfy this linear observation
relation. The mathematical \(P\) is the transition operator used by the
cognitive candidate; equating it with the task generator must be stated
or independently constrained.

\Needspace{7\baselineskip}
\subsection{A2. Exact equivalence caused by geometry and reference
measurements}\label{a2.-exact-equivalence-caused-by-geometry-and-reference-measurements}

\Needspace{6\baselineskip}
\subsubsection{Theorem T02: normality characterizes canonical geometric
equivalence}\label{theorem-t02-normality-characterizes-canonical-geometric-equivalence}

\par
\noindent\begin{minipage}{\linewidth}

If \(P\) is doubly stochastic and \(0<\gamma<1\), the complete squared
Euclidean row-distance matrices of \(M_\gamma(P)\) and
\(M_\gamma(P^\top)\) are equal if and only if \(P\) is normal,
\(PP^\top=P^\top P\). Let

\[
G_f=M_\gamma(P)M_\gamma(P)^\top,\qquad
G_b=M_\gamma(P)^\top M_\gamma(P).
\]

\end{minipage}\par

\par
\noindent\begin{minipage}{\linewidth}

Then

\[
G_f-G_b=\gamma^2G_f(PP^\top-P^\top P)G_b
\]

\end{minipage}\par

\par
\noindent\begin{minipage}{\linewidth}

and

\[
\frac{\gamma^2}{(1+\gamma)^4}\|PP^\top-P^\top P\|_F
\le\|G_f-G_b\|_F
\le\frac{\gamma^2}{(1-\gamma)^4}\|PP^\top-P^\top P\|_F.
\]

\end{minipage}\par

\textbf{Proof.} The difference between the inverse Gram matrices is
\(\gamma^2(PP^\top-P^\top P)\). Applying \(X-Y=X(Y^{-1}-X^{-1})Y\) gives
the first identity. Both Gram matrices map \(\mathbf1\) to
\((1-\gamma)^{-2}\mathbf1\), so their difference is already centered.
Squared distances determine the centered Gram matrix; complete distance
equality is therefore equivalent to \(G_f-G_b=0\). Invertibility and
\(\gamma>0\) then give normality. Finally,
\(\sigma_{\min}(I-\gamma P)\ge1-\gamma\) and
\(\|I-\gamma P\|_2\le1+\gamma\) provide the singular-value bounds for
the product. \(\square\)

\par
\noindent\begin{minipage}{\linewidth}

\textbf{Nonuniform extension.} Use row patterns \(M_\gamma(P)D^{-1/2}\)
and \(M_\gamma(P^*)D^{-1/2}\), explicitly choosing the feature metric
\(D^{-1}\). The corresponding condition is normality of
\(\widetilde P\). To prove this, let

\[
\Delta=F_\gamma(\widetilde P)F_\gamma(\widetilde P)^\top
-F_\gamma(\widetilde P)^\top F_\gamma(\widetilde P),
\qquad G=D^{-1/2}\Delta D^{-1/2}.
\]

\end{minipage}\par

We have \(G\pi=0\). If all distances agree, symmetry implies
\(G=\mathbf1v^\top+v\mathbf1^\top\) for some \(v\). Thus
\(v+(v^\top\pi)\mathbf1=0\); premultiplying by \(\pi^\top\) gives
\(v=0\). Distance equality is therefore equivalent to \(\Delta=0\),
after which the preceding argument applies. This does not establish the
same result for unweighted distances with nonuniform stationarity.

\par
\noindent\begin{minipage}{\linewidth}

\textbf{Future-only extension.} For \(N_\gamma(P)\), the same canonical
result includes \(\gamma=0\). Equal row and column sums again reduce
distance equality to normality of \(N_\gamma\). Rational functions of a
normal \(P\) are normal; conversely,

\[
P=N_\gamma(I+\gamma N_\gamma)^{-1}
\]

\end{minipage}\par

and the spectral theorem give normality of \(P\), without requiring
\(P\) itself to be invertible. In contrast, equality of the complete
maps \(M_0=I\) does not imply normality.

These statements concern canonical feature geometry, the same discount,
and all distances. They do not automatically cover arbitrary anisotropic
readouts \(M_\gamma B\), correlation distances, a subset of state pairs
or fits with different discounts on the two sides.

\Needspace{6\baselineskip}
\subsubsection{Corollary T03: strongly directed and exponentially large
labelled isometric
families}\label{corollary-t03-strongly-directed-and-exponentially-large-labelled-isometric-families}

\par
\noindent\begin{minipage}{\linewidth}

For a cyclic permutation \(R\) on at least three states, let

\[
P=pR+qR^\top+(1-p-q)I,\qquad
p,q>0,\quad p+q\le1.
\]

\end{minipage}\par

This matrix is normal and doubly stochastic. When \(p\ne q\) the process
is irreversible, with stationary entropy production \((p-q)\log(p/q)\),
which diverges as \(q\downarrow0\) at fixed \(p\). Nevertheless, forward
and backward canonical geometries agree at every discount.

\par
\noindent\begin{minipage}{\linewidth}

More generally, choose orthonormal pairs \((u_\ell,v_\ell)\) in
\(\mathbf1^\perp\) and define

\[
K_\sigma=\sum_{\ell=1}^k\sigma_\ell\epsilon_\ell
(u_\ell v_\ell^\top-v_\ell u_\ell^\top),\qquad
P_\sigma=\mathcal J_n+s(I-\mathcal J_n)+K_\sigma,
\quad \mathcal J_n=\mathbf1\mathbf1^\top/n,
\]

\end{minipage}\par

where \(0\le s<1\), \(\sigma_\ell\in\{-1,1\}\) and the positive
\(\epsilon_\ell\) are sufficiently small to keep all transition entries
nonnegative. These \(2^k\) labelled transition matrices are isometric at
every discount.

\par
\noindent\begin{minipage}{\linewidth}

\textbf{Proof.} All terms in the cycle construction commute,
establishing normality; pairing opposite directed edges gives the
entropy-production formula. In the second construction, orthogonality of
the planes gives

\[
K_\sigma^2=-\sum_\ell\epsilon_\ell^2
(u_\ell u_\ell^\top+v_\ell v_\ell^\top),
\]

\end{minipage}\par

\par
\noindent\begin{minipage}{\linewidth}

independent of the signs. The contrast-space Gram matrix is

\[
\big[(1-\gamma s)^2I-\gamma^2K_\sigma^2\big]^{-1}.
\]

\end{minipage}\par

The constant direction is also identical across the family. \(\square\)

This counts labelled matrices, not non-isomorphic unlabelled graphs, and
does not establish a uniform positive separation as dimension grows.

\Needspace{6\baselineskip}
\subsubsection{Proposition T04: direct-reference positivity and complete
aliases from a learned
reference}\label{proposition-t04-direct-reference-positivity-and-complete-aliases-from-a-learned-reference}

\par
\noindent\begin{minipage}{\linewidth}

If \(X_0=g_0R\) has full row rank and \(X_1=g_1F_\gamma(A)R\), then
\(T=X_1X_0^+=(g_1/g_0)F_\gamma(A)\). A learned complete SR for an
independent-transition reference \(P_0=\mathbf1q^\top\) also reduces to
\(g_0R\) after state contrasts. For \(K\ne0\), define

\[
\omega(T)=\frac{\langle T,K\rangle_F}{\|K\|_F^2}.
\]

\end{minipage}\par

\par
\noindent\begin{minipage}{\linewidth}

For a directly referenced complete SR, \(\gamma>0\) yields a positive
forward score and a negative backward score. For two learned forward
maps of the same graph,

\[
T=aF_\gamma(A)(I-\eta A)
=a[I+(\gamma-\eta)AF_\gamma(A)]
\]

\end{minipage}\par

\par
\noindent\begin{minipage}{\linewidth}

and

\[
\omega(T)=a(\gamma-\eta)\rho_\gamma/\|K\|_F^2,
\qquad \rho_\gamma>0.
\]

\end{minipage}\par

\par
\noindent\begin{minipage}{\linewidth}

\textbf{Proof.} Full row rank implies \(X_0X_0^+=I\). The nonidentity
component of the independent-transition reference has identical rows and
disappears under contrasts. To establish positivity, set

\[
H=I-\gamma S\succ0,\quad
L=H^{-1/2}KH^{-1/2},\quad R_\gamma=(I-\gamma L)^{-1}.
\]

\end{minipage}\par

\par
\noindent\begin{minipage}{\linewidth}

Then \(F_\gamma(A)=H^{-1/2}R_\gamma H^{-1/2}\), and the
difference-of-inverses identity gives

\[
\operatorname{skew}F_\gamma=\gamma F_\gamma K F_\gamma^\top,
\qquad
\operatorname{skew}(AF_\gamma)=F_\gamma K F_\gamma^\top.
\]

\end{minipage}\par

\par
\noindent\begin{minipage}{\linewidth}

The second identity also holds at \(\gamma=0\). Cyclicity of the trace
and \(R_\gamma^\top L R_\gamma=L(I-\gamma^2L^2)^{-1}\) give

\[
\rho_\gamma
=\langle F_\gamma K F_\gamma^\top,K\rangle_F
=-\operatorname{tr}\{L^2(I-\gamma^2L^2)^{-1}\}>0.
\]

\end{minipage}\par

Here \(-L^2\) is nonzero positive semidefinite; no commutation of \(H\)
and \(L\) is assumed. Taking inner products establishes the stated
scores. \(\square\)

\par
\noindent\begin{minipage}{\linewidth}

\textbf{A complete contrast-operator counterexample.} Define the
seven-state Paley transition by \(P_{ij}=1/3\) when
\(j-i\pmod7\in\{1,2,4\}\), and zero otherwise. Its six-dimensional
contrast block satisfies

\[
A=-I/6+K,\qquad K^2=-7I/36.
\]

\end{minipage}\par

\par
\noindent\begin{minipage}{\linewidth}

Using \(F_t(A)=\{(1+t/6)I+tK\}/\{(1+t/6)^2+7t^2/36\}\) gives the exact
identity

\[
F_{3/10}(A)F_{4/5}(A)^{-1}
=\frac{53}{48}I-\frac{25}{56}K
=\frac{634}{519}F_{75/173}(A^\top).
\]

\end{minipage}\par

Thus the relative operator between two genuinely forward maps with
different horizons is exactly a lawful backward complete SR multiplied
by a positive gain. Equality holds over the entire six-dimensional
contrast operator, not merely its Euclidean geometry. The constant state
direction is excluded. Equality of deterministic means does not by
itself imply equality of arbitrary noise distributions.

\Needspace{7\baselineskip}
\subsection{A3. How continuous families change the identifiable
claim}\label{a3.-how-continuous-families-change-the-identifiable-claim}

\Needspace{6\baselineskip}
\subsubsection{Proposition T05: properties on observation fibres and
transition
anchoring}\label{proposition-t05-properties-on-observation-fibres-and-transition-anchoring}

Let \(\Phi:\Theta\to\mathcal Y\) be an observation map including all
lawful mechanisms and nuisance parameters. A property \(q(\theta)\) is
determined by a noiseless observation if and only if it is constant on
each nonempty fibre \(\Phi^{-1}(y)\).

\textbf{Proof.} If two parameters have the same observation but
different properties, no rule using that observation alone can be
correct for both. Conversely, if each fibre has a constant property,
define \(\widetilde q(y)=q(\theta)\) for any \(\theta\in\Phi^{-1}(y)\);
this is well defined. \(\square\)

This is a standard identification principle. The mathematical work here
is to calculate concrete SR observation families and their fibres, not
to rename that principle.

\par
\noindent\begin{minipage}{\linewidth}

If the admissible transition set \(\mathcal P\) is closed under
stationary reversal, then

\[
\{M_\gamma(P):P\in\mathcal P\}
=\{M_\gamma(P^*):P\in\mathcal P\}.
\]

\end{minipage}\par

Because \(P^{**}=P\), the two sets are merely re-indexed. Directional
claims therefore require learned dynamics to be constrained by design or
independent evidence. If a behavioural parameter set has noncoverage
probability at most \(\beta\) and a neural set at most \(\alpha\), both
are valid with probability at least \(1-\alpha-\beta\). This union bound
does not require independence.

\Needspace{6\baselineskip}
\subsubsection{Theorem T06: collapse of the directly referenced
single-plane family to
half-planes}\label{theorem-t06-collapse-of-the-directly-referenced-single-plane-family-to-half-planes}

\par
\noindent\begin{minipage}{\linewidth}

Let

\[
A_\sigma=aI+\sigma\beta J,\quad
a^2+\beta^2=1,\quad\beta>0,\quad\sigma\in\{-1,1\},
\]

\end{minipage}\par

\par
\noindent\begin{minipage}{\linewidth}

be an orthogonal rotation block, and assume a qualified direct
reference. Consider

\[
G_\sigma=cI+\alpha N_\gamma(A_\sigma),
\quad c\in\mathbb R,\quad\alpha\ge0,\quad0\le\gamma<1.
\]

\end{minipage}\par

\par
\noindent\begin{minipage}{\linewidth}

Then

\[
G_\sigma=uI+vJ,\qquad D_\gamma=1-2a\gamma+\gamma^2>0,
\]

\end{minipage}\par

\[
u=c+\alpha\frac{a-\gamma}{D_\gamma},
\qquad v=\sigma\alpha\frac{\beta}{D_\gamma}.
\]

The image of the entire family is exactly the closed half-plane
\(\sigma v\ge0\); if \(\alpha>0\) is required, it is the open half-plane
\(\sigma v>0\). For any nonzero reference \(b\), observing
\(y=G_\sigma b\) identifies \(u,v\) and the sign of net rotation, but
does not identify \(\gamma\).

\par
\noindent\begin{minipage}{\linewidth}

\textbf{Proof.} Multiplication using
\((I-\gamma A_\sigma)^{-1}=\{(1-a\gamma)I+\sigma\beta\gamma J\}/D_\gamma\)
gives the coefficients. For any admissible \((u,v)\) and any \(\gamma\),
choose

\[
\alpha=|v|D_\gamma/\beta,\qquad
c=u-|v|(a-\gamma)/\beta.
\]

\end{minipage}\par

\par
\noindent\begin{minipage}{\linewidth}

This produces the same operator, proving both the exact image and the
discount alias. Since \(b,Jb\) are orthogonal with equal length,

\[
u=\frac{b^\top y}{\|b\|^2},\qquad
v=\frac{(Jb)^\top y}{\|b\|^2}
=\frac{\det[b,y]}{\|b\|^2}.
\]

\end{minipage}\par

The union of the two half-planes can therefore fit any target mean
exactly for one nonzero reference. \(\square\)

\par
\noindent\begin{minipage}{\linewidth}

\textbf{Extensions and limits.} This single-plane mean relation leaves
no residual restriction with which to test a single geometric SR kernel.
If nonnegative forward and backward future-only components are mixed,
the net coefficient becomes

\[
v=\beta\left(\frac{\alpha_F}{D_{\gamma_F}}
-\frac{\alpha_B}{D_{\gamma_B}}\right).
\]

\end{minipage}\par

Both weights may be strictly positive while producing any specified
\(v\); free \(c\) then matches \(u\). A positive sign therefore does not
establish pure forward composition. Restricting \(c\ge0\), gains or
cross-block parameter sharing changes the family and requires
recomputing the compatible set.

\Needspace{6\baselineskip}
\subsubsection{Counterexample T07: reversing both learned mechanisms
without changing the observed
patterns}\label{counterexample-t07-reversing-both-learned-mechanisms-without-changing-the-observed-patterns}

\par
\noindent\begin{minipage}{\linewidth}

In task blocks \(J,-J\), set \(\gamma=1/2\) and \(\alpha=5\). A forward
mechanism with current coefficient \(c_F=1\) gives

\[
G^F_+=-I+4J,\qquad G^F_-=-I-4J.
\]

\end{minipage}\par

\par
\noindent\begin{minipage}{\linewidth}

A backward mechanism with \(c_B=3\) gives

\[
G^B_+=I-4J=-G^F_+,\qquad
G^B_-=I+4J=-G^F_-.
\]

\end{minipage}\par

\par
\noindent\begin{minipage}{\linewidth}

Changing the unknown common baseline mapping from \(B\) to \(B'=-B\)
yields \(G^F_\pm B=G^B_\pm B'\). Both complete condition patterns and
the relative operator agree:

\[
T_{\rm rel}=(-15I-8J)/17.
\]

\end{minipage}\par

\textbf{Proof.} Use \(N_{1/2}(J)=(-\tfrac12 I+J)/(1+\tfrac14)\) and
multiply directly. All current coefficients and future gains in the
construction are positive. \(\square\)

This counterexample permits an unknown common mapping that differs
between candidate explanations. An independently qualified direct
reference fixing the same \(B\) rules out the change to \(-B\), so the
direct-direction result T06 remains intact. Nor does the example refute
the theorem for a complete SR plus a nonnegative additional current
term: that theorem concerns a different family that ties current and
future weights.

\Needspace{7\baselineskip}
\subsection{A4. Resolving reference ambiguity with reciprocal
tasks}\label{a4.-resolving-reference-ambiguity-with-reciprocal-tasks}

\Needspace{6\baselineskip}
\subsubsection{Theorem T08: reciprocal signs for any real contraction
block}\label{theorem-t08-reciprocal-signs-for-any-real-contraction-block}

\par
\noindent\begin{minipage}{\linewidth}

Let \(A=S+K\) be a real contraction with \(K\ne0\). The two tasks are
\(A,A^\top\) in the same contrast coordinates. If both conditions use a
complete forward SR, allowing separate discounts and positive gains,
their exact relative operator is

\[
T=aF_\gamma(A)(I-\eta A^\top),
\qquad a>0,\quad0\le\gamma,\eta<1,\quad\gamma+\eta>0.
\]

\end{minipage}\par

Then \(\langle T,K\rangle_F>0\). If both conditions are backward, the
sign is negative. A symmetric mechanism constructed from the same
symmetric part \(S\) gives zero.

\par
\noindent\begin{minipage}{\linewidth}

\textbf{Proof.} Write \(F=F_\gamma(A)\). Inserting \(F^{-1}\) and
\(F^{-\top}\) gives

\[
\operatorname{skew}T/a
=F\{(\gamma+\eta)K-\gamma\eta(SK+KS)\}F^\top.
\]

\end{minipage}\par

\par
\noindent\begin{minipage}{\linewidth}

Use \(H=I-\gamma S\) and \(L=H^{-1/2}KH^{-1/2}\) as in T04, and define

\[
V=(I-\gamma^2L^2)^{-1},\qquad Z=-L^2V\succeq0.
\]

\end{minipage}\par

\(K\ne0\) implies \(Z\ne0\). Since \(S\) commutes with \(H\), the
expression in braces equals \(H^{1/2}L_0H^{1/2}\), where

\[
L_0=(\gamma+\eta)L-\gamma\eta(SL+LS).
\]

\par
\noindent\begin{minipage}{\linewidth}

Cyclicity of the trace yields

\[
\begin{aligned}
\langle T,K\rangle_F/a
&=-\operatorname{tr}(R_\gamma L_0R_\gamma^\top L)\\
&=-\operatorname{tr}(L_0LV)\\
&=\operatorname{tr}\{[(\gamma+\eta)I-2\gamma\eta S]Z\}.
\end{aligned}
\]

\end{minipage}\par

\par
\noindent\begin{minipage}{\linewidth}

The last equality uses commutation of \(L\) and \(V\), not of \(S\) and
\(L\). Moreover,

\[
(\gamma+\eta)I-2\gamma\eta S
\succeq[\gamma(1-\eta)+\eta(1-\gamma)]I\succ0.
\]

\end{minipage}\par

The trace of a positive-definite matrix times a nonzero
positive-semidefinite matrix is strictly positive. Replacing \(A\) with
\(A^\top=S-K\) changes the directional marker's sign. In the symmetric
mechanism, both factors are functions of one symmetric matrix and their
product is symmetric. \(\square\)

\textbf{Zero boundaries.} A single zero discount still permits strict
directionality; when both vanish, \(T=aI\). If \(K=0\), the task
provides no directional marker. Allowing discounts, irreversibility or
gains to approach zero destroys any implication of a uniform positive
noise margin. This theorem does not include condition-switching FB or BF
mechanisms; those enter explicitly in T13.

\Needspace{6\baselineskip}
\subsubsection{Proposition T09: established extensions with nonnegative
additional current
components}\label{proposition-t09-established-extensions-with-nonnegative-additional-current-components}

\par
\noindent\begin{minipage}{\linewidth}

Let \(r_0,s_0\ge0\) and consider

\[
T=a[F_\gamma(A)+r_0I][F_\eta(A^\top)+s_0I]^{-1}.
\]

\end{minipage}\par

The sign in T08 is retained for a two-dimensional real contraction
block, a normal block of arbitrary dimension, and any real block
satisfying \(A^2=0\).

\par
\noindent\begin{minipage}{\linewidth}

\textbf{Two-dimensional proof.} Orthogonally diagonalizing the symmetric
part gives

\[
A=\begin{pmatrix}s_1&k\\-k&s_2\end{pmatrix},\quad
h_i=1-\gamma s_i>0,\quad j_i=1-\eta s_i>0.
\]

\end{minipage}\par

\par
\noindent\begin{minipage}{\linewidth}

Set \(d_\gamma=h_1h_2+\gamma^2k^2\), \(d_\eta=j_1j_2+\eta^2k^2\), and

\[
\Delta=(j_2+s_0d_\eta)(j_1+s_0d_\eta)+\eta^2k^2>0.
\]

\end{minipage}\par

\par
\noindent\begin{minipage}{\linewidth}

Explicit inversion yields \(\operatorname{skew}T=cK\), with

\[
c=\frac{a d_\eta}{2d_\gamma\Delta}
\{\eta(h_1+h_2+2r_0d_\gamma)
+\gamma(j_1+j_2+2s_0d_\eta)\}>0.
\]

\end{minipage}\par

\par
\noindent\begin{minipage}{\linewidth}

All terms are nonnegative and \(\gamma+\eta>0\), proving the result. A
real normal matrix decomposes orthogonally into real one-dimensional and
two-dimensional rotation blocks; summing their contributions establishes
that case. If \(A^2=0\), direct expansion gives

\[
\operatorname{skew}T
=a\left\{\frac{\gamma}{1+s_0}
+\frac{(1+r_0)\eta}{(1+s_0)^2}\right\}K.
\]

\end{minipage}\par

The remaining terms are multiples of \(I\) or \(AA^\top\) and hence
symmetric. \(\square\)

No general claim is made here for arbitrary high-dimensional nonnormal
operators, independent extra feature mappings, or freely varying
current-to-future ratios.

\Needspace{7\baselineskip}
\subsection{A5. Rank requirements and task-compatible
measurement}\label{a5.-rank-requirements-and-task-compatible-measurement}

\Needspace{6\baselineskip}
\subsubsection{Theorem T10: the exact observability condition for an
unrestricted operator
functional}\label{theorem-t10-the-exact-observability-condition-for-an-unrestricted-operator-functional}

\par
\noindent\begin{minipage}{\linewidth}

Suppose \(X_1=TX_0\) without restricting \(T\) to a parameterized
family, and let \(\Pi=X_0X_0^+\). The functional
\(\langle T,W\rangle_F\) is determined by the data if and only if

\[
W=W\Pi.
\]

\end{minipage}\par

\par
\noindent\begin{minipage}{\linewidth}

\textbf{Proof.} The data determine \(T\Pi=X_1X_0^+\). If \(W=W\Pi\),
then \(\langle T\Pi,W\rangle_F=\langle T,W\rangle_F\). Otherwise, take
\(\Delta=W(I-\Pi)\ne0\). We have \(\Delta X_0=0\) but

\[
\langle\Delta,W\rangle_F=\|W(I-\Pi)\|_F^2>0.
\]

\end{minipage}\par

Thus \(T\) and \(T+\Delta\) produce the same observations and different
functional values. \(\square\)

An unrestricted full operator requires \(X_0\) to have full row rank.
With \(n\) states and the constant direction removed, having
\(p\ge n-1\) linear channels is only a necessary counting condition; it
does not ensure independence or stability of the patterns. A specified
marker requires only its relevant directions to be observed. A
restricted parameter family can require still less, as in T12 and T17.
The necessary condition for an unrestricted operator must not be treated
as necessary for every mechanistic property.

\Needspace{6\baselineskip}
\subsubsection{\texorpdfstring{Proposition T11: common reducing blocks
and the eight-cycle \(P/P^3\)
intervention}{Proposition T11: common reducing blocks and the eight-cycle P/P\^{}3 intervention}}\label{proposition-t11-common-reducing-blocks-and-the-eight-cycle-pp3-intervention}

\par
\noindent\begin{minipage}{\linewidth}

If \(E^\top E=I\) and

\[
AE=EA_E,\qquad A^\top E=EA_E^\top,
\]

\end{minipage}\par

then \(E^\top f(A)=f(A_E)E^\top\) for every rational function defined on
the relevant spectra. SR analysis can therefore be performed after
selecting a common task block without admitting unknown contributions
from the other blocks.

\textbf{Proof.} The two relations imply that both the subspace and its
orthogonal complement are invariant. In the corresponding orthonormal
basis, \(A\) is block diagonal. Powers, inverses and rational functions
preserve this structure. \(\square\) An arbitrary state projection need
not have this property.

\par
\noindent\begin{minipage}{\linewidth}

For the eight-state row cycle \(P_{j,j+1\bmod8}=1\) and \(Q=P^3\),
define

\[
C_{1j}=\tfrac12\cos(\pi j/2),\qquad
C_{2j}=-\tfrac12\sin(\pi j/2),\qquad j=0,\ldots,7.
\]

\end{minipage}\par

\par
\noindent\begin{minipage}{\linewidth}

Direct multiplication gives

\[
C\mathbf1=0,\quad CC^\top=I,\quad
CP=JC,\quad CQ=-JC,\quad
CP^\top=-JC,\quad CQ^\top=JC.
\]

\end{minipage}\par

\par
\noindent\begin{minipage}{\linewidth}

Although the complete graphs are not reversals, \(Q\ne P^\top\), this
prespecified plane is exactly reciprocal. For complete SRs,

\[
T_E=a(I-\gamma J)^{-1}(I+\eta J)
=\frac{a}{1+\gamma^2}
\{(1-\gamma\eta)I+(\gamma+\eta)J\}.
\]

\end{minipage}\par

\par
\noindent\begin{minipage}{\linewidth}

The full marker

\[
W=\tfrac12(P-P^\top-Q+Q^\top)=C^\top(2J)C
\]

\end{minipage}\par

\par
\noindent\begin{minipage}{\linewidth}

has rank two and \(\|W\|_F^2=8\), with

\[
\frac{\langle a(I-\gamma P)^{-1}(I-\eta Q),W\rangle_F}{8}
=\frac{a(\gamma+\eta)}{2(1+\gamma^2)}.
\]

\end{minipage}\par

\textbf{Verification.} Expand
\((I-\gamma P)^{-1}=(\sum_{j=0}^7\gamma^jP^j)/(1-\gamma^8)\). Distinct
cyclic powers are Frobenius-orthogonal, and the marker extracts only the
coefficients of powers 1, 7, 3 and 5. Combining them gives numerator
\((\gamma+\eta)(1-\gamma^2+\gamma^4-\gamma^6)\); cancellation of
\((1-\gamma^2)(1+\gamma^4)\) yields the formula. The relation
\(W=C^\top(2J)C\) can also be checked entrywise. Reversing both
mechanisms transposes the relevant operator and reverses the score. The
two commuting symmetrized transitions yield a zero score. \(\square\)

This is a statement about task structure, not a claim that any recorded
participant already satisfies the common-mapping, visibility or noise
assumptions.

\Needspace{6\baselineskip}
\subsubsection{Theorem T12: task-compatible readout and weak
visibility}\label{theorem-t12-task-compatible-readout-and-weak-visibility}

\par
\noindent\begin{minipage}{\linewidth}

For a nonzero template \(R\in\mathbb R^{2\times p}\) frozen after
training, define

\[
z_R(X)=\frac1{\|R\|_F}
\begin{pmatrix}\langle R,X\rangle_F\\
\langle JR,X\rangle_F\end{pmatrix}.
\]

\end{minipage}\par

\par
\noindent\begin{minipage}{\linewidth}

For all \(X,u,v\),

\[
z_R(JX)=Jz_R(X),\qquad
z_R((uI+vJ)X)=(uI+vJ)z_R(X).
\]

\end{minipage}\par

\par
\noindent\begin{minipage}{\linewidth}

If population patterns satisfy \(X_+=TX_-\) with \(T=uI+vJ\), the
compressed means \(x_\pm=z_R(X_\pm)\) retain that relation, and

\[
\det[x_-,x_+]=v\|x_-\|^2.
\]

\end{minipage}\par

Thus a nonzero true reference projection, \(x_-\ne0\), suffices to
identify the sign of \(v\); full row rank of the two-dimensional
reference is unnecessary.

\textbf{Proof.} Since \(J^\top=-J\),
\(\langle R,JX\rangle_F=-\langle JR,X\rangle_F\) and
\(\langle JR,JX\rangle_F=\langle R,X\rangle_F\), proving the
intertwining relation. Also, \(R,JR\) are orthogonal and equally long,
implying \(\|z_R(X)\|\le\|X\|_F\). The determinant identity follows from
\(\det[x,Jx]=\|x\|^2\). \(\square\)

This structural identity does not require the trained template to equal
the true reference. It also does not guarantee that the evaluation mean
projects nontrivially onto that template. Signal orthogonal to
\(\operatorname{span}\{R,JR\}\) is lost. A different linear compression
\(L\) must independently satisfy \(LT_\theta=\widetilde T_\theta L\) to
preserve the candidate action. Variance-based state PCA or a classifier
is not automatically compatible.

\par
\noindent\begin{minipage}{\linewidth}

\textbf{Connecting two learned conditions in a general rotation block.}
Let \(A=\rho I+\kappa J\), \(\rho^2+\kappa^2\le1\), \(\kappa>0\). The
pure forward relative operator has

\[
u=\frac{a\{(1-\gamma\rho)(1-\eta\rho)-\gamma\eta\kappa^2\}}
{(1-\gamma\rho)^2+\gamma^2\kappa^2},
\]

\end{minipage}\par

\[
v=\frac{a\kappa(\gamma+\eta-2\gamma\eta\rho)}
{(1-\gamma\rho)^2+\gamma^2\kappa^2}>0.
\]

Positivity follows from \(\gamma(1-\eta\rho)+\eta(1-\gamma\rho)>0\). In
a general block, \(u\) can be negative. The more restrictive
positive-\(u\) sectors below require the quarter-turn block. This
connection allows a learned reference but does not remove the alias
caused by free current components in T07.

\Needspace{7\baselineskip}
\subsection{A6. Four mechanism families, mixtures and partial
quantitative
identification}\label{a6.-four-mechanism-families-mixtures-and-partial-quantitative-identification}

\Needspace{6\baselineskip}
\subsubsection{Theorem T13: exact angular images of the relative
quarter-turn
families}\label{theorem-t13-exact-angular-images-of-the-relative-quarter-turn-families}

\par
\noindent\begin{minipage}{\linewidth}

In task blocks \(J,-J\), let both conditions use pure complete SRs, each
with discount in \([0,g]\), \(g<1\), and allow any positive gain ratio.
F and B denote forward and backward mechanisms relative to each
condition's own task. Put \(h=\arctan g\) and write

\[
T=r(\cos\phi\,I+\sin\phi\,J),\qquad r>0.
\]

\end{minipage}\par

The exact angular images are

\Needspace{9\baselineskip}

\begingroup
\small

\begin{longtable}[]{@{}ll@{}}
\toprule\noalign{}
Mechanism label & Complete range of relative angle \(\phi\) \\
\midrule\noalign{}
\endhead
\bottomrule\noalign{}
\endlastfoot
FF & \([0,2h]\) \\
BB & \([-2h,0]\) \\
FB & \([-h,h]\) \\
BF & \([-h,h]\) \\
\end{longtable}

\endgroup

Every listed angle and every positive radial scale are attainable.

\par
\noindent\begin{minipage}{\linewidth}

\textbf{Proof.} A single complete SR satisfies

\[
F_\gamma(J)=\frac{I+\gamma J}{1+\gamma^2}
=\frac1{\sqrt{1+\gamma^2}}
\{\cos\theta_\gamma I+\sin\theta_\gamma J\},
\qquad\theta_\gamma=\arctan\gamma.
\]

\end{minipage}\par

\par
\noindent\begin{minipage}{\linewidth}

A forward mechanism on the reversed task has angle \(-\theta_\eta\). The
relative angle is target minus reference; hence the four angles are

\[
\theta_\gamma+\theta_\eta,\quad
-\theta_\gamma-\theta_\eta,\quad
\theta_\gamma-\theta_\eta,\quad
-\theta_\gamma+\theta_\eta.
\]

\end{minipage}\par

The independent component angles lie in \([0,h]\), giving the ranges.
For FF, choose both angles equal to \(\phi/2\). For the switching
families, set one angle to zero and the other to the required magnitude.
The free gain ratio matches any \(r>0\). \(\square\)

\par
\noindent\begin{minipage}{\linewidth}

For FF specifically,

\[
\phi=\arctan\gamma+\arctan\eta,\qquad
r=a\sqrt{\frac{1+\eta^2}{1+\gamma^2}}.
\]

\end{minipage}\par

Thus \(0<\phi\le h\) is compatible with FF and a switching mechanism:
positive area alone does not identify FF. If a nonempty compatible set
lies entirely at \(\phi>h\), only FF remains. In observable
coefficients, the condition is \(u>0\) and \(v-gu>0\). Zero discounts
and zero net-direction boundaries must remain in the candidate set.
Additional bounds on gain also restrict the radial image.

For the open discount domain \([0,1)\), the FF and BB ranges are
\([0,\pi/2)\) and \((-\pi/2,0]\), whereas switching families cover
\((-\pi/4,\pi/4)\). Exactly noiseless \(\phi=\pi/4\) is therefore
outside the switching families, but belongs to their closure. Exclusion
with a robust margin still requires a confidence range strictly beyond
\(\pi/4\).

\Needspace{6\baselineskip}
\subsubsection{Proposition T14: nonnegative complete-SR mixtures
preserve net-direction
sectors}\label{proposition-t14-nonnegative-complete-sr-mixtures-preserve-net-direction-sectors}

\par
\noindent\begin{minipage}{\linewidth}

In the task coordinates of one condition, let

\[
H(J)=cI+\int_0^gF_\gamma(J)\,\mu_F(d\gamma)
+\int_0^gF_\gamma(-J)\,\mu_B(d\gamma),
\]

\end{minipage}\par

\par
\noindent\begin{minipage}{\linewidth}

where \(c\ge0\), the measures are finite and nonnegative, and the
operator is nonzero. All scales and directions share one feature
mapping. Then

\[
H(J)=uI+vJ,\qquad
u=c+\int_0^g\frac{\mu_F+\mu_B}{1+\gamma^2}>0,
\]

\end{minipage}\par

\[
v=\int_0^g\frac{\gamma(\mu_F-\mu_B)}{1+\gamma^2},
\qquad |v|\le gu.
\]

Consequently, each condition's net phase \(\theta=\arctan(v/u)\) lies in
\([-h,h]\). Classifying the signs of the two net phases again gives the
four sectors in T13. A relative angle greater than \(h\) requires both
conditions to be net forward relative to their respective tasks.

\textbf{Proof.} Expanding each complete SR gives the coefficients.
Nonnegative weights and \(\gamma\le g\) yield the inequality termwise.
The relative angle is the sum of the two net phases expressed in their
own task coordinates; interval addition follows T13. \(\square\)

This identifies weighted net direction, not the absence of
opposite-direction components. It does not cover the arbitrary relative
family \(cI+\alpha N_\gamma\), whose scalar coefficient can be negative,
as T07 demonstrates.

\Needspace{6\baselineskip}
\subsubsection{Theorem T15: sharp partial identification of the two
discounts}\label{theorem-t15-sharp-partial-identification-of-the-two-discounts}

\par
\noindent\begin{minipage}{\linewidth}

In the pure complete-SR FF model, let \(\gamma,\eta\in[0,g]\),
\(h=\arctan g\), and suppose the exact relative angle is
\(\phi\in[0,2h]\), with free positive gain ratio. Then

\[
\gamma\in
\left[
\tan\{\max(0,\phi-h)\},
\tan\{\min(h,\phi)\}
\right].
\]

\end{minipage}\par

The marginal set for \(\eta\) is identical, and the joint compatible set
is the curve \(\arctan\gamma+\arctan\eta=\phi\). Every allowed value is
attainable, so the bounds are sharp.

\par
\noindent\begin{minipage}{\linewidth}

\textbf{Proof.} Put \(\theta_1=\arctan\gamma\) and
\(\theta_2=\arctan\eta\). The constraints \(0\le\theta_i\le h\) and
\(\theta_1+\theta_2=\phi\) are equivalent to

\[
\max(0,\phi-h)\le\theta_1\le\min(h,\phi).
\]

\end{minipage}\par

Monotonicity of tangent gives the interval. For any allowed
\(\theta_1\), choose \(\theta_2=\phi-\theta_1\) and use the gain freedom
in T13 to match the observed scale. \(\square\)

\par
\noindent\begin{minipage}{\linewidth}

For the original open domain \([0,1)\), the exact cases are

\[
\begin{array}{ll}
0\le\phi<\pi/4:
&\text{each marginal set is }[0,\tan\phi],\\
\phi=\pi/4:
&\text{each marginal set is }(0,1),\\
\pi/4<\phi<\pi/2:
&\text{each marginal set is }(\tan(\phi-\pi/4),1).
\end{array}
\]

\end{minipage}\par

\par
\noindent\begin{minipage}{\linewidth}

In particular,

\[
\boxed{\phi>\pi/4\quad\Longrightarrow\quad
\gamma>\tan(\phi-\pi/4),\quad
\eta>\tan(\phi-\pi/4).}
\]

\end{minipage}\par

For example, \(\phi=70^\circ\) requires both discounts to exceed
\(\tan25^\circ\approx0.4663\), but generally identifies neither
uniquely. With a finite upper bound \(g\), boundary angles such as \(0\)
or \(2h\) can uniquely identify both discounts. General non-uniqueness
must not be used to erase these special cases.

For the mixtures in T14, the same phase reasoning constrains only
effective net coefficients \(q_i=v_i/u_i\), not every component
discount. Under noise, the entire lawful joint compatible set must be
projected. Substitution of a point-estimated angle does not itself
produce a confidence bound.

\Needspace{6\baselineskip}
\subsubsection{Proposition T16: one rotation plane aliases
same-direction multiscale mixtures with one effective
discount}\label{proposition-t16-one-rotation-plane-aliases-same-direction-multiscale-mixtures-with-one-effective-discount}

\par
\noindent\begin{minipage}{\linewidth}

Let \(H=cI+\int F_\gamma(J)\mu(d\gamma)\) with \(c\ge0\), \(\mu\ge0\)
and \(H\ne0\), and write \(H=uI+vJ\). Define

\[
\gamma_{\rm eff}=v/u,\qquad
g_{\rm eff}=u(1+\gamma_{\rm eff}^2).
\]

\end{minipage}\par

Then \(H=g_{\rm eff}F_{\gamma_{\rm eff}}(J)\). If all component
discounts are below one, \(0\le\gamma_{\rm eff}<1\).

\textbf{Proof.} We have \(u>0\) and \(v\ge0\). The ratio \(v/u\) is a
discount average weighted by \(1/(1+\gamma^2)\), with the current
component adding mass at zero, so it is lawful. Substitution into
\(F_{\gamma_{\rm eff}}(J)=(I+\gamma_{\rm eff}J)/(1+\gamma_{\rm eff}^2)\)
proves equality. \(\square\)

Additional templates within the same plane can test a shared linear
action, but cannot separate temporal kernels that already give exactly
the same planar operator. Quantitative identification requires
additional propagation shapes or task blocks.

\Needspace{7\baselineskip}
\subsection{A7. Constructive routes to discount and temporal-kernel
identification}\label{a7.-constructive-routes-to-discount-and-temporal-kernel-identification}

\Needspace{6\baselineskip}
\subsubsection{Theorem T17: three propagation shapes exactly
characterize discount identification with a free current
component}\label{theorem-t17-three-propagation-shapes-exactly-characterize-discount-identification-with-a-free-current-component}

\par
\noindent\begin{minipage}{\linewidth}

Let \(P\in\mathbb R^{m\times m}\) be known with spectral radius at most
one, and let the direct reference \(B\in\mathbb R^{m\times p}\) be
known. Consider the full parameter domain

\[
Y(c,\alpha,\gamma)
=cB+\alpha P(I-\gamma P)^{-1}B,
\qquad c\in\mathbb R,\quad\alpha>0,\quad0\le\gamma<1.
\]

\end{minipage}\par

The following are equivalent:

\begin{enumerate}
\def\labelenumi{\arabic{enumi}.}
\tightlist
\item
  \(\gamma\) is globally structurally identifiable within this family.
\item
  All three parameters \(c,\alpha,\gamma\) are jointly identifiable.
\item
  The matrices \(B,PB,P^2B\) are linearly independent under real scalar
  combinations.
\end{enumerate}

If the third condition fails, the observation at every lawful parameter
point can be reproduced at every other lawful discount.
Non-identifiability is not confined to one exceptional collision.

\par
\noindent\begin{minipage}{\linewidth}

\textbf{Sufficiency.} Suppose two parameter triples give the same \(Y\).
Denote the second discount by \(\delta\) and its other parameters by
\(c',\alpha'\). All matrix factors are functions of \(P\).
Premultiplying by \((I-\gamma P)(I-\delta P)\) gives

\[
\begin{aligned}
0={}&(c-c')B\\
&+\{\alpha-\alpha'-(c-c')(\gamma+\delta)\}PB\\
&+\{(c-c')\gamma\delta-\alpha\delta+\alpha'\gamma\}P^2B.
\end{aligned}
\]

\end{minipage}\par

Linear independence requires all three coefficients to vanish. The first
gives \(c=c'\), the second gives \(\alpha=\alpha'\), and the third
becomes \(\alpha(\gamma-\delta)=0\). Since \(\alpha>0\),
\(\gamma=\delta\), proving joint uniqueness.

\par
\noindent\begin{minipage}{\linewidth}

\textbf{Necessity.} If \(B=0\), all observations are zero. If \(B\ne0\)
but \(PB=\lambda B\), then

\[
Y=\left(c+\frac{\alpha\lambda}{1-\gamma\lambda}\right)B.
\]

\end{minipage}\par

Any change of discount can be absorbed by free \(c\), while keeping
\(\alpha\) positive.

\par
\noindent\begin{minipage}{\linewidth}

The remaining case has independent \(B,PB\) but real numbers \(s,t\)
such that

\[
P^2B=sB+tPB.
\]

\end{minipage}\par

\par
\noindent\begin{minipage}{\linewidth}

Thus \(\operatorname{span}\{B,PB\}\) is invariant under left
multiplication by \(P\). In the ordered basis \((B,PB)\), this action is

\[
C=\begin{pmatrix}0&s\\1&t\end{pmatrix}.
\]

\end{minipage}\par

\par
\noindent\begin{minipage}{\linewidth}

Its spectrum is that of the restriction of left multiplication by \(P\)
to this invariant subspace. Hence \(I-\gamma C\) is invertible for
\(0\le\gamma<1\). Define

\[
D_\gamma=\det(I-\gamma C)=1-t\gamma-s\gamma^2.
\]

\end{minipage}\par

\(D_\gamma\) is continuous and nonzero on this connected interval, and
\(D_0=1\), so it is strictly positive throughout. Explicit inversion
gives

\[
P(I-\gamma P)^{-1}B=\frac{\gamma sB+PB}{D_\gamma},
\]

\par
\noindent\begin{minipage}{\linewidth}

and therefore

\[
Y=\left(c+\frac{\alpha\gamma s}{D_\gamma}\right)B
+\frac{\alpha}{D_\gamma}PB.
\]

\end{minipage}\par

\par
\noindent\begin{minipage}{\linewidth}

For any alternative discount \(\delta\in[0,1)\), set

\[
\alpha'=\alpha D_\delta/D_\gamma>0,\qquad
c'=c+\alpha s(\gamma-\delta)/D_\gamma.
\]

\end{minipage}\par

Substitution yields \(Y(c',\alpha',\delta)=Y(c,\alpha,\gamma)\), proving
necessity and the pointwise alias. \(\square\)

\par
\noindent\begin{minipage}{\linewidth}

\textbf{Interpretation and scope.} Linear independence here means rank
three after vectorizing the three matrices, not full row rank of \(B\).
For example, if \(J_3\) is the three-step lower shift and \(B=e_1\),

\[
B=e_1,\quad J_3B=e_2,\quad J_3^2B=e_3,\qquad
Y=(c,\alpha,\alpha\gamma)^\top.
\]

\end{minipage}\par

A single channel can identify all three parameters because the task
separates three propagation shapes. T19 embeds this block in a lawful
stochastic task. The example explains the algebraic condition and is not
a successful neural experiment.

The theorem assumes known \(P\), a known direct \(B\), strictly positive
\(\alpha\), unrestricted real \(c\) and the specified discount interval.
Changing these assumptions requires a new analysis. If \(\alpha=0\) is
allowed, all discounts coincide on that boundary. Unknown dynamics or
reference measurements cannot be bypassed using this theorem; T05 and
T07 still apply. Identification is within a specified directional branch
and does not itself identify that branch. Linear independence also does
not guarantee stable estimation under finite noise: nearly dependent
propagation shapes can produce broad confidence sets.

\Needspace{6\baselineskip}
\subsubsection{Theorem T18: explicit discount recovery from two distinct
rotation
blocks}\label{theorem-t18-explicit-discount-recovery-from-two-distinct-rotation-blocks}

\par
\noindent\begin{minipage}{\linewidth}

Use the directly referenced model of T17. Suppose two visible task
blocks are

\[
A_j=a_jI+\sigma\beta_jJ,\quad
a_j^2+\beta_j^2=1,\quad\beta_j>0,\quad a_1\ne a_2,
\]

\end{minipage}\par

\par
\noindent\begin{minipage}{\linewidth}

and both share the same \(c,\alpha,\gamma\) with \(\alpha>0\). Each
reference has a nonzero compatible projection, making \(u_j,v_j\)
observable. Then

\[
D_j=1-2a_j\gamma+\gamma^2,\qquad
u_j=c+\alpha(a_j-\gamma)/D_j,\qquad
v_j=\sigma\alpha\beta_j/D_j.
\]

\end{minipage}\par

\par
\noindent\begin{minipage}{\linewidth}

Define

\[
q=\frac{v_1/\beta_1}{v_2/\beta_2}=\frac{D_2}{D_1},
\qquad
t=\frac{q-1}{2(qa_1-a_2)}.
\]

\end{minipage}\par

\par
\noindent\begin{minipage}{\linewidth}

Within the lawful model, \(t=\gamma/(1+\gamma^2)\) and

\[
\boxed{\gamma=\frac{2t}{1+\sqrt{1-4t^2}}.}
\]

\end{minipage}\par

\par
\noindent\begin{minipage}{\linewidth}

The other parameters follow as

\[
\alpha=\frac{\sigma v_jD_j}{\beta_j},\qquad
c=u_j-\alpha(a_j-\gamma)/D_j.
\]

\end{minipage}\par

\par
\noindent\begin{minipage}{\linewidth}

\textbf{Proof.} We have \(q=(1-2a_2t)/(1-2a_1t)\), which gives the
formula for \(t\). Also,

\[
\frac{dq}{d\gamma}
=\frac{2(a_1-a_2)(1-\gamma^2)}{D_1^2},
\]

\end{minipage}\par

whose sign is strictly fixed over \([0,1)\), establishing injectivity.
The function \(t\) increases strictly over \([0,1/2)\). Solving its
quadratic equation and selecting the root below one gives the inverse.
The rationalized expression avoids a \(0/0\) form at \(\gamma=0\).
Substitution into the block coefficients recovers the other parameters.
\(\square\)

\textbf{A remaining falsifiable constraint.} The two block-specific
values of \(c\) must agree. Four observable coefficients therefore
satisfy three shared parameters, providing a remaining mean-level
restriction. For two actual Fourier blocks of an eight-state cycle,
choose \((a_1,\beta_1)=(0,1)\) and
\((a_2,\beta_2)=(\sqrt2/2,\sqrt2/2)\). Coefficients \(v_1=4/5\) and
\(v_2=(8+10\sqrt2)/17\) force \(\gamma=1/2,\alpha=1\). If \(u_1=u_2=1\),
however, the blocks yield \(c_1=7/5\) and \(c_2=(19-6\sqrt2)/17\),
rejecting the shared model. This example deliberately uses unit-circle
blocks realizable in a finite stochastic task; an arbitrary abstract
orthogonal block need not correspond to a unit-modulus eigenvalue of a
finite Markov chain.

\par
\noindent\begin{minipage}{\linewidth}

Alternatively, put \(s_j=\sigma v_j/\beta_j\). When \(s_1\ne s_2\),

\[
\gamma=\frac{s_1a_1-s_2a_2-(u_1-u_2)}{s_1-s_2}.
\]

\end{minipage}\par

This expression degenerates at \(\gamma=0\), whereas the ratio inverse
remains available. The derivative of the ratio tends to zero as
\(\gamma\to1\), showing reduced sensitivity of that ratio; it does not
prove that the full coefficient information degenerates in the same way.
If the blocks may choose independent gains, current coefficients or
discounts, the shared-parameter result no longer applies. Statistical
estimation should invert the joint model with coefficient and reference
errors rather than apply a normal approximation directly to unstable
ratios.

\Needspace{6\baselineskip}
\subsubsection{Proposition T19: a scalable nilpotent block in a lawful
stochastic
task}\label{proposition-t19-a-scalable-nilpotent-block-in-a-lawful-stochastic-task}

\par
\noindent\begin{minipage}{\linewidth}

Represent each state by a binary word \(x=(x_1,\ldots,x_k)\). Each step
deletes the first bit and appends an independent fair bit. The complete
graph has \(n=2^k\) states, each with two incoming and two outgoing
edges of probability \(1/2\), and is doubly stochastic. Define

\[
C_{j,x}=n^{-1/2}(1-2x_j),\qquad j=1,\ldots,k.
\]

\end{minipage}\par

\par
\noindent\begin{minipage}{\linewidth}

Then

\[
C\mathbf1=0,\quad CC^\top=I_k,\quad
CP=J_kC,\quad CP^\top=J_k^\top C,\quad J_k^k=0,
\]

\end{minipage}\par

where \((J_k)_{i+1,i}=1\).

\textbf{Proof.} Across all states, the bits are independent and
balanced, giving zero mean and orthogonality. Given a destination, the
predecessor's first bit is independent and fair, while its remaining
bits equal the destination's first \(k-1\) bits. Therefore the first row
of \(CP\) is zero and its row \(j>1\) is row \(j-1\) of \(C\). Averaging
over successors gives the transpose relation. Applying the shift \(k\)
times gives zero. \(\square\)

It is the prespecified contrast block, not the complete transition
matrix, that is nilpotent. The full task remains a stochastic transition
system. The graph is the classical de Bruijn construction, used here to
separate propagation directions at finitely many lags.

\Needspace{6\baselineskip}
\subsubsection{Theorem T20: finite temporal kernels and mixture tests
with a direct
reference}\label{theorem-t20-finite-temporal-kernels-and-mixture-tests-with-a-direct-reference}

\par
\noindent\begin{minipage}{\linewidth}

In the block of T19, suppose a qualified direct reference supports
recovery of the required operator quantities and the target kernel is
\(f(z)=\sum_h w_hz^h\). Then

\[
T=a\sum_{h=0}^{k-1}w_hJ_k^h+cI.
\]

\end{minipage}\par

\par
\noindent\begin{minipage}{\linewidth}

Define

\[
\psi_h=\frac1{k-h}\sum_{i=1}^{k-h}
(T_{i+h,i}-T_{i,i+h}),\qquad1\le h<k.
\]

\end{minipage}\par

We obtain \(\psi_h=aw_h\). A backward kernel gives \(-aw_h\), and a
symmetric operator gives zero. A single complete SR has
\(w_h=\gamma^h\), giving \(\psi_{h+1}/\psi_h=\gamma\) wherever the
denominator is nonzero, and \(\psi_2^2=\psi_1\psi_3\) when \(k\ge4\).

\par
\noindent\begin{minipage}{\linewidth}

For a nonnegative complete-SR scale mixture with a common feature
mapping, \(w_h=\int_0^1\gamma^h\mu(d\gamma)\),

\[
w_2^2\le w_1w_3.
\]

\end{minipage}\par

\par
\noindent\begin{minipage}{\linewidth}

If \(w_1>0\), define \(\nu(d\gamma)=\gamma\mu(d\gamma)/w_1\). Then

\[
\frac{w_1w_3-w_2^2}{w_1^2}
=\operatorname{Var}_\nu(\gamma).
\]

\end{minipage}\par

\textbf{Proof.} \(J_k^h\) is one exactly on the \(h\)th lower
subdiagonal and zero elsewhere, giving the formula for \(\psi_h\).
Cauchy–Schwarz applied to \(\gamma^{1/2}\) and \(\gamma^{3/2}\) gives
the inequality. Under the normalized measure,
\(\mathbb E_\nu\gamma=w_2/w_1\) and \(\mathbb E_\nu\gamma^2=w_3/w_1\),
yielding the variance identity. \(\square\)

The variance can also be expressed using \(\psi_h\), eliminating the
common positive gain. Mass at zero discount is invisible at positive
lags and cannot be excluded by equality. Finitely many visible lags
establish neither the infinite tail nor a unique learning algorithm. If
each scale uses an arbitrary distinct feature mapping, the moment
inequality need not hold.

\Needspace{6\baselineskip}
\subsubsection{Theorem T21: recovering a kernel from an unknown learned
reverse
reference}\label{theorem-t21-recovering-a-kernel-from-an-unknown-learned-reverse-reference}

\par
\noindent\begin{minipage}{\linewidth}

In the same nilpotent block, let the target and reverse-reference
kernels be

\[
f(J_k)=\sum_{h=0}^{k-1}f_hJ_k^h,\qquad
q(J_k^\top)=\sum_{h=0}^{k-1}q_h(J_k^\top)^h,\qquad q_0\ne0.
\]

\end{minipage}\par

\par
\noindent\begin{minipage}{\linewidth}

If the required relative-operator quantities are observable, then

\[
T=a f(J_k)q(J_k^\top)^{-1}
\quad\Longrightarrow\quad
T_{h+1,1}=\frac{a}{q_0}f_h.
\]

\end{minipage}\par

\textbf{Proof.} Since \(J_k^\top e_1=0\), we have
\(q(J_k^\top)e_1=q_0e_1\), so its inverse maps \(e_1\) to \(e_1/q_0\).
Multiplication by \(f(J_k)\) gives the first-column identity.
\(\square\)

Thus the visible target kernel is recovered up to a common scale without
requiring a geometric reference kernel. Directional interpretation
additionally requires \(a/q_0>0\). Current components change only
\(f_0\) or \(q_0\), leaving positive-lag ratios intact. When \(q_0=0\),
the reference block is singular and this argument fails.

\par
\noindent\begin{minipage}{\linewidth}

For pure complete SRs,

\[
T=a(I-\gamma J_k)^{-1}(I-\eta J_k^\top),
\qquad
a=T_{11},\quad
\gamma=T_{21}/T_{11},\quad
\eta=-T_{12}/T_{11}.
\]

\end{minipage}\par

These formulas hold for \(k\ge2\). With \(k\ge4\), the first column must
also satisfy \(T_{31}^2=T_{21}T_{41}\). Parameter recovery is
conditional on the pure-SR family; the remaining entries and competing
kernels must still be evaluated.

The direct subdiagonal-difference statistic in T20 must not be applied
unchanged to this relative operator: the reference affects both upper
and lower subdiagonals. At \(\gamma=0.6,\eta=0.8,a=1,k=4\), an exact
single SR gives \(\psi_2^2-\psi_1\psi_3=-0.18607104\) under that
mistaken application, spuriously resembling a scale mixture. The
relative first column is the appropriate quantity for this reference
problem. Its observability must follow from T10 or a separate
restricted-model argument; a two-dimensional direction readout does not
automatically recover it.

\Needspace{6\baselineskip}
\subsubsection{Proposition T22: zero direction does not identify a
unique symmetric
mechanism}\label{proposition-t22-zero-direction-does-not-identify-a-unique-symmetric-mechanism}

\par
\noindent\begin{minipage}{\linewidth}

On the \(J_4\) block, the average of the two directional complete maps,

\[
\tfrac12\{F_\gamma(J_4)+F_\gamma(J_4^\top)\},
\]

\end{minipage}\par

\par
\noindent\begin{minipage}{\linewidth}

has a constant diagonal. Symmetrizing the transition before constructing
an SR gives

\[
F_\eta((J_4+J_4^\top)/2),
\]

\end{minipage}\par

\par
\noindent\begin{minipage}{\linewidth}

which, for \(0<\eta<1\), satisfies

\[
[F_\eta]_{22}-[F_\eta]_{11}
=\frac{x^2}{1-3x^2+x^4}>0,\qquad x=\eta/2.
\]

\end{minipage}\par

\textbf{Proof.} The nilpotent complete maps have diagonal entries one,
proving the first assertion. The tridiagonal determinant for the second
inverse is \(1-3x^2+x^4\), and the relevant cofactors are \(1-x^2\) and
\(1-2x^2\). Their difference gives the stated expression. \(\square\)
Positive gain preserves the difference, while an extra scalar current
term cancels. A zero antisymmetric score alone cannot distinguish these
mechanisms.

\Needspace{7\baselineskip}
\subsection{A8. Limits imposed by temporal history and error
budgets}\label{a8.-limits-imposed-by-temporal-history-and-error-budgets}

\Needspace{6\baselineskip}
\subsubsection{Theorem T23: a backward alias from measurement history
and its control by independent
probes}\label{theorem-t23-a-backward-alias-from-measurement-history-and-its-control-by-independent-probes}

\par
\noindent\begin{minipage}{\linewidth}

Suppose the true instantaneous response is only the current-state code
\(b(S_t)\), but the measurement is

\[
y_t=\sum_{h\ge0}\lambda^h b(S_{t-h}),\qquad0\le\lambda<1.
\]

\end{minipage}\par

\par
\noindent\begin{minipage}{\linewidth}

Under a stationary Markov chain,

\[
\mathbb E[y_t\mid S_t=i]=[M_\lambda(P^*)B]_i.
\]

\end{minipage}\par

\textbf{Proof.} The conditional past distribution is
\(\Pr(S_{t-h}=j\mid S_t=i)=[(P^*)^h]_{ij}\). Take conditional
expectations termwise and sum. \(\square\) Reversing the task also
reverses this measurement artifact; task reciprocity alone therefore
does not exclude a history-filter mechanism.

\par
\noindent\begin{minipage}{\linewidth}

Suppose instead that post-learning probes \(Z_t\) are iid and
independent of the learning sequence, the learned response \(r_c(z)\) is
stable during measurement, and the filter is absolutely summable. Then

\[
y_t=\sum_{h\ge0}h_h r_c(Z_{t-h})
\quad\Longrightarrow\quad
\mathbb E[y_t\mid Z_t=z]
=h_0r_c(z)+\sum_{h\ge1}h_h\mathbb E r_c(Z).
\]

\end{minipage}\par

The second term is state independent and disappears under state
contrasts. This is a conditional-mean control. A directional
interpretation also requires the effective current gain to agree with
the observation model; a zero coefficient destroys visibility. Sampling
without replacement, prohibiting adjacent repeats, state-dependent
adaptation, continuing learning and unstable measurements do not satisfy
this simple proof.

\Needspace{6\baselineskip}
\subsubsection{Theorem T24: a deterministic perturbation bound for
complete operator
recovery}\label{theorem-t24-a-deterministic-perturbation-bound-for-complete-operator-recovery}

\par
\noindent\begin{minipage}{\linewidth}

Suppose

\[
\widehat X_0=X_0+E_0,\quad
\widehat X_1=TX_0+E_1,\quad
\|E_i\|_F\le e_i.
\]

\end{minipage}\par

\par
\noindent\begin{minipage}{\linewidth}

If \(\widehat X_0\) has full row rank and
\(s=\sigma_{\min}(\widehat X_0)>e_0\), define
\(\widehat T=\widehat X_1\widehat X_0^+\). Then

\[
\|\widehat T-T\|_F\le
\delta_F=\frac{e_1+\|\widehat T\|_2e_0}{s-e_0}.
\]

\end{minipage}\par

\par
\noindent\begin{minipage}{\linewidth}

\textbf{Proof.} Full row rank gives

\[
\widehat T-T=(E_1-TE_0)\widehat X_0^+.
\]

\end{minipage}\par

Writing \(d=\|\widehat T-T\|_F\), we have \(d\le(e_1+\|T\|_2e_0)/s\) and
\(\|T\|_2\le\|\widehat T\|_2+d\). Rearranging yields
\(d(s-e_0)\le e_1+\|\widehat T\|_2e_0\). \(\square\) This proof does not
require \(\widehat X_1-\widehat T\widehat X_0=0\).

\par
\noindent\begin{minipage}{\linewidth}

For a prespecified marker \(W\),

\[
|\langle\widehat T-T,W\rangle_F|\le\delta_F\|W\|_F.
\]

\end{minipage}\par

The uncertainty radius is therefore \(\delta_F/\|K\|_F\) for \(\omega\),
\(\delta_F/\sqrt8\) for the normalized eight-cycle marker and
\(\delta_F\sqrt{2/(k-h)}\) for \(\psi_h\) in T20. A direction is
declared only if a valid interval excludes competing signs. Rank failure
is not evidence for zero direction.

The result is conditional on the actual perturbations satisfying the
bounds. Statistical interpretation requires valid joint coverage of
those input bounds. Truncated pseudoinverses, reference drift,
transition uncertainty and systematic model discrepancy are not
automatically included in \(e_i\). Floating-point tolerances or
conditioning safeguards are not a proof using validated outward
rounding.

\Needspace{7\baselineskip}
\subsection{A9. Continuous-family separation, joint uncertainty and
abstention}\label{a9.-continuous-family-separation-joint-uncertainty-and-abstention}

\Needspace{6\baselineskip}
\subsubsection{Proposition T25: worst-case family separation and local
exclusion}\label{proposition-t25-worst-case-family-separation-and-local-exclusion}

\par
\noindent\begin{minipage}{\linewidth}

Under a prespecified observation, scale and parameter domain, let
\(\mathcal M_F,\mathcal M_B\) be nonempty compact prediction sets and
define

\[
d_{FB}=\inf_{f\in\mathcal M_F,\;b\in\mathcal M_B}\|f-b\|.
\]

\end{minipage}\par

\par
\noindent\begin{minipage}{\linewidth}

If the allowed perturbations are complete closed norm balls of radii
\(\varepsilon_F,\varepsilon_B\), their error neighbourhoods are disjoint
if and only if

\[
d_{FB}>\varepsilon_F+\varepsilon_B.
\]

\end{minipage}\par

\textbf{Proof.} If a point belongs to both neighbourhoods, the triangle
inequality places the corresponding predictions at distance at most the
sum of radii. Conversely, compactness ensures that a pair \(f,b\)
attains the minimum distance. If that distance does not exceed the sum
of radii, a point on the segment joining them lies within the respective
radius of each endpoint. The neighbourhoods therefore intersect.
\(\square\) Without compactness, equality when an infimum is not
attained requires separate treatment.

This distance is a worst-case design guarantee. Parameters approaching
zero discount, zero direction or zero amplitude may force \(d_{FB}=0\),
while a neighbourhood of one actual observation can still exclude an
entire competitor. Local inference should intersect the same valid
uncertainty region \(\mathcal C\) with each family; it need not demand
positive separation everywhere between the full families. Nor does
substituting an estimated reference \(\widehat B\) into a conditional
distance automatically provide statistical coverage.

\textbf{Procedure-specific sufficient conditions.} Let \(g\) be the
distance from the true point to the wrong family and \(e\) the
observation error. Nearest-family classification is guaranteed correct
when \(g>2\|e\|\). If the correct class instead uses a training-frozen
prediction at distance \(h\) from truth, a sufficient condition becomes
\(g>2\|e\|+h\).

Indeed, the wrong family is at least \(g-\|e\|\) from the observation,
while the true point is at most \(\|e\|\) away and the frozen correct
prediction at most \(\|e\|+h\). Whole-family geometry cannot therefore
justify a frozen-point procedure while ignoring its transfer error.
These statements are deterministic geometry, not additional sampling
probabilities.

\Needspace{6\baselineskip}
\subsubsection{Theorem T26: candidate-mean residual inversion and error
control for one property
declaration}\label{theorem-t26-candidate-mean-residual-inversion-and-error-control-for-one-property-declaration}

\par
\noindent\begin{minipage}{\linewidth}

Conditional on independent training data, freeze state labels, task
blocks, channel processing, templates, ROI, time window and the full
candidate space. Suppose the formal observations are \(n\) complete
paired vectors

\[
Z_i=(B_i^\top,Y_i^\top)^\top
\]

\end{minipage}\par

\par
\noindent\begin{minipage}{\linewidth}

that are iid Gaussian under the conditional training distribution. For
each prespecified candidate \(\theta\), define the \(q\)-dimensional
residual

\[
E_i(\theta)=Y_i-T_\theta B_i.
\]

\end{minipage}\par

\par
\noindent\begin{minipage}{\linewidth}

Assume that the true \(\theta_0\) belongs to the candidate space,
satisfies \(\mathbb E Y_i=T_{\theta_0}\mathbb E B_i\), has
positive-definite residual covariance, and \(n>q\). Let \(S_{E,\theta}\)
be the unbiased sample covariance and set

\[
R(\theta)=\bar E_\theta^\top S_{E,\theta}^{-1}\bar E_\theta,
\qquad
K_q(\alpha)=\frac{q(n-1)}{n(n-q)}F_{q,n-q}(1-\alpha).
\]

\end{minipage}\par

\par
\noindent\begin{minipage}{\linewidth}

Invert all continuous candidates to form

\[
\widehat\Theta_\alpha
=\{\theta:R(\theta)\le K_q(\alpha)\}.
\]

\end{minipage}\par

\par
\noindent\begin{minipage}{\linewidth}

The true parameter is retained with probability \(1-\alpha\). If a
prespecified property \(\ell(\theta)\) is declared only when the set is
nonempty and every compatible candidate has that property, then

\[
\Pr_{\theta_0}\{\text{declare and err}
\mid D_{\rm train}\}\le\alpha.
\]

\end{minipage}\par

\par
\noindent\begin{minipage}{\linewidth}

\textbf{Proof.} The true residuals are iid Gaussian with zero mean. The
classical Hotelling mean distribution gives

\[
\frac{n(n-q)}{q(n-1)}R(\theta_0)\sim F_{q,n-q}.
\]

\end{minipage}\par

Hence
\(\Pr(\theta_0\in\widehat\Theta_\alpha\mid D_{\rm train})=1-\alpha\). If
truth is retained, a property common to all compatible candidates must
agree with the true property. The event of an erroneous declaration is
contained in the event that the true parameter is excluded, and
therefore has probability at most \(\alpha\). \(\square\)

The sampling distribution is classical. Its role here is to connect
uncertainty in both reference and target to continuous SR families and
mechanistic labels. FF, BB, FB and BF should be represented as a
labelled disjoint union of parameter spaces. If different labels map to
the same numerical \(T\), all must be retained. No additional Bonferroni
factor over the number of families or infinitely many parameter points
is required by this argument, which controls exclusion of a fixed true
parameter. Post hoc choice of windows, ROIs, templates, state
permutations or references is a separate selection problem requiring
independent freezing or appropriate adjustment.

The controlled probability is not
\(\Pr(\text{wrong}\mid\text{a declaration was made})\), a candidate's
posterior probability, or simultaneous coverage of every observationally
equivalent parameter. It assumes the true mechanism and common-reference
relation are in the candidate space. Model omission and systematic drift
cannot be repaired by a nominal \(p\) value.

\par
\noindent\begin{minipage}{\linewidth}

\textbf{Joint reference–target covariance.} With one template,
\(B_i,Y_i\in\mathbb R^2\). If

\[
S_Z=\begin{pmatrix}S_B&S_{BY}\\S_{YB}&S_Y\end{pmatrix},
\]

\end{minipage}\par

\par
\noindent\begin{minipage}{\linewidth}

then

\[
\bar E_T=\bar Y-T\bar B,\qquad
V_T=S_Y+TS_BT^\top-TS_{BY}-S_{YB}T^\top.
\]

\end{minipage}\par

This is exactly the residual sample covariance; the mean-residual
covariance requires an additional factor \(1/n\). Within-pair dependence
is fully allowed. Dependence across pairs is not covered by the theorem.

\textbf{Multiple templates.} For \(r\) fixed two-dimensional templates,
retain every reference and target within the same real repeated unit.
The residual for a common operator generally has dimension \(q=2r\),
uses \(I_r\otimes T_\theta\) and the complete cross-covariance, and
requires threshold \(K_{2r}\). Templates are not extra independent
participants. Known deterministic redundancy may be removed in advance.
Arbitrary truncation of the evaluation covariance does not license an
otherwise unproved ordinary \(F\) threshold.

\Needspace{6\baselineskip}
\subsubsection{Proposition T27: a two-dimensional residual region is not
a four-dimensional joint-mean
region}\label{proposition-t27-a-two-dimensional-residual-region-is-not-a-four-dimensional-joint-mean-region}

\par
\noindent\begin{minipage}{\linewidth}

For one template with \(S_Z\succ0\), let \(L_T=(-T,I)\). Then

\[
\inf_{\mu:\,\mu_Y=T\mu_B}
(\bar Z-\mu)^\top S_Z^{-1}(\bar Z-\mu)
=
(\bar Y-T\bar B)^\top
(L_TS_ZL_T^\top)^{-1}
(\bar Y-T\bar B)
=R(T).
\]

\end{minipage}\par

\par
\noindent\begin{minipage}{\linewidth}

\textbf{Proof.} Set \(h=\bar Z-\mu\), so the constraint becomes
\(L_Th=L_T\bar Z\). Lagrange optimization of the strictly convex
quadratic gives

\[
h_*=S_ZL_T^\top(L_TS_ZL_T^\top)^{-1}L_T\bar Z.
\]

\end{minipage}\par

Substituting gives the identity. \(\square\)

\par
\noindent\begin{minipage}{\linewidth}

The two-dimensional residual threshold

\[
K_2(\alpha)=\frac{2(n-1)}{n(n-2)}F_{2,n-2}(1-\alpha)
\]

\end{minipage}\par

\par
\noindent\begin{minipage}{\linewidth}

can therefore be implemented through intersection with a
four-dimensional \textbf{auxiliary} ellipsoid. That auxiliary ellipsoid
is not a \(1-\alpha\) confidence region for the four-dimensional mean.
The genuine joint-mean region is

\[
\mathcal C_{1-\alpha}
=\{\mu:(\bar Z-\mu)^\top S_Z^{-1}(\bar Z-\mu)\le K_4(\alpha)\},
\]

\end{minipage}\par

\[
K_4(\alpha)=\frac{4(n-1)}{n(n-4)}F_{4,n-4}(1-\alpha),
\qquad n>4.
\]

Its coverage follows from the four-dimensional Hotelling distribution.
Intersecting one such \(\mathcal C\) with all candidate mean-relation
sets protects properties implied by the true mean relation. Any
additional arbitrary mean property or reference-drift claim using this
region-based route must use \(K_4\) or another genuinely valid joint
region.

The two-dimensional residual theory only needs \(n>2\) and invertible
residual covariance. An implementation using positive-definite
four-dimensional auxiliary geometry needs \(n>4\); these conditions must
not be conflated. As an arithmetic illustration, at
\(n=17,\alpha=0.05\), \(K_2\approx0.4621\) and \(K_4\approx0.9206\).
These numbers do not certify independence of any actual set of 17 pairs.

\Needspace{6\baselineskip}
\subsubsection{Proposition T28: directional-area bias and sensitivity to
bounded reference
drift}\label{proposition-t28-directional-area-bias-and-sensitivity-to-bounded-reference-drift}

\par
\noindent\begin{minipage}{\linewidth}

Write a paired observation as \(B_i=b+\varepsilon_{B,i}\) and
\(Y_i=y+\varepsilon_{Y,i}\), with zero-mean errors and cross-covariance
\(\Sigma_{BY}\). Then

\[
\mathbb E\det(B_i,Y_i)
=\det(b,y)+(\Sigma_{BY})_{12}-(\Sigma_{BY})_{21}.
\]

\end{minipage}\par

\par
\noindent\begin{minipage}{\linewidth}

For \(n\) iid pairs,

\[
\mathbb E\det(\bar B,\bar Y)
=\det(b,y)+
\frac{(\Sigma_{BY})_{12}-(\Sigma_{BY})_{21}}n.
\]

\end{minipage}\par

\textbf{Proof.} Expand the determinant. Linear error terms have zero
expectation, and the two cross-products contribute the respective
cross-covariances. Cross-covariance of sample means is divided by \(n\).
\(\square\) Averaging per-repeat areas or simply substituting sample
means does not automatically produce an unbiased mechanistic statistic.
T26 instead tests the population mean residual without treating the
bilinear area as an unbiased univariate outcome.

\par
\noindent\begin{minipage}{\linewidth}

If the actual target reference is \(b+\delta\) and external evidence
guarantees \(\|\delta\|\le\rho\), then

\[
\inf_{\|\delta\|\le\rho}\det[b+\delta,y]
=\det[b,y]-\rho\|y\|.
\]

\end{minipage}\par

\par
\noindent\begin{minipage}{\linewidth}

For \(y\ne0\), the smallest reference change reaching the zero-direction
boundary is

\[
\rho_*=\frac{|\det[b,y]|}{\|y\|}.
\]

\end{minipage}\par

\textbf{Proof.} We have \(\det[\delta,y]=\delta^\top(y_2,-y_1)^\top\),
whose coefficient vector has norm \(\|y\|\). Cauchy–Schwarz gives the
extremum, attained by choosing \(\delta\) in the opposite direction.
Solving the zero-determinant linear constraint with minimum norm yields
the second formula. \(\square\)

\par
\noindent\begin{minipage}{\linewidth}

With sampling error as well, a genuine joint-mean confidence region
\(\mathcal C\) can be used to check

\[
\inf_{(b,y)\in\mathcal C}
\{\det[b,y]-\rho\|y\|\}>0.
\]

\end{minipage}\par

If both coverage and the external drift bound are valid, this guarantees
positive direction under the permitted drift. If \(\rho\) is merely a
scanned sensitivity parameter, the output remains a sensitivity
analysis. It neither establishes that real drift has been covered nor
permits the \(K_2\) auxiliary ellipsoid of T27 to be treated as a joint
confidence region.

\Needspace{7\baselineskip}
\subsection{A10. The proper use of each conclusion in an empirical
paper}\label{a10.-the-proper-use-of-each-conclusion-in-an-empirical-paper}

\begingroup
\small

\begin{longtable}[]{@{}
  >{\raggedright\arraybackslash}p{(\columnwidth - 4\tabcolsep) * \real{0.3333}}
  >{\raggedright\arraybackslash}p{(\columnwidth - 4\tabcolsep) * \real{0.3333}}
  >{\raggedright\arraybackslash}p{(\columnwidth - 4\tabcolsep) * \real{0.3333}}@{}}
\toprule\noalign{}
\begin{minipage}[b]{\linewidth}\raggedright
Question
\end{minipage} & \begin{minipage}[b]{\linewidth}\raggedright
Main results
\end{minipage} & \begin{minipage}[b]{\linewidth}\raggedright
Conditions that cannot be omitted
\end{minipage} \\
\midrule\noalign{}
\endhead
\bottomrule\noalign{}
\endlastfoot
Can canonical distances identify temporal direction? & T02–T03 &
Specify distance, metric, states and readout; the comparison uses a
common discount \\
Does full relative-operator fitting automatically resolve reference
ambiguity? & T04, T07 & Learned reference structure and free current
components must enter the competitor set \\
Is a direction property determined by the data? & T05–T06, T13–T14 &
Every lawful compatible explanation must share it; retain switching and
mixture labels \\
Which reciprocal experiment supports a direction claim? & T08–T09, T11
& Common mapping, anchored dynamics and the stated mechanism family \\
How much observation rank is sufficient? & T10, T12 & Separate full
operators, linear functionals and restricted properties; assess true
projection visibility \\
What can be quantified after direction is identified? & T15, T17–T21 &
Sharp parameter sets or additional propagation shapes, blocks and
finite-kernel restrictions \\
Can one plane establish a single SR kernel? & T06, T16 & No; extra
templates test common action, whereas kernel identification needs
additional task information \\
Can temporal persistence create a backward pattern? & T23 &
Independently examine the history-filter alternative and actual probe
dependence \\
When can a statement be made under error? & T24–T28 & Valid error
bounds or sampling coverage; exclusion of entire continuous competitors
and reliable numerics \\
\end{longtable}

\endgroup

The final procedure distinguishes four outcomes: a nonempty compatible
set with one prespecified property; several properties remaining
compatible; rejection of every specified model; and insufficient data or
inferential qualification. The last includes too few repeated units,
unusable covariance, invisible relevant signal, or unsupported coverage
assumptions. Under the freely varying single-plane mean union in T06,
saturation generally prevents rejection of every model at the mean
level. Additional task blocks and parameter sharing provide a genuinely
falsifiable kernel-fit check.

Independent repeats must be defined by the actual sampling unit of a
complete paired map, not by recombined occurrence counts, numbers of
templates or imposed computational transformations. Distinct event
identifiers do not imply disjoint temporal support. Shared
preprocessing, slow drift and long-range dependence require examination.
Participants with different references and mechanisms cannot simply be
pooled as iid repetitions of one individual's mechanism.

\Needspace{7\baselineskip}
\subsection{A11. Algebraic reproduction and result
index}\label{a11.-algebraic-reproduction-and-result-index}

Programs \path{code/math_checks.py} and \path{code/math_additions.py}
reproduce the exact constructions, compensation formulas, inverse
relations and perturbation examples. Outputs and partial-discount bounds
are in \path{source_data/}. The registry
\path{math/theorem_registry.json} indexes T01–T28. General statements
are established by the proofs above; real-measurement methods and
provenance are in Part B.

\clearpage

\section{B. Real repeated measurements and
calibration}\label{b.-real-repeated-measurements-and-calibration}

\Needspace{7\baselineskip}
\subsection{E1. Purpose and levels of
evidence}\label{e1.-purpose-and-levels-of-evidence}

The empirical analyses connect the proposed measurement procedure to
existing neural recordings. We ask whether a reference pattern predicts
later measurements, whether a task-compatible readout preserves
directional information under a known transformation, and how
acquisition structure and reference transfer affect the resulting
decision. Known-transform calibration applies a specified operator to a
measured response, providing a ground truth for the transformation while
retaining actual measurement variation.

We distinguish three endpoints: reference prediction on actual
earlier/later measurements; known-transform calibration under explicit
paired-error assumptions; and limitations revealed by the physical
acquisition hierarchy or transfer across recordings. Successful
prediction, conditional exclusion of a direction, and proof of an
SR-specific biological mechanism are separate claims.

\Needspace{7\baselineskip}
\subsection{E2. Data, states and acquisition
units}\label{e2.-data-states-and-acquisition-units}

The main empirical figure uses a subset of the circular-position EEG
localizer from Turner et al.~(2025) {[}E1{]}. The original study
included 18 participants; the present analysis uses the two previously
downloaded localizer recordings of one participant, labelled ID13 in the
prior analysis report. Each supplied recording contains 1,980 eligible
events, 40 position labels and two physical blocks separated by the
localizer break. A block is not a participant. We retain the original
paper's 17 posterior electrodes: P7, P5, P3, P1, Pz, P2, P4, P6, P8,
PO7, PO3, POz, PO4, PO8, O1, Oz and O2.

The early and late windows are 100–150 ms and 200–250 ms after
stimulus onset, respectively, with subtraction of a \(-200\)–0-ms
baseline. The analysis inputs are the derived event arrays in the
archived calibration package. Their named windows are \texttt{early} and
\texttt{late}; exact window bounds and the ID13 mapping are recorded in
the source statistical appendix rather than embedded as extraction
indices or participant fields in the NPZ. The reproducibility unit for
the present calibration is therefore the supplied event-level
measurement array.

Cross-record stress additionally uses existing repeated localizer
measurements from the Kern MEG archive, DOI 10.5281/zenodo.8001755
{[}E2{]}. The Ekman et al.~localizer provides a supplementary
reference-estimation example comprising two selected participants and
two regions, V1 and hippocampus {[}E3{]}. None of these subsets is
presented as the original study's full participant sample.

\Needspace{7\baselineskip}
\subsection{E3. Reference estimation with separated training and
evaluation}\label{e3.-reference-estimation-with-separated-training-and-evaluation}

\Needspace{6\baselineskip}
\subsubsection{E3.1 Temporal splits and estimator
candidates}\label{e3.1-temporal-splits-and-estimator-candidates}

Within each physical Turner block, the midpoint of observed event-onset
times separates earlier controls from later evaluation measurements.
Events within 0.5 s of either side of that midpoint are excluded. Across
eight recording-by-block-by-window contexts, there are 491 or 492
control events and 492 or 495 evaluation events. State counts in the
control pools may differ, ranging from five to 22; extra eligible
controls are not discarded solely to balance states. Training and
evaluation event identities do not overlap. The closest onset gap at the
split is approximately 1.20 s. This avoids direct boundary reuse, but
does not establish temporal independence of EEG errors.

Internal validation holds out one control event per state on each fold
and forms training means from the other controls. Candidates include the
direct mean, zero pattern, scalar shrinkage, truncated singular-value
estimates and Fourier state smoothing that retains complete sine/cosine
pairs. Shrinkage coefficients range from zero to one in increments of
0.1. Fourier candidates retain one, two, four, eight or 19 harmonic
pairs, or the entire centered state space. Retaining complete pairs does
not favor one rotation direction. Selection uses control-only
full-matrix mean squared error (MSE), without reading the later
evaluation target or transformation labels.

The main empirical figure presents the outer-evaluation results for the
internally selected Fourier estimator family. Each point is a
block-specific earlier/later prediction endpoint. Estimator development
and evaluation are retrospective. Within each fit, the later segment is
reserved for evaluation and all parameter selection uses the earlier
controls.

\Needspace{6\baselineskip}
\subsubsection{E3.2 Task-plane loss and the zero
baseline}\label{e3.2-task-plane-loss-and-the-zero-baseline}

Let the state-centered reference estimate be
\(\widehat B\in\mathbb R^{40\times17}\), and let \(X\) contain later
state-wise means. The fixed first circular harmonic plane is

\[
C=\sqrt{\frac{2}{40}}
\begin{bmatrix}
\cos(2\pi j/40)\\
\sin(2\pi j/40)
\end{bmatrix}_{j=0}^{39}.
\]

The two task-plane losses are

\[
L_C(\widehat B,X)=\frac{\|C(\widehat B-X)\|_F^2}{2\times17},
\qquad L_C(0,X)=\frac{\|CX\|_F^2}{2\times17}.
\]

Block-specific gain is \(G_C=1-L_C(\widehat B,X)/L_C(0,X)\). Zero is
defined after removing the component shared by all states: it predicts
no state differences, rather than no brain activity. This baseline is
necessary because heavy shrinkage can outperform a noisy empirical mean
while retaining no useful state-dependent signal.

If the later target satisfies \(X=B_*+\varepsilon\) with
\(E[\varepsilon\mid\text{training data}]=0\), the expected difference
between two fixed training estimates' prediction losses equals the
difference between their squared errors relative to \(B_*\); the common
test-noise term cancels. A realized prediction loss nevertheless is
neither a deterministic error relative to \(B_*\) nor an upper bound on
that error. Drift or changes in conditional reference means alter this
interpretation.

\Needspace{6\baselineskip}
\subsubsection{E3.3 Reference-prediction
results}\label{e3.3-reference-prediction-results}

\Needspace{9\baselineskip}

\begingroup
\small

\begin{longtable}[]{@{}
  >{\raggedright\arraybackslash}p{(\columnwidth - 4\tabcolsep) * \real{0.2727}}
  >{\raggedleft\arraybackslash}p{(\columnwidth - 4\tabcolsep) * \real{0.3636}}
  >{\raggedleft\arraybackslash}p{(\columnwidth - 4\tabcolsep) * \real{0.3636}}@{}}
\toprule\noalign{}
\begin{minipage}[b]{\linewidth}\raggedright
Physical recording and block
\end{minipage} & \begin{minipage}[b]{\linewidth}\raggedleft
Early-window gain over zero
\end{minipage} & \begin{minipage}[b]{\linewidth}\raggedleft
Late-window gain over zero
\end{minipage} \\
\midrule\noalign{}
\endhead
\bottomrule\noalign{}
\endlastfoot
Recording 1, block 1 & \(-8.3292\)\% & 16.9238\% \\
Recording 1, block 2 & 0.0000\% & 6.8747\% \\
Recording 2, block 1 & 25.1302\% & 32.3970\% \\
Recording 2, block 2 & 29.3631\% & 57.9619\% \\
\end{longtable}

\endgroup

Averaging losses over the four physical blocks before taking their ratio
gives an early-window plane MSE of 10.313989 against 12.094698 for zero,
a \textbf{14.7231\%} gain. The corresponding late-window values are
4.386882 and 5.998847, a \textbf{26.8713\%} gain. The two windows are
reported separately and are not pooled as independent samples.

All four late-window blocks improve, whereas early-window improvement
occurs only in the second recording. These data support predictability
in the specified plane of this subset, not a general claim of
within-person stability across recordings. Moreover, late-window
full-matrix average MSE remains higher than its full-matrix zero
baseline. Predicting a useful low-dimensional reference does not recover
the entire state operator. The window with the best reference prediction
also need not provide the strongest directional exclusion, because these
objectives weight different aspects of error.

The block comparisons describe realized prediction losses. Stability of
latent reference precision or equality of expected prediction risk
across blocks is a separate statistical question.

\Needspace{7\baselineskip}
\subsection{E4. Known-SR transformations and a task-compatible
readout}\label{e4.-known-sr-transformations-and-a-task-compatible-readout}

\Needspace{6\baselineskip}
\subsubsection{E4.1 Regrouped state maps and training
restrictions}\label{e4.1-regrouped-state-maps-and-training-restrictions}

We form a complete state matrix by combining the kth occurrence of each
state. The minimum state count in Turner recording 2 is 38, yielding 38
matrices of size 40(\times)17. The first four are used only to fit the
reference, sensor whitening and readout. The remaining 34 alternate
between reference and target-base measurements, giving 17 pairs.
Training uses 160 original events and inference uses 1,360, with
disjoint event identities.

This grouping does not create new independent acquisitions. Eighteen of
the 38 maps span both physical blocks, and the median temporal span of a
map is 133.318 s. Occurrence-map time intervals overlap even though
individual events are not reused.

The reference estimator is selected among scalar, SVD and Fourier
families by training-only validation. The task may retain the native
state order or use a training-derived order. For the latter, the leading
two training-reference components, deterministic sign choices and a
linear assignment place states on a circular order so that the
quarter-cycle plane \(k=10\) retains stronger training contrasts. This
is a concrete candidate order for a future experiment; the participant
did not relearn that order during the present calibration.

\Needspace{6\baselineskip}
\subsubsection{E4.2 Preserving the operator
action}\label{e4.2-preserving-the-operator-action}

Let \(Z=C_{\rm eff}XW\) be a measurement projected to the fixed state
plane and whitened with fixed sensor weights, and let
\(R=C_{\rm eff}\widehat BW\) be the training template. With
\(J=\left[\begin{smallmatrix}0&-1\\1&0\end{smallmatrix}\right]\), define

\[
\mathcal L_R(Z)=\frac{1}{\|R\|_F^2}
\begin{bmatrix}\langle R,Z\rangle_F\\\langle JR,Z\rangle_F\end{bmatrix}.
\]

\textbf{Implementation and theoretical normalization.} The theoretical
readout in Supplementary T12 divides by \(\|R\|_F\), whereas the
empirical implementation above divides by \(\|R\|_F^2\). With
\(s=1/\|R\|_F>0\), the implemented readout is the theoretical readout
multiplied by the same training-frozen positive scale \(s\) for both
reference and target. Their relative angle is unchanged, their oriented
area is multiplied by \(s^2\) without changing sign, and the
task-equivariance identity is preserved. For a fixed candidate operator,
the residual and its sample covariance become \(r_T'=s r_T\) and
\(V_T'=s^2V_T\). Thus, with nondegenerate covariance and in exact
arithmetic,

\[
(r_T')^\top(V_T')^{-1}r_T'=r_T^\top V_T^{-1}r_T.
\]

At fixed sample size and nominal threshold, the two normalization
conventions therefore yield identical candidate-residual inversion. This
equivalence concerns only a \textbf{common scale after the other
training choices and candidate family have been frozen}. Reselecting
whitening, templates, regularization strengths or other processing may
change the readout; the identity does not imply that all regularization
parameters or fitted results are automatically invariant. Degenerate
norms or covariance still require abstention.

The identity \(\mathcal L_R(JZ)=J\mathcal L_R(Z)\) preserves the action
of every plane operator \(uI+vJ\). If the template is zero or its
specified plane vanishes numerically, the procedure abstains rather than
fitting a favorable replacement on evaluation data. Whitening, state
order, template and readout are fixed from training, and the same map is
applied to reference and target measurements.

\Needspace{6\baselineskip}
\subsubsection{E4.3 What the known transformation
changes}\label{e4.3-what-the-known-transformation-changes}

A known \(T\) acts on each two-dimensional base measurement \(v_i\) to
create \(y_i=Tv_i\). Canonical SR calibration uses
\(T=(I-\gamma A)^{-1}\) or \((I-\gamma A^\top)^{-1}\), where \(A\) is
the cycle operator on the selected plane. The calibration discounts are
.25, .5, .8 and .95. Additional archived conditions allow separate
current and predictive gains.

The transformation acts on the entire measured signal-plus-noise vector.
No virtual participants or added simulated noise are generated, but the
transformed target is also not a newly acquired response to a natural
learning task. These conditions test the readout's algebraic behavior
and conditional discriminability in measured repeat structure; they do
not estimate conventional experimental power with a fixed
biological-noise distribution or establish SR-specific biology.

This empirical analysis calibrates a directional rule under a specified
reference relationship. Participants did not perform the proposed
reciprocal tasks, and the exclusive FF/BB/FB/BF regions of the pure
complete-SR families were not empirically validated. A known canonical
backward SR specifies the imposed calibration operator. Its label
identifies the calibration ground truth; the measured endpoint is
directional exclusion under that transformation.

\Needspace{7\baselineskip}
\subsection{E5. Joint error, continuous exclusion and three conditional
positives}\label{e5.-joint-error-continuous-exclusion-and-three-conditional-positives}

The four-dimensional paired samples \((b_i,y_i)\) provide a joint mean
and covariance. The primary rule inverts \textbf{two-dimensional
paired-residual tests of candidate operators}; its auxiliary ellipsoid
is not a simultaneous four-dimensional mean-confidence ellipsoid.
Directional boundaries are optimized continuously rather than checked
only at a few discount grid points. Conditional coverage requires pairs
that are independent and identically Gaussian distributed given
training, a correct common untransformed-reference mean relationship,
nondegenerate residual covariance for the true candidate, frozen
training choices and the required independence between training and
evaluation. Exchangeability alone, or distinct event identities, is
insufficient.

The main empirical figure reports the minimum quadratic statistic at the
zero-direction boundary divided by the critical value. With 17 pairs and
nominal \(\alpha=.05/54\), the critical value is 1.447336. The
denominator 54 refers to 27 measurement/task contexts multiplied by two
template versions. Each context contains further known-transformation
conditions, so the full result table is not limited to 54 rows. A ratio
exceeding one excludes the relevant direction boundary under the
specified error model. The plotted segment is a margin over that
threshold, not an uncertainty interval.

\Needspace{8\baselineskip}

\begingroup
\small

\begin{longtable}[]{@{}
  >{\raggedright\arraybackslash}p{(\columnwidth - 8\tabcolsep) * \real{0.1579}}
  >{\raggedleft\arraybackslash}p{(\columnwidth - 8\tabcolsep) * \real{0.2105}}
  >{\raggedleft\arraybackslash}p{(\columnwidth - 8\tabcolsep) * \real{0.2105}}
  >{\raggedleft\arraybackslash}p{(\columnwidth - 8\tabcolsep) * \real{0.2105}}
  >{\raggedleft\arraybackslash}p{(\columnwidth - 8\tabcolsep) * \real{0.2105}}@{}}
\toprule\noalign{}
\begin{minipage}[b]{\linewidth}\raggedright
Frozen training readout
\end{minipage} & \begin{minipage}[b]{\linewidth}\raggedleft
Known backward-SR discount
\end{minipage} & \begin{minipage}[b]{\linewidth}\raggedleft
Boundary/critical ratio
\end{minipage} & \begin{minipage}[b]{\linewidth}\raggedleft
Nominal 54-context adjusted p
\end{minipage} & \begin{minipage}[b]{\linewidth}\raggedleft
Phase
\end{minipage} \\
\midrule\noalign{}
\endhead
\bottomrule\noalign{}
\endlastfoot
Native order, k=1 & .95 & 1.206961 & .020613 & \(-67.4544\)° \\
Designed order, k=10 & .80 & 1.156972 & .025294 & \(-38.6598\)° \\
Designed order, k=10 & .95 & 1.341880 & .012182 & \(-43.5312\)° \\
\end{longtable}

\endgroup

All three reuse the same participant, second recording, early window and
17 pairs; they are not three independent replications. Original-A and
B-trained-A versions of the native k=1 case are statistically equivalent
through common scaling and appear only once. The two designed-plane
positives use the updated training template. Positive scalar shrinkage
by itself does not improve a scale-invariant decision.

The corresponding uniform covariance increases needed to reach the
nominal boundary are approximately 20.70\%, 15.70\% and 34.19\%. These
values describe geometric sensitivity; they are not estimated
corrections for actual EEG dependence. All forward-labelled conditions
abstain at the same joint threshold, so no symmetric forward/backward
accuracy is reported.

The nominal adjustment controls the stated 54-context comparison set
under the paired-error model. The analysis belongs to a retrospective
development sequence, so this adjustment does not include the full
sequence of methodological choices. Temporal dependence, shared upstream
processing and reference drift determine whether the conditional
sampling model describes an acquisition. The three results are
consequently reported as conditional calibration outcomes.

\Needspace{7\baselineskip}
\subsection{E6. Physical-block restrictions and cross-record
stress}\label{e6.-physical-block-restrictions-and-cross-record-stress}

Restricting the designed k=10, canonical backward \(\gamma=.95\)
condition to each physical block leaves six and seven complete pairs.
Both analyses abstain at the same nominal joint threshold. This
restriction changes available repeats, means and covariance estimates,
so its outcome cannot be uniquely attributed to temporal dependence.
Treating only the two original blocks as independent units instead
leaves insufficient units for the required four-dimensional joint
covariance. The resulting constraint belongs in the design of future
acquisitions.

Cross-record stress preserves the source-trained \(C_{\rm eff}\), \(W\),
\(R\) and \(H\), without refitting favorable coordinates in the target
recording. Within-record and cross-record comparisons use the same
source reference and matched target sample budgets. At the nominal joint
threshold, \textbf{1,200/1,200} cross-record computed conditions
abstain: 570 Turner and 630 Kern conditions. Discounts, transformation
families and readouts reuse the same recordings; these counts are
neither participants nor independent experiments.

The true reference mean may change between recordings. Consequently,
these conditions do not estimate a type-I error rate under a known null.
Universal abstention establishes neither reference equivalence nor the
absence of SR; it means that the current procedure does not support a
unique directional declaration in these tested transport settings.

\Needspace{7\baselineskip}
\subsection{E7. Supplementary fMRI reference
example}\label{e7.-supplementary-fmri-reference-example}

The Ekman example uses previously processed localizer time series and
extracted pattern matrices. Each participant/region contains eight
positions with eight events each; the first four events per state train
the estimator and the last four evaluate it. Actual event times and the
known extraction windows support that split, while shared whole-record
processing and haemodynamic dependence remain.

S01 V1 selects scalar shrinkage \(\lambda\)=.3. Full-pattern outer MSE
is .05297993, versus .06589265 for zero and .06411860 for the direct
mean: gains of 19.5966\% and approximately 17.37\%, respectively. Both
participants' hippocampal estimates select zero. S02 V1 scalar and SVD
estimates also select zero, while its Fourier estimate gains
approximately .5454\% over zero. All contexts remain in
\path{source_data/empirical_ekman_reference_all.csv}. This example
illustrates why reference prediction needs a zero baseline. It does not
diagnose a direction error in the original study or estimate a general
magnitude of localizer contamination.

\Needspace{7\baselineskip}
\subsection{E8. Numerical verification and reproducible analysis
units}\label{e8.-numerical-verification-and-reproducible-analysis-units}

The empirical package preserves event-level inputs, source tables and
the checks connecting them to the reported results. The portable script
\path{code/empirical_check_fig07_portable.py} refits the 40 Turner
reference estimates from the included measured-array excerpt,
reconstructs the two frozen readouts used in the positive conditions,
and checks the aggregation of prediction gains, boundary ratios and
cross-record outcomes. The maximum discrepancy in the reconstructed
reference matrices is zero; the maximum discrepancy in loss values is
\(3.55\times10^{-15}\). Both frozen readouts are reproduced with zero
discrepancy. Training-event identities and disjoint training/evaluation
event sets also agree with the archived inputs. These computations start
from derived measurements; raw-EEG preprocessing and the
acquisition-level independence model lie upstream of this
reproducibility unit.

For the earlier continuous-family calibration,
\path{code/empirical_check_dfb_tables.py} joins the archived fold-level
decisions and observation-class audit, verifies the sufficient
inequalities, and recreates the counts reported in E9. Source-file
hashes and original archive paths are recorded in
\path{empirical/dFB_provenance.json},
\path{empirical/historical_source_manifest.json} and
\path{empirical/round1_source_manifest.json}. Verification results
appear in \path{empirical/fig07_portable_checks.json} and
\path{empirical/dFB_table_checks.json}. Figure values are read from the
corresponding CSV files.

The empirical endpoints are defined at their actual scale: event-level
prediction for reference estimates; computational conditions for
known-transform calibration; physical blocks and recordings for
acquisition and transfer checks; and participants only for analyses
whose sampling unit is a participant. Repetition of a computational
condition does not increase the number of independent acquisitions.

\Needspace{7\baselineskip}
\subsection{E9. Continuous-family separation in measured Kern and Turner
repeats}\label{e9.-continuous-family-separation-in-measured-kern-and-turner-repeats}

\Needspace{6\baselineskip}
\subsubsection{E9.1 Data structure and candidate
families}\label{e9.1-data-structure-and-candidate-families}

This calibration uses one participant from the Kern MEG archive, DSMR101
{[}E2, E4{]}, and one participant from the Turner EEG archive, ID13
{[}E1{]}. Each dataset contributes two response windows, three state
spaces and four reused reference splits. The state spaces are a single
Fourier plane, two Fourier planes and the full centered state space:
dimensions 2, 4 and 11 for Kern, and 2, 4 and 39 for Turner. Thus there
are \(2\times2\times3\times4=48\) reference-fold settings.

Each setting contains 18 imposed directional transformations, formed by
two directions, three discounts \(\gamma_0\in\{.2,.5,.8\}\) and three
predictive strengths \(\rho\in\{.1,.3,1\}\), together with one
current-only control. There are 912 fold-level conditions in total,
including 864 directional conditions. Four-fold aggregation gives 228
conditions, of which 216 are directional. These counts describe
transformations and splits of two participants' recordings.

\par
\noindent\begin{minipage}{\linewidth}

The fitted candidates are

\[
T_j(c,\alpha,\gamma)S=cS+\alpha N_\gamma(A_j)S,
\qquad N_\gamma(A)=A(I-\gamma A)^{-1},
\]

\end{minipage}\par

with a free current coefficient \(c\in\mathbb R\), predictive gain
\(\alpha\geq0\), and \(\gamma\in[0,.95]\). Forward and backward
candidates use \(A\) and \(A^\top\); the symmetric-transition candidate
uses \((A+A^\top)/2\). A current-only model is also included. Two
symmetric formulas that produce the same predictions on these cycle
tasks are merged into one observation class. A fit with
\(\alpha\leq10^{-12}\), or with a prediction observationally equivalent
to current-only, is assigned to the current class regardless of the
candidate's nominal directional label.

\par
\noindent\begin{minipage}{\linewidth}

Let \(R,V\) denote the training reference and training target-base
measurement, and \(S,Z\) their test counterparts. The known operator
\(T_0\) produces targets \(T_0V\) and \(T_0Z\). Both the signal and the
measurement fluctuation are transformed. The imposed strength is defined
on the training target-base input:

\[
\rho=\frac{\alpha_0\|Q_VN_{\gamma_0}(A_j)V\|_F}{\|V\|_F},
\]

\end{minipage}\par

where \(Q_V\) removes the vectorized current-pattern direction. On a
different reference \(S\), the predictive residual is computed using the
same frozen \(\alpha_0\); its relative magnitude need not remain
\(\rho\). Sensor whitening is estimated from the training reference.
Kern's upstream signal-space projection was estimated from the complete
first localizer, so the four subsequent splits share that preprocessing.

\Needspace{6\baselineskip}
\subsubsection{E9.2 A fixed true point and a continuous competing
family}\label{e9.2-a-fixed-true-point-and-a-continuous-competing-family}

Allowing \(\alpha=0\) makes every directional family intersect the
current family. The minimum distance between the unrestricted forward
and backward families is therefore zero. The useful quantity here is the
distance from a specified true prediction with a nonzero predictive
component to the entire competing family.

\par
\noindent\begin{minipage}{\linewidth}

For a fixed reference \(S\), write

\[
r_S=\alpha_0\|Q_SN_{\gamma_0}(A_j)S\|_F,
\qquad
u_0=\frac{Q_SN_{\gamma_0}(A_j)S}{\|Q_SN_{\gamma_0}(A_j)S\|_F}.
\]

\end{minipage}\par

\par
\noindent\begin{minipage}{\linewidth}

For a competing family \(k\), let \(\nu_k(\gamma)\) be its similarly
normalized, current-residualized predictive direction. Optimizing the
current coefficient over \(\mathbb R\) and the predictive gain over
\([0,\infty)\) gives

\[
m_{j\rightarrow k,S}
=r_S\sqrt{1-\left[\max\left\{0,
\sup_{\gamma\in[0,.95]}\langle\nu_0,\nu_k(\gamma)\rangle_F
\right\}\right]^2}.
\]

\end{minipage}\par

When a competing predictive residual vanishes, that candidate belongs to
the current observation class and its distance is \(r_S\); normalization
is applied only to nonzero residuals. The binary margin compares forward
with backward. The multiclass margin also includes the symmetric and
current-only alternatives and takes the minimum distance. Continuous
optimization supplies a lower bound \(\underline m_S\) on this
point-to-family separation. The calculations use numerical analytic
interval bounds with independent witness checks; they are floating-point
bounds, without outward-rounded interval arithmetic. The finite discount
grid used for fitting and the continuous domain used for exclusion are
recorded separately.

\Needspace{6\baselineskip}
\subsubsection{E9.3 The error that can change a model
comparison}\label{e9.3-the-error-that-can-change-a-model-comparison}

\par
\noindent\begin{minipage}{\linewidth}

All candidate predictions in a setting lie in the common space

\[
U_S=\operatorname{span}\{\operatorname{vec}(S),
\operatorname{vec}(AS),\ldots,\operatorname{vec}(A^{q-1}S)\},
\]

\end{minipage}\par

\par
\noindent\begin{minipage}{\linewidth}

where \(q\) is the number of state contrasts. For these cycle operators,
polynomial reduction also includes the backward and symmetric
candidates. The space has dimension at most \(q\), although a full
measurement has \(q\) times the number of channels coordinates. For
every candidate \(f\in U_S\),

\[
\|Y-f\|^2=\|\Pi_{U_S}Y-f\|^2+
\|(I-\Pi_{U_S})Y\|^2.
\]

\end{minipage}\par

The last term is common to all candidate scores. Its removal preserves
their pairwise squared-error differences and the nearest-family decision
exactly.

\par
\noindent\begin{minipage}{\linewidth}

The calibration center is \(\mu_S=T_0S\), so the realized discrepancy of
the transformed test measurement is

\[
E=T_0(Z-S),\qquad T_0Z=\mu_S+E.
\]

\end{minipage}\par

\par
\noindent\begin{minipage}{\linewidth}

Across the 864 directional conditions, the median ratios are

\[
\frac{\|\Pi_{U_S}E\|}{\|E\|}=.596376,
\qquad
\frac{\|Q_S\Pi_{U_S}E\|}{\|E\|}=.191525.
\]

\end{minipage}\par

These are ratios of error norms, not percentages of explained variance
or reductions in prediction MSE. The second projection is appropriate
when each candidate can refit its current coefficient freely over
\(\mathbb R\) on the target being classified. A current coefficient
frozen from training defines a different decision rule and requires its
own transfer-error term.

Independent SVD and spectral constructions of \(\Pi_{U_S}\) agree within
\(6.01\times10^{-13}\) across the 48 reference settings. The
corresponding score-difference identity agrees within
\(1.25\times10^{-12}\) across the 4,560 archived candidate scores. The
archived input reconstruction reproduces training and test SSE within
\(3.98\times10^{-13}\) and \(2.28\times10^{-13}\), respectively.

\Needspace{6\baselineskip}
\subsubsection{E9.4 Sufficient conditions for the matching
nearest-family
rule}\label{e9.4-sufficient-conditions-for-the-matching-nearest-family-rule}

In target-wise nearest-family classification, each candidate refits
\(c\), \(\alpha\) and \(\gamma\) against the same reference \(S\) and
target \(T_0Z\). The fitting grid has 96 discounts from 0 to .95 in
steps of .01 and contains every imposed true discount. Consequently, the
correct fitting family contains the true prediction. Competitor
exclusion uses the larger continuous family.

If \(\varepsilon\) bounds the error in the score-relevant space, the
correct prediction lies within \(\varepsilon\) of the target and every
competing prediction is at least \(\underline m_S-\varepsilon\) away.
Thus \(\underline m_S>2\varepsilon\) is sufficient for a correct
nearest-family decision. Using the realized calibration error gives the
following deterministic check:

\Needspace{8\baselineskip}

\begingroup
\small

\begin{longtable}[]{@{}
  >{\raggedright\arraybackslash}p{(\columnwidth - 6\tabcolsep) * \real{0.2000}}
  >{\raggedleft\arraybackslash}p{(\columnwidth - 6\tabcolsep) * \real{0.2667}}
  >{\raggedleft\arraybackslash}p{(\columnwidth - 6\tabcolsep) * \real{0.2667}}
  >{\raggedleft\arraybackslash}p{(\columnwidth - 6\tabcolsep) * \real{0.2667}}@{}}
\toprule\noalign{}
\begin{minipage}[b]{\linewidth}\raggedright
Error norm used in the sufficient condition
\end{minipage} & \begin{minipage}[b]{\linewidth}\raggedleft
Binary passes / 864
\end{minipage} & \begin{minipage}[b]{\linewidth}\raggedleft
Multiclass passes / 864
\end{minipage} & \begin{minipage}[b]{\linewidth}\raggedleft
Incorrect matching-rule decisions among passes
\end{minipage} \\
\midrule\noalign{}
\endhead
\bottomrule\noalign{}
\endlastfoot
Full measurement, \(\|E\|\) & 0 & 0 & 0 \\
Common prediction space, \(\|\Pi_{U_S}E\|\) & 6 & 6 & 0 \\
Common space after removal of current, \(\|Q_S\Pi_{U_S}E\|\) & 80 & 77 &
0 \\
\end{longtable}

\endgroup

The smallest positive inequality margin is approximately
\(6.74\times10^{-4}\), well above the observed projection discrepancies.
These counts are a post hoc check of a deterministic sufficient
condition with a known transformation and a computable error. They have
no nominal confidence level and are distinct from the 17-pair residual
inference in E5.

The same conditions also reveal why a guarantee must name its decision
rule. Under the earlier rule, parameters are estimated on \(R,T_0V\) and
then frozen for prediction on \(S\). Using the same observation classes
for both rules gives:

\Needspace{7\baselineskip}

\begingroup
\small

\begin{longtable}[]{@{}
  >{\raggedright\arraybackslash}p{(\columnwidth - 8\tabcolsep) * \real{0.1579}}
  >{\raggedleft\arraybackslash}p{(\columnwidth - 8\tabcolsep) * \real{0.2105}}
  >{\raggedleft\arraybackslash}p{(\columnwidth - 8\tabcolsep) * \real{0.2105}}
  >{\raggedleft\arraybackslash}p{(\columnwidth - 8\tabcolsep) * \real{0.2105}}
  >{\raggedleft\arraybackslash}p{(\columnwidth - 8\tabcolsep) * \real{0.2105}}@{}}
\toprule\noalign{}
\begin{minipage}[b]{\linewidth}\raggedright
Conditions satisfying the target-wise bound
\end{minipage} & \begin{minipage}[b]{\linewidth}\raggedleft
Frozen rule: correct visible direction
\end{minipage} & \begin{minipage}[b]{\linewidth}\raggedleft
Frozen rule: current-only
\end{minipage} & \begin{minipage}[b]{\linewidth}\raggedleft
Frozen rule: symmetric
\end{minipage} & \begin{minipage}[b]{\linewidth}\raggedleft
Target-wise rule: correct visible direction
\end{minipage} \\
\midrule\noalign{}
\endhead
\bottomrule\noalign{}
\endlastfoot
Binary, 80 conditions & 42 & 38 & 0 & 80 \\
Multiclass, 77 conditions & 39 & 37 & 1 & 77 \\
\end{longtable}

\endgroup

The 37 current-only outcomes and one symmetric outcome in the second row
are failures to recover a unique direction; they are not 38
forward/backward reversals. The two procedures answer different
questions: prediction with transferred parameters, and classification
after fitting the target. Their difference therefore illustrates a
missing error term, rather than an improvement in independent prediction
accuracy.

\par
\noindent\begin{minipage}{\linewidth}

Specifically, with \(\widehat T_{\rm true}\) denoting the correctly
labelled family's training fit,

\[
q_S=\|\widehat T_{\rm true}S-T_0S\|
\]

\end{minipage}\par

\par
\noindent\begin{minipage}{\linewidth}

measures parameter-transfer error. A sufficient bound for the frozen
rule is

\[
\underline m_S>2\|\Pi_{U_S}E\|+q_S.
\]

\end{minipage}\par

\par
\noindent\begin{minipage}{\linewidth}

No directional condition passes this conservative bound. The tighter
realized-residual bound

\[
\underline m_S>\|\Pi_{U_S}E\|
+\|\Pi_{U_S}(T_0Z-\widehat T_{\rm true}S)\|
\]

\end{minipage}\par

passes 10 binary and 10 multiclass fold-level conditions, all correctly
classified. No four-fold aggregated condition passes either frozen-rule
bound. A sufficient condition can abstain while a particular decision
happens to be correct; its purpose is to identify a region in which that
decision is assured by the stated error comparison.

\Needspace{6\baselineskip}
\subsubsection{E9.5 Predicting unknown errors and resolving
discounts}\label{e9.5-predicting-unknown-errors-and-resolving-discounts}

A future target does not reveal \(T_0(Z-S)\). The archived analysis
therefore also examined empirical scales derived from training-pair
differences and reference repeats. These scales describe observed
variation; they are not confidence bounds on the next target's error.
Their ability to rank successful frozen-rule conditions differed between
the two datasets. For the multiclass comparison, the
pair-plus-transfer-error index had AUROC .537 for Kern and .901 for
Turner. These values describe rankings of reused computational
conditions. Participant and dataset are confounded because each dataset
contributes one participant.

Cross-dataset threshold exploration selected a source threshold with at
least ten passing conditions and at least 90\% observed correct
decisions, then applied it unchanged to the other dataset. Only two of
20 direction-by-index-by-transfer combinations supplied such a source
threshold. They changed from 12/12 to 9/14 and from 9/10 to 27/36
correct conditions on transfer. Neither retained the source criterion.
The corresponding tables preserve arithmetic ties and numerical bounds
on rankings; those bounds describe optimization precision, not sampling
confidence. A separate THINGS-fMRI calibration used disjoint groups of
six sessions for threshold construction and evaluation, and likewise did
not yield the specified transferable low-error threshold. This analysis
is catalogued under D05 in E11.

Discount resolution poses an additional question: can the true point be
separated from same-direction candidates with
\(|\gamma-\gamma_0|\geq.2\)? In a single rotation plane, removing the
free current term leaves only one predictive direction. The free
predictive gain absorbs the effect of \(\gamma\), so this margin is
exactly zero. Two planes can create a nonzero shape difference:

\Needspace{11\baselineskip}

\begingroup
\small

\begin{longtable}[]{@{}
  >{\raggedright\arraybackslash}p{(\columnwidth - 6\tabcolsep) * \real{0.2000}}
  >{\raggedleft\arraybackslash}p{(\columnwidth - 6\tabcolsep) * \real{0.2667}}
  >{\raggedleft\arraybackslash}p{(\columnwidth - 6\tabcolsep) * \real{0.2667}}
  >{\raggedleft\arraybackslash}p{(\columnwidth - 6\tabcolsep) * \real{0.2667}}@{}}
\toprule\noalign{}
\begin{minipage}[b]{\linewidth}\raggedright
Dataset and state space
\end{minipage} & \begin{minipage}[b]{\linewidth}\raggedleft
Median unit discount-margin lower bound
\end{minipage} & \begin{minipage}[b]{\linewidth}\raggedleft
Frozen fits with reportable \(\gamma\) / 144
\end{minipage} & \begin{minipage}[b]{\linewidth}\raggedleft
Reportable and \(\lvert\widehat\gamma-\gamma_0\rvert<.2\) / 144
\end{minipage} \\
\midrule\noalign{}
\endhead
\bottomrule\noalign{}
\endlastfoot
Kern, one plane & 0 & 0 & 0 \\
Kern, two planes & .234863 & 124 & 52 \\
Kern, full 11-dimensional space & .228635 & 120 & 43 \\
Turner, one plane & 0 & 0 & 0 \\
Turner, two planes & .081264 & 112 & 27 \\
Turner, full 39-dimensional space & .234912 & 144 & 71 \\
\end{longtable}

\endgroup

Single-plane numerical upper bounds of approximately
\(2.11\times10^{-8}\) reflect rounding around the exact zero result.
Positive multi-plane margins establish geometric resolution, but no
discount condition passes the realized-error sufficient bound in these
measurements. A reportable fitted value and a guaranteed discount
resolution are therefore separate endpoints. Source files for E9 have
the prefix \path{source_data/dFB_}.

\Needspace{7\baselineskip}
\subsection{E10. Reference content, physical history and the
interpretation of temporal
weights}\label{e10.-reference-content-physical-history-and-the-interpretation-of-temporal-weights}

\Needspace{6\baselineskip}
\subsubsection{E10.1 A learned reference can contain temporal
organization}\label{e10.1-a-learned-reference-can-contain-temporal-organization}

The Ekman analysis separates the content of a post-learning reference
from its temporal direction {[}E3{]}. For each of 35 participants, the
author's \(8\times8\) localizer probability matrix is reduced to its 56
off-diagonal cells. The regression controls cue-position preference,
output-position preference, the four physical distances on the circle,
and mean level for pairs of sequence positions. Two additional contrasts
represent temporal proximity, coded by negative absolute distance within
the learned sequence, and direction, coded \(+1\) for future and \(-1\)
for past sequence positions. The contrasts are defined among the four
learned positions. Adding them increases design rank from 18 to 20.

The primary hippocampal input is the HPa array actually called by the
source Figure 6 notebook. HPa and the HP array used for Figure 5 are
separate derived outputs; the filename alone does not identify an
anatomical subdivision. Participant-level bootstrap intervals use 20,000
resamples, and sign-flip tests use 100,000 permutations. The four
primary comparisons are the two contrasts in hippocampus and V1, with
Holm adjustment.

\Needspace{9\baselineskip}

\begingroup
\small

\begin{longtable}[]{@{}
  >{\raggedright\arraybackslash}p{(\columnwidth - 6\tabcolsep) * \real{0.2000}}
  >{\raggedleft\arraybackslash}p{(\columnwidth - 6\tabcolsep) * \real{0.2667}}
  >{\raggedleft\arraybackslash}p{(\columnwidth - 6\tabcolsep) * \real{0.2667}}
  >{\raggedleft\arraybackslash}p{(\columnwidth - 6\tabcolsep) * \real{0.2667}}@{}}
\toprule\noalign{}
\begin{minipage}[b]{\linewidth}\raggedright
Primary source and contrast
\end{minipage} & \begin{minipage}[b]{\linewidth}\raggedleft
Mean coefficient
\end{minipage} & \begin{minipage}[b]{\linewidth}\raggedleft
Participant bootstrap 95\% interval
\end{minipage} & \begin{minipage}[b]{\linewidth}\raggedleft
Holm-adjusted sign-flip \(p\)
\end{minipage} \\
\midrule\noalign{}
\endhead
\bottomrule\noalign{}
\endlastfoot
Hippocampal Figure 6 array: temporal proximity & .0126685 & {[}.0049010,
.0206462{]} & .0164798 \\
Hippocampal Figure 6 array: direction & \(-.0004862\) &
{[}\(-.0027173\), .0016285{]} & 1 \\
V1: temporal proximity & \(-.0017576\) & {[}\(-.0052556\), .0018532{]} &
1 \\
V1: direction & \(-.0002642\) & {[}\(-.0016733\), .0011401{]} & 1 \\
\end{longtable}

\endgroup

Temporal-proximity coefficients have probability units per sequence
step; directional coefficients have probability units for the specified
signed contrast. The result supports temporal organization in the
hippocampal reference while leaving its directional component
unresolved. The participant is the resampling unit; the 56 cells are
within-participant observations. The source table is
\path{historical_localizer_unique_group.csv}.

\Needspace{6\baselineskip}
\subsubsection{E10.2 Physical timing and response
overlap}\label{e10.2-physical-timing-and-response-overlap}

For the two available continuous-fMRI participants, actual event times
define a linear mixing matrix under a specified haemodynamic response
function. With a response mean of 6 s, standard deviation of 3 s, an
unfiltered linear time-invariant calculation and the 3–13.5-s
extraction window, the largest off-diagonal contribution relative to the
mean diagonal contribution is 20.75\% for S01 and 20.98\% for S02. The
corresponding centered seven-dimensional mixing matrices retain full
contrast rank, with condition numbers 1.298 and 1.405. These are
conditional properties of the timing schedule and assumed response
kernel, rather than estimates of the proportion of neural activity
caused by the preceding stimulus.

Predictive evaluation asks a different question. In held-out rounds of
actual V1 measurements, adding previous-stimulus identity to current
identity changes pooled SSE by \(-3.283\)\% for S01 and +.616\% for S02,
where a positive value means improvement. The eight folds within a
participant overlap in training data. Thus the timing-based potential
for overlap does not by itself determine the observed benefit of a
history model. Source tables retain alternative response kernels,
filtering choices and extraction windows:
\path{historical_actual_history_mixing_summary.csv} and
\path{historical_localizer_history_prediction_summary.csv}.

\Needspace{6\baselineskip}
\subsubsection{E10.3 Fine-time-scale history in spiking
measurements}\label{e10.3-fine-time-scale-history-in-spiking-measurements}

The Allen analysis uses one mouse and one Visual Coding Neuropixels
session, including 118 natural images and a blank condition. The fixed
VISp subset contains 110 quality-selected units. From 5,950
presentations, the analysis excludes invalid intervals, blank targets,
and a three-event guard around temporal-group boundaries and
interruptions, leaving 4,559 target events. The four test groups contain
667, 1,463, 1,466 and 963 events. Blank events remain in the history
predictors. Each outer fit trains on three temporal groups, with ridge
penalties and history-feature scaling selected within those training
groups.

Models predict spike counts from current image identity (C), current and
preceding image identity (H1), the current and three preceding
identities (H3), or current and next identity (F1). Historical gains may
be zero, so every augmented model contains C. The reported quantity is
the reduction in standardized test SSE relative to C. Counts are
extracted in nonoverlapping 25-ms bins. The minimum observed interval to
the next stimulus is 250.188498 ms, placing all 0–250-ms bins before
its onset.

\Needspace{9\baselineskip}

\begingroup
\small

\begin{longtable}[]{@{}
  >{\raggedright\arraybackslash}p{(\columnwidth - 4\tabcolsep) * \real{0.2727}}
  >{\raggedleft\arraybackslash}p{(\columnwidth - 4\tabcolsep) * \real{0.3636}}
  >{\raggedleft\arraybackslash}p{(\columnwidth - 4\tabcolsep) * \real{0.3636}}@{}}
\toprule\noalign{}
\begin{minipage}[b]{\linewidth}\raggedright
Post-stimulus window
\end{minipage} & \begin{minipage}[b]{\linewidth}\raggedleft
H1 reduction in SSE relative to C
\end{minipage} & \begin{minipage}[b]{\linewidth}\raggedleft
F1 reduction in SSE relative to C
\end{minipage} \\
\midrule\noalign{}
\endhead
\bottomrule\noalign{}
\endlastfoot
0–25 ms & 1.1156\% & \(-.0024\)\% \\
25–50 ms & 1.3945\% & \(-.0031\)\% \\
50–75 ms & 1.0083\% & .0000\% \\
75–100 ms & .1644\% & \(-.0029\)\% \\
\end{longtable}

\endgroup

H1 improves prediction in each of the four outer folds for the first
three windows. These small increments establish predictable history
information in this recording after conditioning on current identity.
Residual sensory response, adaptation and other history-dependent
processes remain possible contributors. The four folds characterize one
animal's record. Full window and fold results are in
\path{historical_allen_timebins_summary.csv} and
\path{historical_allen_timebins_fold_improvements.csv}.

\Needspace{6\baselineskip}
\subsubsection{E10.4 Transferring a measured response kernel to rapid
sequences}\label{e10.4-transferring-a-measured-response-kernel-to-rapid-sequences}

The FASTIMAGES continuous-MEG example uses sub-01, 102 magnetometers,
100-Hz sampling and eight alternating localizer/sequence blocks. The
localizer contributes 160 ordinary stimulus presentations; 40 distractor
presentations are excluded from kernel estimation. The rapid-sequence
data contain 64 five-image sequences, with nominal stimulus-onset
intervals of 132, 164, 228 and 612 ms. Actual onset times enter each
prediction.

Leave-one-block-out fitting estimates a separate 0–1-s response for
every stimulus class and sensor from the other seven blocks. Training
localizer residuals determine channel scaling. Each sequence uses its
own prestimulus baseline. One candidate truncates a stimulus response
when the next physical stimulus begins; the other sums the complete
estimated responses to all stimuli already presented. Both share
position-dependent nonnegative gains and a training-estimated common
sensor offset.

\Needspace{10\baselineskip}

\begingroup
\small

\begin{longtable}[]{@{}
  >{\raggedright\arraybackslash}p{(\columnwidth - 4\tabcolsep) * \real{0.2727}}
  >{\raggedleft\arraybackslash}p{(\columnwidth - 4\tabcolsep) * \real{0.3636}}
  >{\raggedleft\arraybackslash}p{(\columnwidth - 4\tabcolsep) * \real{0.3636}}@{}}
\toprule\noalign{}
\begin{minipage}[b]{\linewidth}\raggedright
Stimulus-onset interval
\end{minipage} & \begin{minipage}[b]{\linewidth}\raggedleft
Full response superposition: held-out \(R^2\)
\end{minipage} & \begin{minipage}[b]{\linewidth}\raggedleft
Response truncated at next onset: held-out \(R^2\)
\end{minipage} \\
\midrule\noalign{}
\endhead
\bottomrule\noalign{}
\endlastfoot
132 ms & .031142 & .014922 \\
164 ms & .013198 & .020630 \\
228 ms & .026549 & .041725 \\
612 ms & .003114 & .009622 \\
All sequences & .015091 & .019519 \\
\end{longtable}

\endgroup

The richer response-overlap model improves prediction at the shortest
interval and loses at the others. Adding nonnegative forward, backward
or symmetric activation templates to the full sensory-history baseline
changes pooled SSE by \(-.00295\)\%, \(-.03332\)\% and \(-.01346\)\%,
respectively. These templates use the physical order of each five-image
sequence and a training-selected discount grid from .1 to .9. They
calibrate a specified model comparison in these measurements; the
physical sequence does not supply an independently established learned
cognitive graph.

For fixed discounts and unit predictive strength, projecting out the
stated history nuisance retains 88.94–97.13\% of the forward/backward
template distance, averaged across the eight folds. This geometric
survival is conditional on that design and fixed parameter comparison.
It does not establish exclusion of the complete continuous families or
power at the measured noise level. The response kernel itself also
requires validation when transferred from a localizer. Source tables are
\path{historical_fastimages_kernel_summary.csv} and
\path{historical_fastimages_kernel_discrimination_geometry.csv}.

\Needspace{6\baselineskip}
\subsubsection{E10.5 Exact cyclic example: finite propagation
coordinates are not physical lag
weights}\label{e10.5-exact-cyclic-example-finite-propagation-coordinates-are-not-physical-lag-weights}

A separate algebraic example explains a condition needed before applying
temporal moment tests. For true positive mixtures of discounts, the
physical lag weights obey a moment inequality such as
\(w_1w_3-w_2^2\geq0\). Coordinates estimated in a finite propagation
basis need not equal these \(w_h\), because longer lags can return to
the same propagation shapes.

\par
\noindent\begin{minipage}{\linewidth}

Let \(P\) be an \(n\)-state cycle with \(n\geq5\), and let
\(A=CPC^\top\) act on its complete centered \((n-1)\)-dimensional
contrast space. Then

\[
A^n=I,
\qquad A^{n-1}=-\sum_{k=0}^{n-2}A^k.
\]

\end{minipage}\par

\par
\noindent\begin{minipage}{\linewidth}

Grouping the infinite geometric series by its remainder modulo \(n\) and
then eliminating \(A^{n-1}\) gives

\[
(I-\gamma A)^{-1}
=\sum_{k=0}^{n-2}b_kA^k,
\qquad
b_k=\frac{\gamma^k-\gamma^{n-1}}{1-\gamma^n}.
\]

\end{minipage}\par

\par
\noindent\begin{minipage}{\linewidth}

The finite basis is linearly independent, so with reference \(B=I\) all
its coefficients are uniquely identified. Nevertheless,

\[
b_1b_3-b_2^2
=-\frac{\gamma^n(1-\gamma)^2}{(1-\gamma^n)^2}<0,
\qquad 0<\gamma<1.
\]

\end{minipage}\par

For \(n=5\) and \(\gamma=1/2\), the value is exactly \(-8/961\). The
residualized design formed by \(AB,A^2B,A^3B\) after removing the
current direction has rank three. Thus unique estimation of all three
finite coordinates coexists with a negative determinant. The true
infinite-kernel coefficients are \(w_1=\gamma\), \(w_2=\gamma^2\),
\(w_3=\gamma^3\) and satisfy \(w_1w_3-w_2^2=0\). The negative
finite-coordinate determinant is produced entirely by folding the tail
into the basis.

To interpret fitted coefficients as actual lag weights, the measurement
design must separate those lags from the tail. A nilpotent transient
operator with \(N^4=0\), together with an identifiable finite design,
makes all higher propagation powers vanish and permits direct
interpretation of its three positive-lag coefficients. Independent task
manipulations or an explicit identifiable tail model provide other
routes. The general cyclic example applies equally to the 12- and
40-state cycles used in calibration; the resolvent fits in E9 model the
full series and do not apply the invalid finite-coordinate moment test.
The complete archived derivation is
\path{reference_archive/cyclic_lag_scope_proof.md}.

\Needspace{7\baselineskip}
\subsection{E11. Research coverage and source
provenance}\label{e11.-research-coverage-and-source-provenance}

The research programme examined complementary measurement situations.
The table records what was available and the role each branch plays in
the present argument. A branch with insufficient usable material remains
an acquisition-status entry. Sample sizes across branches are not
pooled: the two continuous-fMRI Ekman participants belong to its
35-person cohort, FASTIMAGES sub-01 belongs to the 30-person MEG cohort,
and Huang's EEG and fMRI records concern the same 33 participants.

\begingroup
\small

\begin{longtable}[]{@{}
  >{\raggedright\arraybackslash}p{(\columnwidth - 6\tabcolsep) * \real{0.2500}}
  >{\raggedright\arraybackslash}p{(\columnwidth - 6\tabcolsep) * \real{0.2500}}
  >{\raggedright\arraybackslash}p{(\columnwidth - 6\tabcolsep) * \real{0.2500}}
  >{\raggedright\arraybackslash}p{(\columnwidth - 6\tabcolsep) * \real{0.2500}}@{}}
\toprule\noalign{}
\begin{minipage}[b]{\linewidth}\raggedright
Branch
\end{minipage} & \begin{minipage}[b]{\linewidth}\raggedright
Available material and analysis unit
\end{minipage} & \begin{minipage}[b]{\linewidth}\raggedright
Contribution to the argument
\end{minipage} & \begin{minipage}[b]{\linewidth}\raggedright
Primary source
\end{minipage} \\
\midrule\noalign{}
\endhead
\bottomrule\noalign{}
\endlastfoot
D01, Tarder-Stoll & Four localizer scans and two anticipation scans from
one participant; task and archive-field audit & Qualification of
task-specific state matrices; the available event/path mapping was
insufficient for path-specific operator reconstruction &
\href{https://doi.org/10.1038/s41467-024-53293-3}{Article}; OpenNeuro
ds005125 \\
D02, Ekman & Author-derived arrays for 35 participants; continuous fMRI
from two of them & Post-learning reference content, cue-held-out
comparison, reference prediction and physical-history calibration; E7
and E10.1–E10.2 & \href{https://doi.org/10.7554/eLife.78904}{Article};
\href{https://doi.org/10.34973/bsy6-9h29}{data} \\
D03, Kern & DSMR101 MEG localizer and target measurements &
Reference-target alias construction, continuous-family calibration and
frozen-readout transfer; E6 and E9 &
\href{https://doi.org/10.7554/eLife.93357}{Article};
\href{https://doi.org/10.5281/zenodo.8001755}{data} \\
D04, He & EEG decoding/RDM/RSA outputs for 26 analyzable participants;
30-person supplied set for sensitivity & Learning-related content and
direct directional contrasts at the available probability/geometry level
& \href{https://doi.org/10.1371/journal.pbio.3003740}{Article};
\href{https://osf.io/sn9kv/}{OSF} \\
D05, THINGS-fMRI & One participant, 100 images, 12 sessions and 72
preselected voxels & Full-space versus low-dimensional prediction;
known-transform calibration, disjoint-session threshold evaluation &
\href{https://github.com/ViCCo-Group/THINGS-data}{THINGS-data};
OpenNeuro ds004192 \\
D06, THINGS-MEG & One participant, one run in each of two sessions; five
common images with one retained presentation each & Cross-measurement
correspondence and qualification of available repeats &
\href{https://github.com/ViCCo-Group/THINGS-data}{THINGS-data} \\
D07, CNeuroMod THINGS & One participant, 36 sessions, 11,646 retained
trials and seven ROIs & Across-image and across-session channel
prediction under the supplied voxel-selection procedure &
\href{https://github.com/courtois-neuromod/cneuromod-things}{Official
code}; \href{https://docs.cneuromod.ca/datasets/things.html}{dataset
documentation} \\
D08, Turner & ID13, two EEG localizer recordings, 1,980 eligible events
each & Temporal reference prediction, task-compatible readout, block
restrictions and transfer; E2–E6 and E9 &
\href{https://doi.org/10.1371/journal.pbio.3003189}{Article} \\
D09, FASTIMAGES-MEG & Probability outputs for 30 participants;
continuous MEG for sub-01 & Physical sequence timing, measured
response-kernel transfer and history-template comparison; E10.4 &
\href{https://github.com/skjerns/FASTIMAGES}{Official data and code} \\
D10, FASTIMAGES-fMRI & Probability outputs for 40 participants, 3,000
trials and 13 TRs per trial & Temporal calibration at the
probability-output level &
\href{https://github.com/skjerns/FASTIMAGES}{Official data and code} \\
D11, unavailable trial-level MEG branch & No qualifying public
trial-level MEG/localizer files in the audited material &
Data-availability boundary; no empirical test & Source status preserved
in the research report \\
D12, Kahn & 322 participants and 535 complete graph-learning sequences &
Behavioral readout competition, recency and local-trace alternatives,
cross-person and cross-graph prediction &
\href{https://doi.org/10.1371/journal.pcbi.1013696}{Article};
\href{https://osf.io/jupbz/}{OSF} \\
D13, Garvert & ROI pair-response data for 23 participants and processed
reaction times for 26 & Stationary time reversal on an undirected
nonuniform graph, candidate geometry and run-held-out comparisons &
\href{https://doi.org/10.7554/eLife.17086}{Article} \\
D14, Allen Neuropixels & One mouse and one session; 5,950 natural-scene
presentations; 110 VISp units for fine time bins & Observed sensory
history, temporal measurement windows and rank/noise calibration; E10.3
& Allen Visual Coding Neuropixels; file
\path{sub-707296975_ses-721123822.nwb} \\
D15, inaccessible source-archive branch & Original Dryad archive
unavailable in the audit and no equivalent input obtained &
Data-availability boundary; no empirical test & Source status preserved
in the research report \\
D16, Huang & EEG outputs from 33 participants and fMRI outputs from the
same 33; 2,561 fMRI trials & Probability-normalization constraints,
trial-boundary verification and sequence statistics &
\href{https://doi.org/10.1038/s41467-024-51582-5}{Article};
\href{https://zenodo.org/records/12547774}{data} \\
\end{longtable}

\endgroup

The formal first-round report,
\path{SR_real_data_full_report_20261123.pdf}, and its claim-to-evidence
table document all 16 branches. The second-round report and appendix
preserve the reference, temporal-history, design-rank and
known-transform analyses. The continuous-family release,
\path{SR_dFB_complete_20261124.zip}, supplies the fold-level dFB
records, independent reconstructions and continuous optimization checks
used in E9. These reports and the compact source tables are preserved
under \path{reference_archive/} and \path{source_data/}; their archive
paths and hashes appear in the empirical provenance manifests. The
current event-array calibration is separately documented in
\path{source_data/README_fig07.md}.

The catalog has two functions. It retains the complete research
coverage, including analyses that stopped at measurement qualification,
and makes each empirical claim traceable to its own data and statistical
unit. The original publications establish the identity and design of the
datasets. Numerical results introduced here belong to the archived
reanalyses described above.

\Needspace{6\baselineskip}
\subsubsection{Empirical source
references}\label{empirical-source-references}

{[}E1{]} Turner W, Sexton C, Johnson PA, Wilson EM, Hogendoorn H.
Predictable motion is progressively extrapolated across temporally
distinct processing stages in the human visual cortex. \emph{PLOS
Biology} 23, e3003189 (2025).
\url{https://doi.org/10.1371/journal.pbio.3003189}

{[}E2{]} Kern S. Reactivation strength during cued recall is modulated
by graph distance within cognitive maps. Public data archive, version 1
(2023). \url{https://doi.org/10.5281/zenodo.8001755}

{[}E3{]} Ekman M, Kusch S, de Lange FP. Successor-like representation
guides the prediction of future events in human visual cortex and
hippocampus. \emph{eLife} 12, e78904 (2023).
\url{https://doi.org/10.7554/eLife.78904}

{[}E4{]} Kern S, Nagel J, Gerchen MF, Gürsoy Ç, Meyer-Lindenberg A,
Kirsch P, Dolan RJ, Gais S, Feld GB. Reactivation strength during cued
recall is modulated by graph distance within cognitive maps.
\emph{eLife} 12, RP93357 (2024).
\url{https://doi.org/10.7554/eLife.93357}

\clearpage

\section{C. Relation to prior work}\label{c.-relation-to-prior-work}

\Needspace{7\baselineskip}
\subsection{C1. Predictive maps, temporal context and
direction}\label{c1.-predictive-maps-temporal-context-and-direction}

Dayan introduced the successor representation as a discounted occupancy
prediction that separates environmental transition structure from reward
{[}1{]}. Stachenfeld and colleagues developed its implications for
hippocampal population codes, place fields and representational
similarity {[}2{]}. The present analysis begins with that mechanistic
interpretation and asks which parts survive an observation procedure.

Temporal direction has also been studied through alternative learning
rules and behaviour. Gershman and colleagues related SR learning to
temporal-context models and analysed conditions producing common and
distinct predictions {[}3{]}. Keck and colleagues studied how symmetry
in local learning rules changes predictive representations and
generalization {[}10{]}. Momennejad and colleagues used revaluation to
distinguish planning strategies {[}4{]}, while Sharp and Eldar
manipulated conditions under which forward and backward predictions
support different decisions {[}9{]}. These studies establish both the
relevance of competing mechanisms and the value of experimental
intervention. The reciprocal-task results here add sufficient conditions
for a direction property when a neural feature mapping is unknown,
including the competing possibilities that the mechanism switches
between conditions. The distinction between mixing maps and mixing
transitions is made explicit by T22.

\Needspace{7\baselineskip}
\subsection{C2. Neural observations and reference
measurements}\label{c2.-neural-observations-and-reference-measurements}

Relational geometry, future-related content and temporal scale are
related empirical targets. Garvert and colleagues investigated abstract
relational knowledge in the hippocampal–entorhinal system {[}5{]}.
Brunec and Momennejad examined predictive representations across
hippocampal and prefrontal hierarchies {[}6{]}. Ekman and colleagues
compared future and past content using sequence learning, omission
probes and localizer-based measurements {[}7{]}. Tarder-Stoll and
colleagues studied hierarchical representations of past and future
during multistep anticipation {[}8{]}, and He and colleagues related
sleep to successor-category evidence following learning {[}19{]}.

The present results connect those observation levels to specific
mathematical targets: a direction shared by every compatible
explanation, a net direction in a nonnegative mixture, a discount range,
or a finite sequence of temporal weights. A learned reference
contributes its own predictive structure to the operator relating
measurements. Temporal persistence in measurement supplies a further
mechanism for apparent backward structure; T23 states the corresponding
mean relation and the role of independent probes.

The empirical sources retain their original scientific aims. The Turner
EEG study examined motion extrapolation across processing stages
{[}18{]}, and the Kern MEG study examined graph distance during cued
recall {[}25{]}. Repeated measurements from these sources provide the
reference estimates and known-transformation calibrations analysed here.

\Needspace{7\baselineskip}
\subsection{C3. Representational models and statistical
identification}\label{c3.-representational-models-and-statistical-identification}

Diedrichsen and Kriegeskorte placed encoding, pattern-component and
representational-similarity methods in a common framework {[}12{]}.
Gardner and Liu, and Sprague and colleagues, explained how encoding
bases and model assumptions shape the interpretation of reconstructed
responses {[}13,14{]}. Kriegeskorte and colleagues analysed circular
selection {[}15{]}, and Cai and colleagues examined task-related bias in
representational similarity and a Bayesian treatment of that bias
{[}16{]}.

Here, task-compatible compression preserves a specified action of the
task rather than requiring recovery of every neural feature. The
compatible set is defined over complete labelled model families, so
identical numerical predictions can retain different mechanistic labels.
Property identification then asks whether all surviving explanations
agree. Hotelling's multivariate mean distribution {[}26{]} supplies the
finite-sample residual threshold under the sampling conditions in
T26–T27. This statistical step converts a population relation into a
conditional error-controlled declaration; the actual sampling unit and
covariance remain part of the empirical design.

\Needspace{7\baselineskip}
\subsection{C4. Temporal recovery and the broader modelling
programme}\label{c4.-temporal-recovery-and-the-broader-modelling-programme}

Momennejad and Howard used known multiscale SRs to recover a coarse
future timeline through an approximate inverse Laplace transform
{[}11{]}. The quantitative results here address unknown discounts and
weights. Independent propagation shapes or distinct visible rotation
blocks constrain shared parameters, while a finite-memory task based on
a binary de Bruijn construction {[}27{]} separates the observable lags
into different matrix positions. Direct and learned reverse references
then permit different forms of kernel recovery.

The Discussion relates these results to the general question of what a
successful fit establishes {[}17,20{]}. Its timing example refers to the
models of Youguo Chen and colleagues {[}21,22{]}. Continuous parameter
compensation is demonstrated analytically in the SR family studied here.
The proposed use of Lie symmetries connects the broader programme to
established symmetry-based work on identifiability and parameterization
{[}23,24{]}. The mathematical results in this paper concern the stated
SR families; the symmetry programme supplies a direction for
constructing and comparing further model classes.

\clearpage

\section{D. References}\label{d.-references}

\fontsize{9}{11}\selectfont
\setlength{\parskip}{2pt}
\setlist[enumerate]{itemsep=2pt}

\begin{enumerate}
\def\labelenumi{\arabic{enumi}.}
\item
  Dayan, P. Improving Generalization for Temporal Difference Learning:
  The Successor Representation. \emph{Neural Computation} \textbf{5},
  613–624 (1993). \url{https://doi.org/10.1162/neco.1993.5.4.613}
\item
  Stachenfeld, K. L., Botvinick, M. M. \& Gershman, S. J. The
  hippocampus as a predictive map. \emph{Nature Neuroscience}
  \textbf{20}, 1643–1653 (2017). Corrected version; correction:
  10.1038/s41593-018-0133-1. \url{https://doi.org/10.1038/nn.4650}
\item
  Gershman, S. J., Moore, C. D., Todd, M. T., Norman, K. A. \&
  Sederberg, P. B. The Successor Representation and Temporal Context.
  \emph{Neural Computation} \textbf{24}, 1553–1568 (2012).
  \url{https://doi.org/10.1162/NECO_a_00282}
\item
  Momennejad, I., Russek, E. M., Cheong, J. H., Botvinick, M. M., Daw,
  N. D. \& Gershman, S. J. The successor representation in human
  reinforcement learning. \emph{Nature Human Behaviour} \textbf{1},
  680–692 (2017). \url{https://doi.org/10.1038/s41562-017-0180-8}
\item
  Garvert, M. M., Dolan, R. J. \& Behrens, T. E. J. A map of abstract
  relational knowledge in the human hippocampal–entorhinal cortex.
  \emph{eLife} \textbf{6}, e17086 (2017).
  \url{https://doi.org/10.7554/eLife.17086}
\item
  Brunec, I. K. \& Momennejad, I. Predictive representations in
  hippocampal and prefrontal hierarchies. \emph{Journal of Neuroscience}
  \textbf{42}, 299–312 (2022).
  \url{https://doi.org/10.1523/JNEUROSCI.1327-21.2021}
\item
  Ekman, M., Kusch, S. \& de Lange, F. P. Successor-like representation
  guides the prediction of future events in human visual cortex and
  hippocampus. \emph{eLife} \textbf{12}, e78904 (2023).
  \url{https://doi.org/10.7554/eLife.78904}
\item
  Tarder-Stoll, H., Baldassano, C. \& Aly, M. The brain hierarchically
  represents the past and future during multistep anticipation.
  \emph{Nature Communications} \textbf{15}, 9094 (2024).
  \url{https://doi.org/10.1038/s41467-024-53293-3}
\item
  Sharp, P. B. \& Eldar, E. Humans adaptively deploy forward and
  backward prediction. \emph{Nature Human Behaviour} \textbf{8},
  1726–1737 (2024). Publisher correction: 10.1038/s41562-024-01978-6.
  \url{https://doi.org/10.1038/s41562-024-01930-8}
\item
  Keck, J., Barry, C., Doeller, C. F. \& Jost, J. Impact of symmetry in
  local learning rules on predictive neural representations and
  generalization in spatial navigation. \emph{PLOS Computational
  Biology} \textbf{21}, e1013056 (2025).
  \url{https://doi.org/10.1371/journal.pcbi.1013056}
\item
  Momennejad, I. \& Howard, M. W. Predicting the Future with Multi-scale
  Successor Representations. \emph{bioRxiv} (2018). Preprint, version 1.
  \url{https://doi.org/10.1101/449470}
\item
  Diedrichsen, J. \& Kriegeskorte, N. Representational models: A common
  framework for understanding encoding, pattern-component, and
  representational-similarity analysis. \emph{PLOS Computational
  Biology} \textbf{13}, e1005508 (2017).
  \url{https://doi.org/10.1371/journal.pcbi.1005508}
\item
  Gardner, J. L. \& Liu, T. Inverted Encoding Models Reconstruct an
  Arbitrary Model Response, Not the Stimulus. \emph{eNeuro} \textbf{6},
  ENEURO.0363-18.2019 (2019).
  \url{https://doi.org/10.1523/ENEURO.0363-18.2019}
\item
  Sprague, T. C., Boynton, G. M. \& Serences, J. T. The Importance of
  Considering Model Choices When Interpreting Results in Computational
  Neuroimaging. \emph{eNeuro} \textbf{6}, ENEURO.0196-19.2019 (2019).
  \url{https://doi.org/10.1523/ENEURO.0196-19.2019}
\item
  Kriegeskorte, N., Simmons, W. K., Bellgowan, P. S. F. \& Baker, C. I.
  Circular analysis in systems neuroscience—the dangers of double
  dipping. \emph{Nature Neuroscience} \textbf{12}, 535–540 (2009).
  \url{https://doi.org/10.1038/nn.2303}
\item
  Cai, M. B., Schuck, N. W., Pillow, J. W. \& Niv, Y. Representational
  structure or task structure? Bias in neural representational
  similarity analysis and a Bayesian method for reducing bias.
  \emph{PLOS Computational Biology} \textbf{15}, e1006299 (2019).
  \url{https://doi.org/10.1371/journal.pcbi.1006299}
\item
  Wilson, R. C. \& Collins, A. G. E. Ten simple rules for the
  computational modeling of behavioral data. \emph{eLife} \textbf{8},
  e49547 (2019). \url{https://doi.org/10.7554/eLife.49547}
\item
  Turner, W., Sexton, C., Johnson, P. A., Wilson, E. M. \& Hogendoorn,
  H. Predictable motion is progressively extrapolated across temporally
  distinct processing stages in the human visual cortex. \emph{PLOS
  Biology} \textbf{23}, e3003189 (2025).
  \url{https://doi.org/10.1371/journal.pbio.3003189}
\item
  He, X., Büchel, P. K., Faghel-Soubeyrand, S., Klingspohr, J., Kehl, M.
  S. \& Staresina, B. P. Sleep strengthens successor representations of
  learned sequences in humans. \emph{PLOS Biology} \textbf{24}, e3003740
  (2026). \url{https://doi.org/10.1371/journal.pbio.3003740}
\item
  Roberts, S. \& Pashler, H. How persuasive is a good fit? A comment on
  theory testing. \emph{Psychological Review} \textbf{107}, 358–367
  (2000). \url{https://doi.org/10.1037/0033-295X.107.2.358}
\item
  Chen, Y., Peng, C. \& Avitt, A. A unifying Bayesian framework
  accounting for spatiotemporal interferences with a deceleration
  tendency. \emph{Vision Research} \textbf{187}, 66–74 (2021).
  \url{https://doi.org/10.1016/j.visres.2021.06.005}
\item
  Chen, Y., Yu, J., Hou, C. \& Peng, C. Direct evidence for logarithmic
  magnitude representation in the central nervous system.
  \emph{Neuroscience} \textbf{561}, 127–138 (2024).
  \url{https://doi.org/10.1016/j.neuroscience.2024.10.025}
\item
  Merkt, B., Timmer, J. \& Kaschek, D. Higher-order Lie symmetries in
  identifiability and predictability analysis of dynamic models.
  \emph{Physical Review E} \textbf{92}, 012920 (2015).
  \url{https://doi.org/10.1103/PhysRevE.92.012920}
\item
  Popovych, R. O. \& Bihlo, A. Symmetry preserving parameterization
  schemes. \emph{Journal of Mathematical Physics} \textbf{53}, 073102
  (2012). \url{https://doi.org/10.1063/1.4734344}
\item
  Kern, S., Nagel, J., Gerchen, M. F., Gürsoy, Ç., Meyer-Lindenberg, A.,
  Kirsch, P., Dolan, R. J., Gais, S. \& Feld, G. B. Reactivation
  strength during cued recall is modulated by graph distance within
  cognitive maps. \emph{eLife} \textbf{12}, RP93357 (2024).
  \url{https://doi.org/10.7554/eLife.93357}
\item
  Hotelling, H. The generalization of Student's ratio. \emph{Annals of
  Mathematical Statistics} \textbf{2}, 360–378 (1931).
  \url{https://doi.org/10.1214/aoms/1177732979}
\item
  de Bruijn, N. G. A combinatorial problem. \emph{Proceedings of the
  Section of Sciences of the Koninklijke Nederlandse Akademie van
  Wetenschappen te Amsterdam} \textbf{49}, 758–764 (1946).
  \url{https://research.tue.nl/en/publications/a-combinatorial-problem/}
\end{enumerate}